\documentclass[12pt]{article}
\usepackage[margin=1in]{geometry}
\usepackage{amsmath,amssymb,amsthm,mathtools}
\usepackage{graphicx,booktabs,caption,subcaption,setspace,array,longtable,threeparttable}
\usepackage[authoryear,round]{natbib}
\usepackage[hidelinks]{hyperref}
\hypersetup{pdftitle={AKM When Mobility May Be Endogenous},pdfauthor={Soonwoo Kwon and Matthew Pecenco}}
\newtheorem{theorem}{Theorem}
\newtheorem{proposition}{Proposition}
\newtheorem{lemma}{Lemma}
\newtheorem{corollary}{Corollary}
\newtheorem{assumption}{Assumption}
\newtheorem{propS}{Proposition}[section]
\newtheorem{lemS}{Lemma}[section]
\newtheorem{corS}{Corollary}[section]
\newtheorem{asmS}{Assumption}[section]
\newtheorem{defS}{Definition}[section]
\newtheorem{remS}{Remark}[section]

\theoremstyle{definition}
\newtheorem{definition}{Definition}
\newtheorem{example}{Example}

\newcommand{\one}{\mathbf 1}
\newcommand{\Var}{\mathrm{Var}}
\newcommand{\Cov}{\mathrm{Cov}}
\newcommand{\sd}{\mathrm{sd}}
\newcommand{\tabnote}[1]{\par\vspace{2pt}{\footnotesize #1\par}}
\newcommand{\bysame}{\leavevmode\hbox to\leftmargin{\hrulefill\,\,}}

\makeatletter
\newcommand{\onlineappendix}{
  \clearpage
  \makeatletter\input{size11.clo}\makeatother
  \newgeometry{margin=1in}
  \setdisplayskipstretch{}
  \normalsize\setlength\topskip{11pt}\@maxdepth\maxdepth
  \setlength\leftmargini{2.5em}\setlength\leftmarginii{2.2em}\setlength\leftmarginiii{1.87em}
  \setlength\leftmarginiv{1.7em}\setlength\leftmarginv{1em}\setlength\leftmarginvi{1em}
  \setlength\leftmargin{\leftmargini}\setlength\labelsep{.5em}
  \setlength\labelwidth{\leftmargini}\addtolength\labelwidth{-\labelsep}
  \setlength\bibhang{1em}{\@listi\global\bibsep\itemsep\global\advance\bibsep\parsep}
  \setlength\heavyrulewidth{.08em}\setlength\lightrulewidth{.05em}\setlength\cmidrulewidth{.03em}
  \setlength\belowrulesep{.65ex}\setlength\aboverulesep{.4ex}
  \setlength\cmidrulekern{.5em}\setlength\defaultaddspace{.5em}
  \hypersetup{pageanchor=false}
  \setcounter{page}{1}\setcounter{footnote}{0}
  \counterwithin*{equation}{section}\counterwithin*{table}{section}\counterwithin*{figure}{section}
  \renewcommand{\theequation}{\thesection\arabic{equation}}
  \renewcommand{\thetable}{\thesection\arabic{table}}
  \renewcommand{\thefigure}{\thesection\arabic{figure}}
  \renewcommand{\theHtable}{\theHsection.\arabic{table}}
  \renewcommand{\theHfigure}{\theHsection.\arabic{figure}}
}
\makeatother

\title{AKM When Mobility May Be Endogenous\thanks{\scriptsize We thank Peter Hull and Jonathan Roth for helpful discussions. Christopher Pan provided excellent research assistance.}}
\author{Soonwoo Kwon\thanks{\scriptsize Department of Economics, Brown University. Contact: \texttt{\href{mailto:soonwoo_kwon@brown.edu}{soonwoo\_kwon@brown.edu}}} \and Matthew Pecenco\thanks{\scriptsize Department of Economics, Brown University. Contact: \texttt{\href{mailto:matthew_pecenco@brown.edu}{matthew\_pecenco@brown.edu}}}}
\date{December 23, 2026}

\begin{document}
\maketitle

\begin{abstract}
\noindent A common concern in AKM models is that mobility may not be exogenous. Researchers often use mover event studies and related diagnostics to assess this concern. Without restrictions on selection, however, no test of AKM's fit to movers' mean wage changes can establish whether the estimates are biased. We show how a shared-sign assumption on selection, which nests both exogenous mobility and common alternatives such as sorting on match gains, can be used to bound firm and other unit effects. We extend these bounds to many parameters of interest in the literature and develop procedures for inference. In an empirical application, we obtain informative bounds on all of the parameters we consider.
\end{abstract}


\clearpage

\section{Introduction}

Estimates of how much firms differ in pay have changed how economists explain wage variation. Following the seminal paper of \citet[AKM]{akm1999}, researchers estimate these differences by regressing log wages on worker and firm effects in matched employer--employee data. The resulting firm effects have been central in many applied literatures, including those on the rise in wage inequality \citep{chk2013,song2019}, the gender pay gap \citep{cck2016}, and the earnings losses of displaced workers \citep{lmw2020}. Beyond labor markets, researchers use the same design to distinguish the contributions of people and places to outcomes such as healthcare utilization, carbon emissions, and scientific discovery \citep{fgw2016,lyubich2025,chandraxu2025}, and of bureaucrats and organizations to procurement prices \citep{bhs2023}.

In these settings, unit effects are identified from movers under the assumption of exogenous mobility. This assumption requires that the unobserved component of outcomes be mean independent of who moves and where. AKM themselves assumed exogenous mobility but called endogenous mobility ``clearly an important problem,'' and a large literature argues that common labor market forces violate this assumption.\footnote{See, for example, \citet{gibbonskatz1992}, \citet{eeckhoutkircher2011}, \citet{abowd2019}, \citet{blm2019}, and \citet{borovickovashimer2024}.} To support the AKM model and identifying assumptions, applied researchers often turn to model diagnostics like the mover event study of \citet[CHK]{chk2013}. This figure shows movers' mean outcomes before and after moves and researchers use it to assess whether gains from moving to units with higher average outcomes are similar in magnitude to losses from moving in the opposite direction.

In this paper, we develop a framework for learning about firm and other unit effects when mobility may be endogenous. We replace exogenous mobility with a weaker \emph{shared-sign} assumption, which requires only that mean selection have the same sign in both directions. Movers may, for example, gain from better worker--firm matches or incur switching costs of any size. Under this assumption, the difference in effects lies between the gains and losses that researchers already plot to assess identification. The observed size of the asymmetry equals the width of the bound. We extend these bounds to commonly reported parameters based on AKM effects, including regression coefficients, decompositions, and variance shares. We also show that absent restrictions on selection, neither the event study nor any other goodness-of-fit test for the AKM model can establish whether the estimates are biased.

To understand how applied researchers assess the credibility of their estimates and what forms of endogenous mobility concern them, we survey 159 papers that use movers to study unit effects, 104 on firms and 55 on other units.\footnote{The survey covers the papers published in 16 general-interest and field journals from 2010 through October 2026 that use movers to estimate unit effects in their own data. Appendix~\ref{S-app:survey} provides the details.} Three patterns are especially relevant. First, 42 percent of firm papers and 87 percent of nonfirm papers assess bias from endogenous mobility in their own setting. Among those that do, 86 and 88 percent, respectively, present a mover diagnostic. Second, most papers with a diagnostic interpret it as evidence that exogenous mobility holds approximately or that their estimates are credible. Only eight firm papers formally test restrictions on movers, and all eight reject at least one. For example, \citet{cck2016} reject symmetry in Wald tests across coworker-pay quartiles but interpret the visual near symmetry and a small gain in fit from a match-effects model as inconsistent with match sorting. \citet{cry2025} find a small but statistically significant slope of residual earnings changes on area-effect changes and conclude that the assumption is ``not exactly right but is reasonably accurate.'' Third, half of the firm papers that engage with mobility bias explicitly discuss a direction of possible selection. Of these 25 papers, 16 consider mechanisms that imply selection of the same sign in both directions, such as CHK's match-quality alternative, and 13 of them present evidence against such selection. None of the 104 firm papers uses a sign restriction to bound bias.

We provide a simple two-firm example to show why symmetry in the mover event study is neither necessary nor sufficient for unbiased AKM estimates. Movers' mean wage changes in each direction equal the change in firm effects plus mean selection. We decompose mean selection into a part common to both directions and a part that flips sign with direction. We show that the asymmetry in the figure equals twice the common part, while the flipping part enters the bias in AKM but cancels in the asymmetry. For example, if one firm pays movers a premium over incumbents, workers gain the premium at the time of hiring and lose it when leaving \citep{ransom1993}. That firm then appears to pay more, and the AKM estimates are biased even though the figure is symmetric. AKM can also be unbiased when the figure is asymmetric. For example, many workers may move to a higher-paying firm for relatively modest match gains, while the few who move down may do so only for a much better match. In this case, selection in the two directions can offset once we weight by the number of movers \citep{solon1988}.

In any connected network of firms, tests of pairwise symmetry in the event study belong to a broader class of goodness-of-fit tests for the AKM model. This class includes tests of whether mean wage changes sum to zero around longer cycles of moves, CHK's comparison of AKM with a match-effects model, and comparisons with other linear estimators that are unbiased under exogenous mobility. We show that the restrictions that these tests check are neither necessary nor sufficient for unbiased AKM estimates. The part of selection that biases AKM is absorbed by the firm effects and does not enter the residuals.

Learning about firm effects from movers therefore requires a restriction on selection. In the two-firm example, observing near symmetry means that the common part of selection is small; without further restrictions, the flipping part can be arbitrarily large. Our shared-sign assumption naturally captures selection concerns that applied papers commonly discuss. Under this assumption, the flipping part can be no larger in magnitude than the common part. With match gains in both directions, the observed gain of movers up is an upper bound on the true pay gap and the observed loss of movers down is a lower bound. If workers instead earn less in both directions because of switching costs, the bounds are reversed. With two firms, the AKM estimate is a weighted average of the observed wage changes and therefore also lies within these bounds. AKM bias is then small when the figure is nearly symmetric and zero when it is exactly symmetric.

Most papers use firm effects to estimate other parameters of interest. Many of these are linear contrasts of unit effects, including the contribution of firms to wage gaps, rent-sharing slopes, and place shares. We show how to combine the bounds from individual pairs of firms into sharp bounds on any such contrast when two-way moves connect the firms. Unlike in the two-firm case, different sequences of moves can restrict the same pay difference, so the AKM estimate may not be within the resulting bounds. We also derive bounds on nonlinear parameters, such as the variance of firm effects and worker--firm sorting.

We also show how to apply our bounds in common settings faced by applied researchers. In multi-period panels, varying spell durations and year effects can lead standard AKM estimates to differ from the two-period mover comparisons underlying the event study. We show how to account for this difference when bounding the bias in panel AKM. Because few workers move between any two firms, researchers typically group firms into quartiles of coworker pay or estimated firm effects. When movers' firms are unrepresentative of their quartiles, differences in composition can introduce asymmetry even under exogenous mobility. We bound differences in mean effects across groups by imposing the shared sign on selection and composition together and show how to incorporate information on within-group variation without identifying individual firm effects. We construct confidence sets based on the conditional chi-squared test of \citet{coxshi2023}.

We first illustrate what can be learned from published quartile-to-quartile mover tables from Germany, Portugal, Italy, and Washington State. Even allowing for selection into better matches, substantial differences in firm pay remain. Under the grouped shared-sign assumption, our bounds on the difference in mean firm effects between the top and bottom quartiles are 10 to 25 log points wide. In CHK's 2002--09 data, for example, the raw wage changes of movers between these quartiles bound the difference between 35 and 47 log points.

We then revisit the data and analysis of \citet[BHS]{bhs2023}, who study variation in Russian procurement prices. We examine both organizations that switch bureaucrats and bureaucrats who move across organizations and bound quartile gaps, regression slopes, and standard-deviation shares of price dispersion. We obtain informative bounds on top-bottom quartile differences whether the event study is noticeably asymmetric with bureaucrats or nearly symmetric with organizations. Even with unrestricted within-quartile dispersion, the quartile gaps alone imply that the standard deviation of organization effects is at least 14.6 percent of the standard deviation of log prices, more than half of BHS's published estimate of 26.4 percent. We use the leave-out estimator of \citet{kss2020} to incorporate within-quartile variation and obtain tighter bounds on regression slopes and dispersion shares. Both bureaucrats and organizations continue to account for substantial shares of price dispersion, with a larger share for organizations even when allowing for bounded departures from the within-quartile estimates.

\textit{Related literature.} Several papers have shown that particular mover diagnostics can be misleading. In a model with endogenous mobility, \citet{sorkinwarwar2026} show a mover event study can appear consistent with exogenous mobility when combining different types of job transitions. \citet{sprungkeyserporter2026} provide an example in which a comparison of moves into and out of a location cannot detect bias for a place-effect parameter. Conversely, \citet{kline2024} shows that AKM estimates are robust to certain violations of the cycle restrictions. We consider a broad class of commonly used goodness-of-fit tests, including tests of symmetry, cycle tests, comparisons with a saturated match-effects model, and comparisons with other linear estimators that are unbiased under exogenous mobility. We show that without restrictions on selection, any distribution of movers' wage changes is consistent with both unbiased AKM estimates and arbitrarily large bias.

In concurrent work, \citet{hlmsw2026} characterize when AKM firm effects measure the causal effects of moving for a randomly drawn worker. The key to their results is that each contrast of firm effects is a positively weighted average of signed sums of movers' wage changes net of those of stayers at the origin firm along paths that generally run through other firms. Under their assumptions, both descriptive and causal interpretations therefore require cycle restrictions. They test these restrictions jointly and show that grouped event studies and binscatters can conceal violations of them. They also propose restricted-path estimators under weaker assumptions and bound the dispersion in pay across firms when their conditions hold up to stated tolerances. We show that comparisons of AKM with these estimators using the same wage changes belong to the class of goodness-of-fit tests we study. Selection absorbed by the firm effects can bias both estimators by the same amount. Relatedly, \citet{kline2024} discusses placing an upper bound on the magnitude of selection or imposing a one-sided Roy restriction under parallel trends. Under our shared-sign assumption, we bound firm effects and other parameters of interest across the network even when symmetry and cycle restrictions fail.

A large literature studies endogenous mobility and worker--firm complementarities with models of sorting and wage setting \citep[e.g.,][]{eeckhoutkircher2011,abowd2019,blm2019,borovickovashimer2024}. We instead bound firm effects under a restriction on mean selection without specifying a model of mobility or wage determination.

More broadly, we contribute to the literature on partial identification, particularly using sign restrictions, including the foundational work of \citet{manski1997} and \citet{manskipepper2000}. See \citet{bontempsmagnac2017}, \citet{canayshaikh2017}, \citet{molinari2020}, and \citet{klinetamer2023} for reviews.

\section{Two firms}\label{sec:twofirms}

\subsection{Symmetry and AKM bias}\label{sec:twofirms-sym}

We start by illustrating the main intuition in a simple two-firm example. Consider two firms, 1 and 2, and two periods, where $t=0$ is the period prior to a move and $t=1$ after it. Worker $i$ works at firm $J_{it}$ in period $t$ and has a potential log wage $y_{it}(k)$ at each firm $k$, so the observed log wage is $y_{it}=y_{it}(J_{it})$. In AKM's additive model, we have
\[
y_{it}(k)=\alpha_i+\psi_k+\varepsilon_{it}\qquad\text{for }k\in\{1,2\},
\]
where $\alpha_i$ is a worker effect, $\psi_1<\psi_2$ are the firm effects, and $\varepsilon_{it}$ is the wage error, which is the same at both firms. The parameter of interest is the gap $\theta=\psi_2-\psi_1$. Because $y_{it}(2)-y_{it}(1)=\theta$, the gap is the effect on a worker's wage of working at firm 2 instead of firm 1.

Movers up are the workers with $J_{i0}=1$ and $J_{i1}=2$, and movers down are those with $J_{i0}=2$ and $J_{i1}=1$. For $j\neq k$, let
\[
m_{jk}=\mathrm E\big[\Delta y_i\mid J_{i0}=j,\,J_{i1}=k\big]\qquad\text{and}\qquad s_{jk}=\mathrm E\big[\varepsilon_{i1}-\varepsilon_{i0}\mid J_{i0}=j,\,J_{i1}=k\big],
\]
where $\Delta y_i=y_{i1}-y_{i0}$. Here $m_{jk}$ is the mean wage change of movers from $j$ to $k$ in the population, and we refer to $s_{jk}$ as the ``selection'' term. A mover up has $\Delta y_i=\theta+\varepsilon_{i1}-\varepsilon_{i0}$, and a mover down has $\Delta y_i=-\theta+\varepsilon_{i1}-\varepsilon_{i0}$. Hence,
\[
m_{12}=\theta+s_{12}\qquad\text{and}\qquad m_{21}=-\theta+s_{21}.
\]
The main identifying assumption, exogenous mobility, states
\[
\mathrm E\big[\varepsilon_{it}\mid J_{i0},J_{i1}\big]=0\qquad\text{for }t\in\{0,1\},
\]
which implies $s_{12}=s_{21}=0$. When workers gain different amounts from a move, as with worker--firm match effects, $\theta$ is the average gain for a given subpopulation of workers, and selection $s_{12}=m_{12}-\theta$ and $s_{21}=m_{21}+\theta$ also includes the difference between movers' average gain and $\theta$.

The data are the wage changes of $f_{12}$ movers up and $f_{21}$ movers down, drawn at random from the two groups, with sample means $\hat m_{12}$ and $\hat m_{21}$. We call the number of movers from $j$ to $k$ in the data the flow from $j$ to $k$ and denote it by $f_{jk}$. A \emph{two-period mover estimator} is AKM estimated on these movers, which is a regression of their wage changes on the change in their firm indicators.\footnote{We omit the intercept to mimic panel AKM, where year effects are estimated mostly from stayers. Section~\ref{sec:panel} discusses the implications.} This estimator is a linear combination of the sample means,
\[
\hat\theta=\frac{f_{12}\hat m_{12}-f_{21}\hat m_{21}}{f_{12}+f_{21}},
\]
so that, given the flows, the mean of $\hat\theta$ is
\[
\theta^{\mathrm{AKM}}=\frac{f_{12}m_{12}-f_{21}m_{21}}{f_{12}+f_{21}}=\theta+\frac{f_{12}s_{12}-f_{21}s_{21}}{f_{12}+f_{21}}.
\]
We refer to $\theta^{\mathrm{AKM}}-\theta$ as the AKM bias.

A common way to present these mean changes is the mover event study, which plots movers' mean wages before and after a move (Panel~A of Figure~\ref{fig:twofirms}).\footnote{Researchers often draw the figure net of a trend. The bound below should be computed from movers' raw changes or from changes net of the mean change of stayers at the origin firm, the difference-in-differences also used in concurrent work by \citet{hlmsw2026}. Other movers are selected too, and netting by their mean change removes part of the common selection on which the bound rests.} With two firms it reduces to the mean gain of movers up, $\hat m_{12}$, and the mean loss of movers down, $-\hat m_{21}$, which estimate $m_{12}$ and $-m_{21}$, respectively. The difference between the two population means is the symmetry gap
\begin{equation}\label{eq:gap2}
g=m_{12}-(-m_{21})=m_{12}+m_{21}=s_{12}+s_{21}.
\end{equation}
We say that the figure is symmetric when $g=0$. Under exogenous mobility, $g=0$ and $\theta^{\mathrm{AKM}}=\theta$.

CHK, who introduced the figure, use its symmetry to assess the alternative to exogenous mobility of sorting on worker--firm match quality. With no other source of selection, workers who move for a better match gain on average in the match component in both directions, so $s_{12}>0$ and $s_{21}>0$. Movers up then gain more than $\theta$, movers down lose less than $\theta$, and $g>0$.

Papers rarely claim that exogenous mobility holds exactly. To consider the case when selection is not zero, split selection of the pair into a ``common part'' $\bar s=(s_{12}+s_{21})/2$ and a ``flipping part'' $\check s=(s_{12}-s_{21})/2$. Writing $s_{12}=\bar s+\check s$ and $s_{21}=\bar s-\check s$ gives
\begin{equation}\label{eq:bias2}
g=2\bar s,\qquad
\theta^{\mathrm{AKM}}-\theta=\;\underbrace{\;\check s\;}_{\mathclap{\substack{\text{not in}\\ \text{the gap}}}}\quad+\quad\underbrace{\;\bar s\;}_{\mathclap{\substack{\text{in}\\ \text{the gap}}}}\;\cdot\;\underbrace{\frac{f_{12}-f_{21}}{f_{12}+f_{21}}}_{\mathclap{\substack{\text{flow}\\ \text{asymmetry}}}}\;.
\end{equation}

Since $\bar s=g/2$, the second term of \eqref{eq:bias2} is identified from the symmetry gap and the observed flows. This term is zero when flows are equal. Whenever workers move in both directions between firms, the flow asymmetry is less than one in absolute value and so the common part gets less weight in the bias than the flipping part. We cannot, however, identify the flipping part. Adding $c$ to $\theta$, subtracting $c$ from $s_{12}$, and adding $c$ to $s_{21}$ leaves $m_{12}$ and $m_{21}$ unchanged and lowers the bias in AKM by $c$. Since $c$ is arbitrary, without further restrictions any bias is consistent with a given symmetry gap. Symmetry of the figure is therefore neither necessary nor sufficient for unbiased AKM.

Symmetry is not sufficient because the flipping part of selection cannot be separated from a firm effect. For example, in the monopsony model of \citet{ransom1993} an employer pays incumbents with high moving costs below the market wage it must meet to replace leavers. Suppose the premium for movers is $c$ at firm 2 and zero at firm 1. This extra pay is not absorbed by worker effects because movers receive it only at firm 2. Movers to the higher-paying firm gain $\theta+c$ and movers down lose $\theta+c$, so selection is a pure flipping part, $\check s=c$. The figure is symmetric, but $\theta^{\mathrm{AKM}}=\theta+c$ when incumbents face a gap of $\theta$. With two firms, the symmetry gap is the only feature of the two directional mean wage changes that AKM does not fit. Consequently, no goodness-of-fit test has power against this selection.

Symmetry is not necessary either. With unequal flows the flipping part and the weighted common part can cancel. If workers move for a better match, many may move up for modest match gains, while the few who move down do so only for a much better match. Say three times as many workers move up as down ($f_{12}=3f_{21}$) and selection on moves down is three times as strong ($s_{21}=3s_{12}$). Then $f_{12}s_{12}=f_{21}s_{21}$, so selection balances once weighted by flows. AKM is unbiased while the figure is asymmetric ($g=4s_{12}>0$).\footnote{Section~\ref{sec:bias} gives the general case.} As we show in Appendix~\ref{S-app:roy}, this balance holds exactly at the population flows in the two-sector model of \citet{solon1988}, where movers in both directions are positively selected.

\subsection{Symmetry tests and bounds}\label{sec:twofirms-bound}

Researchers use the mover event study and related tests to assess whether exogenous mobility holds or is at least a good approximation. While exogenous mobility implies exact symmetry ($g=0$), researchers usually inspect the figure visually. Large administrative samples mean formal tests can reject even small deviations from symmetry, which researchers may regard as economically unimportant. The difficulty is establishing how large the bias can be when mobility may be endogenous.

In interpreting the figure, CHK and many subsequent papers use symmetry or near symmetry as part of their evidence against the specific alternative of match sorting.\footnote{For example, \citet[647]{cck2016} describe the approximate symmetry of the figure as ``inconsistent with selective mobility based on the match component of wages'' (while formally rejecting symmetry in a Wald test).} With match sorting as the only source of selection, the symmetry gap $g=s_{12}+s_{21}$ is the sum of the mean match gains in the two directions. A small symmetry gap can consequently rule out large mean match gains in either direction.\footnote{To formalize how much match sorting can be ruled out in a sample, a researcher could fix a cutoff $g_0>0$ and test the null hypothesis $g\ge g_0$. This could then rule out match gains summing to at least $g_0$ rather than all match sorting. No test has power above its size to reject $g>0$ in favor of $g=0$, because distributions with $g>0$ close to zero cannot be distinguished from $g=0$ in a finite sample. None of the papers in our survey that present a mover diagnostic specifies such a cutoff in advance.} The standard inference procedure under exogenous mobility does not take into account the bias that smaller match gains may introduce.

Even if one could rule out match sorting altogether, one would still need to restrict other sources of selection to establish that AKM bias is small. As discussed in the previous subsection, selection of opposite signs in the two directions can cancel in $g$ while the flipping part $\check s$ in \eqref{eq:bias2} is arbitrarily large. Bounding $\theta$ and the AKM bias from the figure therefore requires a well-defined restriction on selection.

If match sorting is instead the only departure from exogenous mobility, we can bound $\theta$ even when match gains are large.  We maintain as an assumption the direction of selection that researchers invoke when arguing against match sorting ($s_{12}\ge0$ and $s_{21}\ge0$). Because $m_{12}=\theta+s_{12}$ and $-m_{21}=\theta-s_{21}$, we have
\[
-m_{21}\le\theta\le m_{12},
\]
which holds even when symmetry is violated. If workers instead incur a cost of switching firms ($s_{12}\le0$ and $s_{21}\le0$), the two inequalities reverse. Allowing selection in the two directions to share either sign ($s_{12}s_{21}\ge0$, where either may be zero), we can write the bounds for both cases as
\begin{equation}\label{eq:int2}
\min\{m_{12},-m_{21}\}\le\theta\le\max\{m_{12},-m_{21}\}.
\end{equation}

\begin{figure}[htbp]
    {\centering
    \caption{The mover event study and the shared-sign bound with two firms}\label{fig:twofirms}
    \begin{tabular}{@{}c@{\hspace{0.01\textwidth}}c@{}}
    (A) Mover event study & (B) Shared-sign bound \\[2pt]
    \includegraphics[width=0.553\textwidth]{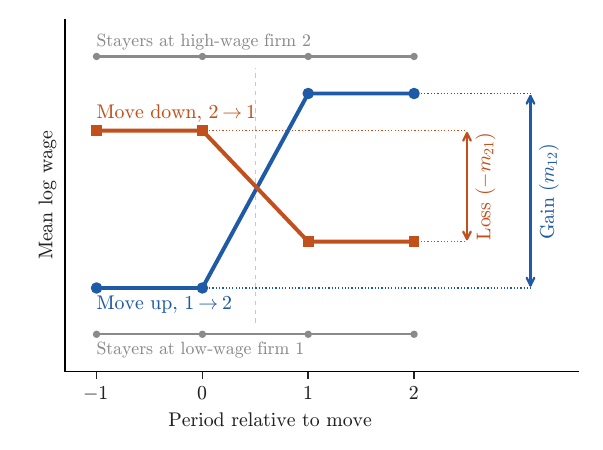} &
    \includegraphics[width=0.437\textwidth]{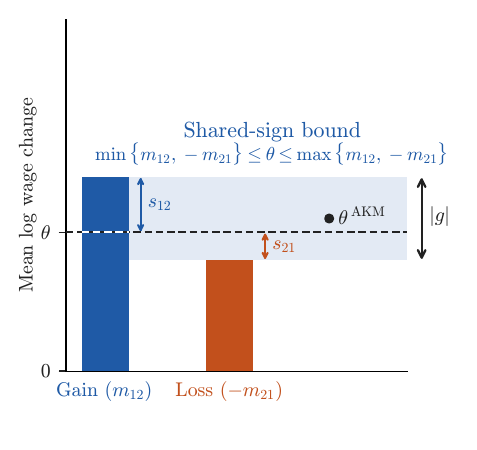}
    \end{tabular}\par}
    \tabnote{This figure plots a hypothetical two-firm example in which selection is positive in both directions. Panel A plots mean log wages before and after a move for movers from firm 1 to firm 2, movers from firm 2 to firm 1, and stayers at each firm. Panel B plots the gain of movers up ($m_{12}$) and the loss of movers down ($-m_{21}$) as bars on the same scale as Panel A. The dashed line marks the gap in firm effects $\theta$, the shaded band is the shared-sign interval, and the dot is the two-period mover estimand $\theta^{\mathrm{AKM}}$ with equal flows.}
\end{figure}

Under a shared sign, the flipping part of selection in \eqref{eq:bias2} can be no larger in magnitude than the common part. Because $s_{12}s_{21}=(\bar s+\check s)(\bar s-\check s)=\bar s^2-\check s^2\ge 0$, we have $|\check s|\le|\bar s|=|g|/2$. Since the midpoint of \eqref{eq:int2} is $(m_{12}-m_{21})/2=\theta+\check s$, the firm effect gap lies within $|g|/2$ of the midpoint. The interval, shaded in Panel~B of Figure~\ref{fig:twofirms}, has width $|g|$ and shrinks to $\theta$ when the figure is symmetric, with exogenous mobility as a special case.

Because $\theta^{\mathrm{AKM}}$ is a weighted average of $m_{12}$ and $-m_{21}$, it also lies inside \eqref{eq:int2}, so the AKM bias is at most $|g|$ in absolute value. A small gap therefore implies a small bias. With equal flows, $\theta^{\mathrm{AKM}}$ is the midpoint of the interval and the bias is at most $|g|/2$. In a sample, we report a confidence set for $\theta$ directly without a pre-test of symmetry.

Whether the two directions share a sign depends on why people move. Appendix~\ref{S-app:roy} discusses job-to-job moves of workers in more detail, and Section~\ref{sec:bhs} discusses an example outside the labor market.

\section{AKM bias in mover networks}\label{sec:sees}

In this section, we extend the two-firm example of Section~\ref{sec:twofirms} to any mover network and ask what the event study tells us about AKM bias.

\subsection{The mover model}\label{sec:model}

Let $\mathcal J=\{1,\dots,J\}$ be the set of firms. We compare wages in two periods of event time, such as the years before and after the year of a move. Period $t=0$ is before the move and period $t=1$ is after it. Worker $i$ works at firm $J_{it}$ in period $t$ and has a potential log wage $y_{it}(k)$ at each firm $k\in\mathcal J$. In defining $y_{it}(k)$, we hold the worker's firm in the other period fixed at its actual value. The observed log wage is $y_{it}=y_{it}(J_{it})$. Although we focus on two periods, our identification results generalize to typical panel AKM models with worker, firm, and year effects, as we discuss in Section~\ref{sec:panel}.

In AKM's additive model, we have
\[
y_{it}(k)=\alpha_i+\psi_k+\varepsilon_{it}\qquad\text{for }k\in\mathcal J,
\]
where $\alpha_i$ is a worker effect, $\psi_k$ is the effect of firm $k$, and $\varepsilon_{it}$ is the wage error, which is the same at every firm. The observed log wage is then $y_{it}=\alpha_i+\psi_{J_{it}}+\varepsilon_{it}$. We specialize the standard setup of \citet{chk2013}, \citet{kss2020}, and \citet[Section~3]{kline2024} to two periods without time-varying covariates. Differencing removes the worker effect, so a worker who moves from firm $j$ to firm $k$ has wage change $\Delta y_i=y_{i1}-y_{i0}=\psi_k-\psi_j+\varepsilon_{i1}-\varepsilon_{i0}$. While we describe the model for log wages and firms, the same model applies to other outcomes and units, such as places and physicians.

Let $\mathcal T$ be a finite set of move types, such as job-to-job and displaced, and let $\tau_i\in\mathcal T$ be worker $i$'s move type. The \emph{mover graph} is the directed graph with the firms as nodes and one \emph{edge} $e=(j,k,\tau)$ whenever the event study has movers of type $\tau\in\mathcal T$ from firm $j$ to firm $k\neq j$. It is a multigraph, because movers of different types between the same two firms are on different edges. Let $\mathcal E$ be the set of edges, and let $\bar e=(k,j,\tau)$ be the reverse of $e$. When the type is clear, we write $j\to k$ for $e$. Worker $i$ moves along edge $e$ if $e_i=e$, where $e_i=(J_{i0},J_{i1},\tau_i)$. The movers along an edge make up one line of the event study, which we call a \emph{cell}.

The \emph{incidence matrix} of the mover graph is the $|\mathcal E|\times J$
matrix $B$ with $(B\psi)_e=\psi_k-\psi_j$ for $e=(j,k,\tau)$. Row $e$ of $B$
holds the differenced firm indicators of each mover along $e$ in the
first-differenced mover regression.\footnote{With one move type, \citet{kline2024} defines the incidence matrix as the
  transpose of $B$. As in \citet{jochmansweidner2019}, the rows of $B$
  correspond to edges.} A \emph{reciprocal pair} is a set $\{e,\bar e\}$ of two
edges in $\mathcal E$. For such a pair with $e=(j,k,\tau)$, we leave $\tau$ implicit, write $p=\{j,k\}$,
and index quantities of $e$ by $jk$ and those of $\bar e$ by $kj$. A
\emph{cycle} is a sequence of distinct edges, each traversed forward or
backward, that returns to its first firm. The \emph{cycle vector}
$c\in\mathbb R^{\mathcal E}$ of a cycle equals $1$ on edges traversed forward, $-1$ on
edges traversed backward, and $0$ elsewhere, so that $B'c=0$. As is standard in the
literature, we compare firm effects only within a connected set.

\begin{assumption}[Connected network]\label{as:connected}
The null space of $B$ is spanned by the vector $\one$ of ones.
\end{assumption}

Assumption~\ref{as:connected} is standard in the literature and holds if and
only if the mover graph is connected when the directions of its edges are
ignored, because $Bv=0$ means that $v_j=v_k$ on every edge.

The effect of a firm can differ across workers. We define the individual effect of firm $k$ relative to firm $j$ as $\beta_i(j,k)=y_{i1}(k)-y_{i1}(j)$. As in Section~\ref{sec:twofirms-sym}, a firm effect is then the mean of individual effects over a subpopulation of workers, which depends on the parameter of interest. For the variance of firm effects in a decomposition of wage inequality, the subpopulation is all workers. For the relative bargaining power of women and men, there is one subpopulation of women and one of men, as in Section~\ref{sec:params}.

Let $W_i$ be the characteristics of worker $i$. We
write $\Pr$ and $\mathrm E$ for probabilities and expectations under the distribution of $(y_{i0}(\cdot),y_{i1}(\cdot),J_{i0},J_{i1},\tau_i,W_i)$ in the population of workers. We fix a set $\mathcal W$ of characteristics with $\Pr(W_i\in\mathcal W)>0$ and call the workers with $W_i\in\mathcal W$ the \emph{subpopulation of interest}.

\begin{definition}[Firm effects]\label{def:psi}
Suppose that $\mathrm E\big[|y_{i1}(k)|\mid W_i\in\mathcal W\big]<\infty$ for every $k\in\mathcal J$. The \emph{firm effects} for $\mathcal W$ are the vector $\psi\in\mathbb R^J$ with $\one'\psi=0$ and
\begin{equation}\label{eq:psiW}
\psi_k-\psi_j=\mathrm{E}\big[\beta_i(j,k)\mid W_i\in\mathcal W\big]\qquad\text{for all }j,k\in\mathcal J.
\end{equation}
\end{definition}

Let $\mu_k=\mathrm E[y_{i1}(k)\mid W_i\in\mathcal W]$ and $\bar\mu=J^{-1}\sum_{l\in\mathcal J}\mu_l$. Because $\beta_i(j,k)=y_{i1}(k)-y_{i1}(j)$, Definition~\ref{def:psi} has the unique solution $\psi_k=\mu_k-\bar\mu$. In AKM's additive model, every worker has $\beta_i(j,k)=\psi_k-\psi_j$, so Definition~\ref{def:psi} gives AKM's firm effects for every $\mathcal W$.\footnote{When effects are not additive, mover coefficients need not be averages of unit-level effects \citep{hull2018,crippa2025}.}

A mover along edge $e=(j,k,\tau)$ has wage change
\[
\Delta y_i=y_{i1}(k)-y_{i0}(j)=\beta_i(j,k)+\Delta u_i,
\]
where \emph{drift} $\Delta u_i=y_{i1}(j)-y_{i0}(j)$ is the change in the mover's potential log wage at $j$. For every edge $e$, let $m_e=\mathrm E[\Delta y_i\mid e_i=e]$ be the mean wage change of its movers. Let \emph{selection} $s_e=m_e-(B\psi)_e$ be the part of that mean that the firm effects for $\mathcal W$ do not explain. In vector form, $m=B\psi+s$. Movers need not belong to the subpopulation of interest. The following lemma shows that selection is their mean drift plus the difference between their mean effect and that of $\mathcal W$.

\begin{lemma}[Cell means]\label{lem:cellmeans}
Suppose that $\Pr(e_i=e)>0$ and $\mathrm E\big[|y_{it}(k)|\mid e_i=e\big]<\infty$ for every $e\in\mathcal E$, $t\in\{0,1\}$, and $k\in\mathcal J$. Then, for every edge $e=(j,k,\tau)$,
\begin{equation}\label{eq:selW}
s_e=\mathrm{E}\big[\Delta u_i\mid e_i=e\big]+\Big(\mathrm{E}\big[\beta_i(j,k)\mid e_i=e\big]-\mathrm{E}\big[\beta_i(j,k)\mid W_i\in\mathcal W\big]\Big).
\end{equation}
\end{lemma}

Lemma~\ref{lem:cellmeans} follows from taking the mean of $\Delta y_i=\beta_i(j,k)+\Delta u_i$ given $e_i=e$ and subtracting \eqref{eq:psiW}.\footnote{If pay at a firm depends on tenure or on a worker's previous firm, the movers along $e$ can have a different mean effect than the subpopulation. This difference is part of selection through the second term of \eqref{eq:selW}.} The lemma holds for every distribution of potential wages and mobility. Hence, the cell means alone do not restrict $\psi$, and every restriction on $\psi$ comes from an assumption on selection.

The main identifying assumption is exogenous mobility. In AKM's additive model, drift is $\Delta u_i=\varepsilon_{i1}-\varepsilon_{i0}$ and the second term of \eqref{eq:selW} is zero, so selection is $s_e=\mathrm E[\varepsilon_{i1}-\varepsilon_{i0}\mid e_i=e]$, as in Section~\ref{sec:twofirms}. In this model, exogenous mobility is usually stated as a strict exogeneity restriction on the wage errors. With two periods and move types, the restriction is
\[
\mathrm E\big[\varepsilon_{it}\mid e_i=e\big]=0\qquad\text{for every }e\in\mathcal E\text{ and }t\in\{0,1\},
\]
which implies $s=0$.

Without additivity, the first term of \eqref{eq:selW} is zero under the parallel trends assumption $\mathrm E[y_{i1}(j)-y_{i0}(j)\mid e_i=e]=0$ for every edge $e=(j,k,\tau)$. When $\mathcal W$ contains every value of $W_i$, the second term is zero if $\beta_i(j,k)$ is independent of $e_i$, which is the assumption of no selection on treatment effects. Because the cell means are functions of the firm effects and selection alone, we say that \emph{exogenous mobility} holds if $s_e=0$ for every $e\in\mathcal E$.

The \emph{flow} $f_e\ge1$ on edge $e$ is the number of movers along $e$ in the data. We let $f=(f_e)_{e\in\mathcal E}$ and $F=\mathrm{diag}(f)$. The data are the movers' wage changes $\Delta y_{e1},\dots,\Delta y_{ef_e}$ in each cell $e$, with mean $\hat m_e=f_e^{-1}(\Delta y_{e1}+\dots+\Delta y_{ef_e})$.

\begin{assumption}[Sampling]\label{as:sampling}
The vectors $(y_{i0}(\cdot),y_{i1}(\cdot),J_{i0},J_{i1},\tau_i,W_i)$ are iid, and for every $e\in\mathcal E$, $0<\Var(\Delta y_i\mid e_i=e)<\infty$.
\end{assumption}

Under Assumption~\ref{as:sampling}, conditional on the flows $(f_e)_{e\in\mathcal E}$, the wage changes in cell $e$ are independent draws from the distribution of $\Delta y_i$ given $e_i=e$, and the wage changes in different cells are independent. Hence, the sample means $\hat m_e$ are independent given $f$, with $\mathrm E[\hat m_e\mid f]=m_e$ and $\Var(\hat m_e\mid f)=\varsigma_e^2$, where $\varsigma_e^2=\Var(\Delta y_i\mid e_i=e)/f_e$. As in \citet{jochmansweidner2019} and \citet{kss2020}, we hold the flows fixed from here on and drop the conditioning from the notation. The cells of the event study and their numbers of movers are then fixed, as when the figure is drawn.

Let $L=B'FB$ be the Laplacian of the mover graph with the flows as edge weights, and let $L^{+}$ be its pseudo-inverse. The two-period mover estimator is OLS of movers' wage changes on the change in their firm indicators, with no intercept or time effects. Adding a constant to every firm effect leaves $B\psi$ unchanged. Hence, we normalize the estimator as in Definition~\ref{def:psi} rather than by setting the effect of a reference firm to zero, as is common in practice. We state results for contrasts $\theta=a'\psi$ with $a'\one=0$, which do not depend on the normalization. Suppose that Assumption~\ref{as:connected} holds. Then, the estimator is
\[
\hat\psi=\arg\min_{\psi:\,\one'\psi=0}\ \sum_{e\in\mathcal E}f_e\big(\hat m_e-(B\psi)_e\big)^2=L^{+}B'F\hat m,
\]
and its population counterpart is $\psi^{\mathrm{AKM}}=L^{+}B'Fm$, so $\mathrm{E}\,\hat\psi=\psi^{\mathrm{AKM}}$ under Assumption~\ref{as:sampling}. We write $\hat\theta=a'\hat\psi$ and $\theta^{\mathrm{AKM}}=a'\psi^{\mathrm{AKM}}$. We refer to $\psi^{\mathrm{AKM}}$ and $\theta^{\mathrm{AKM}}$ as AKM's \emph{estimands} and to $\theta^{\mathrm{AKM}}-\theta$ as the \emph{bias} of AKM.

\subsection{AKM bias and goodness-of-fit tests}\label{sec:bias}

In any mover network, selection splits into a part $B\gamma$ absorbed by the firm effects and a residual $r$.\footnote{With two firms and one move type, $\gamma_2-\gamma_1$ is the bias in \eqref{eq:bias2} and the residual is the symmetry gap shared between the two directions, $r_{12}=f_{21}g/(f_{12}+f_{21})$ and $r_{21}=f_{12}g/(f_{12}+f_{21})$. With unequal flows this split differs from the common and flipping parts in \eqref{eq:bias2}.} Because $m=B\psi+s$, selection is the mean error in each cell of the two-period mover regression, so the bias $\gamma$ is the coefficient vector in the flow-weighted projection of selection on the differenced firm indicators and the residual is what remains.\footnote{The algebra is relatively standard. The bias formula follows from writing the estimator with the pseudo-inverse of $L$, as in \citet{jochmansweidner2019}, and the split is the weighted Hodge decomposition of flows on graphs \citep{jiang2011}, which \citet[Section~3.1]{kline2024} applies to movers' mean wage changes. We apply the split to selection instead, which separates the AKM bias from the residual.} The following lemma represents the AKM bias in terms of selection and shows that sums of the cell means around a cycle depend on selection only through the residual.

\begin{lemma}[Orthogonality and the bias--residual split]\label{prop:split}
Suppose Assumption~\ref{as:connected} holds. (a)
$\psi^{\mathrm{AKM}}-\psi=L^{+}B'Fs$, so that $\psi^{\mathrm{AKM}}=\psi$ if and
only if $B'Fs=0$, and $\theta^{\mathrm{AKM}}-\theta=w's$ with $w=FBL^{+}a$ for every contrast $\theta=a'\psi$. (b) Selection can be written uniquely as $s=B\gamma+r$ with
$\one'\gamma=0$ and $B'Fr=0$, where $\gamma=\psi^{\mathrm{AKM}}-\psi$ and $r=m-B\psi^{\mathrm{AKM}}$. (c) For every cycle vector $c$, $c'm=c'r$.
\end{lemma}

In part (a), the weight $w_e$ is how much one unit of selection on cell $e$ moves $\theta^{\mathrm{AKM}}$. For a given contrast, the weights depend only on the flows and the shape of the network, so they are identified from the data. The vector $w$ is the sensitivity of $\hat\theta$ to the cell means in the sense of \citet{ags2017}, which is exact because the estimator is linear in the cell means.

In part (b), $\gamma$ is the entire bias of AKM's firm effects, and $r$ is the residual of the population fit. By part (a), AKM is unbiased under the \emph{orthogonality condition} $B'Fs=0$ alone, while exogenous mobility requires $s=0$. Component $j$ of $B'Fs$ equals $\sum_{e=(l,j,\tau)\in\mathcal E}f_es_e-\sum_{e=(j,l,\tau)\in\mathcal E}f_es_e$, which is the flow-weighted selection of workers who arrive at firm $j$ minus that of workers who leave it. Orthogonality is $J-1$ linearly independent balance conditions, because the components sum to zero and $B'F$ has rank $J-1$. In comparison, exogenous mobility is one restriction per cell.\footnote{Orthogonality depends on the flows and holds at every flow vector near $f$ only under exogenous mobility. With the subpopulation and the selection in each cell fixed, $B'\mathrm{diag}(f)s=\sum_{e\in\mathcal E}f_es_eB_e'$, where $B_e$ is row $e$ of $B$. This vector is linear in $f$, so it vanishes on an open set of flow vectors only if $s=0$. Under common trends, \citet[Theorem~6.1]{hlmsw2026} show similarly that their adjusted AKM estimand recovers the average effect of each observed move in every population obtained by a small reweighting of movers and stayers only if their exogeneity condition holds and the signed sums of their difference-in-differences around every cycle are zero. Suppose that there is one move type, that $\mathcal W$ contains every value of $W_i$, and that $y_{i1}(k)$ does not depend on the worker's firm in period~$0$. Together with common trends, their two conditions then make selection zero in every cell when their difference-in-differences replaces $m$.}

By Lemma~\ref{prop:split}, $m=B\psi^{\mathrm{AKM}}+r$, and the firm effects
$\psi^{\mathrm{AKM}}$ fit the first term exactly, so only $r$ is left to
test. The cycle vectors span the null space of $B'$, so $m=B\tilde\psi$ for some
$\tilde\psi$ if and only if $c'm=0$ for every cycle vector $c$. That is, the
cycle restrictions are the only restrictions that AKM places on the cell means,
which \citet{kline2024} points out as well, and the restrictions hold if and only if $r=0$.

For each reciprocal pair $p=\{j,k\}$, the common and flipping parts of selection are $\bar s_p=(s_{jk}+s_{kj})/2$ and $\check s_p=(s_{jk}-s_{kj})/2$, as in Section~\ref{sec:twofirms}. A reciprocal pair is a cycle of two edges, and its cycle vector equals $1$ on both edges, so its symmetry gap is
\[
g_p=m_{jk}+m_{kj}=s_{jk}+s_{kj}=r_{jk}+r_{kj}=2\bar s_p.
\]
The common part of selection on each pair depends only on the residual and is identified from the gap. The flipping part $\check s_p=(m_{jk}-m_{kj})/2-(\psi_k-\psi_j)$ depends on the firm effects and is not identified without a restriction on selection.

We use the term \emph{goodness-of-fit test} loosely for any exercise, formal or
visual, that tests something about $r$. There are many examples in the
literature.

\textit{Symmetry and longer cycles.} The event study compares the gain and the loss for a reciprocal pair, which tests whether $g_p=0$. CHK make this comparison for quartiles of coworker pay, and \citet[n.~22]{cck2016} test symmetry of regression-adjusted wage changes for all six pairs of quartiles jointly.\footnote{For groups of firms, the gain and the loss can differ even if $r=0$, because the mix of firms that movers leave and join can differ between the two directions \citep[Section~4.2.2]{hlmsw2026}.} However, symmetry on every pair does not imply that $r=0$. Suppose that there are three firms and one move type, that $m_{12}=m_{23}=m_{31}=1$, and that the mean wage changes in the opposite directions are $-1$. Every symmetry gap is then zero, but the mean wage changes around the cycle $1\to2\to3\to1$ sum to 3. \citet[Section~4.2.1]{hlmsw2026} subtract the mean wage change of stayers at the origin firm from each cell mean and then test the cycle restrictions jointly.

\textit{Overidentification.} The estimated residual $\hat m-B\hat\psi$ has mean $r$. The overidentification test rejects when $(\hat m-B\hat\psi)'F(\hat m-B\hat\psi)$ is large, and \citet[Section~3.2.2]{kline2024} compares a flow-weighted sum of squared residuals with its expected value if $r=0$.

\textit{Binned means.} \citet[Section~3.2.1]{kline2024} bins the cells by AKM's fitted change $(B\hat\psi)_e$ and compares the mean of $\hat m_e$ in each bin with the 45-degree line. The difference is the mean residual in the bin, which estimates the average of $r$ over its cells. \citet{cry2025} instead group areas by their estimated effects and average the residual changes of movers for each pair of origin and destination groups. They then relate these averages to the change in the area effects.

\textit{Comparisons of estimators.} Another possibility is to compare AKM with a different linear estimator $\tilde w'\hat m$ of $\theta$.\footnote{In concurrent work, \citet[Section~4.3]{hlmsw2026} average signed sums of cell means along paths between two firms. Their restricted-path estimators are of this form when the cell means of their difference-in-differences replace $\hat m$.} Such an estimator is unbiased for $\theta$ under exogenous mobility, whatever the value of $\psi$, if and only if $B'\tilde w=a$, which also holds for the weights $w$ of AKM. For every such $\tilde w$, the difference between the means of the two estimators is
\begin{equation}\label{eq:compare}
\mathrm{E}[\tilde w'\hat m]-\mathrm{E}\,\hat\theta=(\tilde w-w)'r,
\end{equation}
because $B'(\tilde w-w)=0$ and $m=B\psi^{\mathrm{AKM}}+r$. Hence, a comparison of the two estimators tests whether $(\tilde w-w)'r=0$. The difference in means also equals $(\tilde w-w)'s$, which is the difference between the biases of the two estimators. Every linear statistic $t'\hat m$ with $B't=0$,
such as an estimated symmetry gap, an estimated cycle sum, or the average residual over a fixed set of cells, is the difference between AKM
and the estimator with weights $w+t$, which is unbiased under exogenous
mobility.

\textit{Match effects.} CHK also estimate a model with a separate effect for each worker--firm match and find that it fits only slightly better than AKM. Let the gain in fit be the fall in the residual sum of squares from AKM to the match model. In the two-period model, twice the gain equals the statistic of the overidentification test plus the sum of squared deviations of the wage changes from their cell means. The second term does not depend on $r$. In Appendix~\ref{S-app:match}, we show for a panel that selection enters the expected gain only through $r$, so selection absorbed by the firm effects does not change it. Hence, the match model can fit only slightly better than AKM even when the bias of AKM is large.

We can think of these examples as (formal or informal) tests of $r=0$, which are
versions of specification tests of AKM's restrictions on the cell
means. However, $r=0$ is neither sufficient nor necessary for unbiased AKM. It
is not sufficient because the firm effects can absorb selection. If $s=Bv$ for
some $v\in\mathbb R^J$, the cell means are $m=B(\psi+v)$, as they would be with
firm effects $\psi+v$ and exogenous mobility.\footnote{Changing the
  subpopulation of interest changes selection by a vector of this form. For
  another subpopulation $\mathcal W'$ with firm effects $\psi^{\mathcal W'}$,
  selection is $s-B(\psi^{\mathcal W'}-\psi)$. The residual
  $r=m-B\psi^{\mathrm{AKM}}$ does not involve the subpopulation. Hence,
  goodness-of-fit tests are the same for $\mathcal W$ and $\mathcal W'$, while
  the bias for $a'\psi^{\mathcal W'}$ is the bias for $a'\psi$ minus
  $a'(\psi^{\mathcal W'}-\psi)$.} Hence, $r=0$, while the AKM bias for
$\theta=a'\psi$ is $a'v$, which can take any value.\footnote{Proposition~A.2 of
  \citet{hlmsw2026} shows that common trends and exogeneity have no testable
  implications in their model. Selection of the form $s=Bv$ can violate common
  trends while exogeneity and additivity hold.}

\begin{example}[Monopsony]\label{ex:monopsony}
Suppose that drift is zero and that movers earn $v_l$ more than the subpopulation of interest at every firm $l$, as in the monopsony example of Section~\ref{sec:twofirms}. That is, $\mathrm E[y_{i1}(l)\mid e_i=e]=\mu_l+v_l$ for every edge $e$ that starts or ends at $l$. Then, $s=Bv$ by Lemma~\ref{lem:cellmeans}, and every symmetry gap is zero. If only firm $2$ pays movers more, AKM overstates $\psi_2-\psi_j$ by $v_2$ for every other firm $j$, even if no worker moves between $j$ and $2$.
\end{example}

The condition $r=0$ is not necessary either. If $B'Fs=0$ and $s\neq0$, then $\theta^{\mathrm{AKM}}=\theta$ by Lemma~\ref{prop:split}(a), while $r=s\neq0$, so that $c'm\neq0$ for some cycle vector $c$. \citet{kline2024} shows that errors of this kind violate AKM's restrictions without biasing its estimates, and reads this as robustness to certain types of confounding trends. The simplest case of orthogonality with nonzero selection is \emph{pairwise balance}, $f_{jk}s_{jk}=f_{kj}s_{kj}$ on every pair, which applies Section~\ref{sec:twofirms}'s two-firm condition pair by pair.\footnote{\citet[117, n.~16]{delarocapuga2017} make this argument for city effects. If selection on wage offers is alike for moves to bigger and to smaller cities and flows between cities of different sizes are roughly balanced, the bias may be small.} When every edge belongs to a reciprocal pair, component $j$ of $B'Fs$ sums $f_{lj}s_{lj}-f_{jl}s_{jl}$ over the pairs $\{j,l\}$ that contain $j$, so orthogonality holds under pairwise balance. On a pair with nonzero selection, $s_{jk}$ and $s_{kj}$ have the same sign, so the symmetry gap is not zero.

\begin{example}[Roy model]\label{ex:balance}
In the two-sector model of \citet{solon1988}, each worker draws an initial job and one offer independently from the same distributions and moves if the offer gives higher utility. Selection is then the movers' mean gain in match quality. Movers gain on average in both directions, so the figure is asymmetric. However, because the initial job and the offer are drawn from the same distributions, movers' total gain in match quality is the same in the two directions at the population flows. That is, pairwise balance holds, and AKM is unbiased. In Appendix~\ref{S-app:roy}, we extend the model to any number of firms. Positive selection in both directions and pairwise balance can both fail on a job ladder.
\end{example}

We formalize the claim that $r=0$ is neither sufficient nor necessary in
Theorem~\ref{thm:ident}, which shows the stronger claim that without a
restriction on selection, the identified set for $\theta$ does not change with
$r$. We describe each assumption on selection by the set
$\mathcal S\subseteq\mathbb R^{\mathcal E}$ of selection vectors that it
allows. For example, exogenous mobility is $\mathcal S=\{0\}$, and no
restriction is $\mathcal S=\mathbb R^{\mathcal E}$.

\begin{definition}[Identified set]\label{def:idset}
The identified set for $\theta=a'\psi$ under $\mathcal S$, given the cell means, is
\[
\Theta_I(\mathcal S)=\big\{a'\tilde\psi:\ \tilde\psi\in\mathbb R^J\text{ and }m-B\tilde\psi\in\mathcal S\big\}.
\]
\end{definition}

That is, every value in $\Theta_I(\mathcal S)$ is the contrast of some $\tilde\psi$ that generates the cell means together with selection $m-B\tilde\psi$ allowed by $\mathcal S$. An empty $\Theta_I(\mathcal S)$ means that no firm effects generate the cell means with selection in $\mathcal S$, in which case the cell means refute the assumption. If the assumption restricts only selection, $\Theta_I(\mathcal S)$ is sharp given all of the data. For every $\tilde\psi$ with $\one'\tilde\psi=0$, the potential wages
\[
\tilde y_{it}(l)=y_{it}+\tilde\psi_l-\tilde\psi_{J_{it}},\qquad l\in\mathcal J,\ t\in\{0,1\},
\]
leave every worker's observed wages unchanged. Because $\tilde y_{it}(l)-\tilde\psi_l$ does not depend on $l$, they satisfy AKM's additive model with firm effects $\tilde\psi$, and selection under them is $m-B\tilde\psi$. Hence, the data restrict $\psi$ only through the cell means.

\begin{theorem}[Identification]\label{thm:ident}
Suppose Assumption~\ref{as:connected} holds, let $\theta=a'\psi$ with $a'\one=0$ and $a\neq0$, let $r=m-B\psi^{\mathrm{AKM}}$ be the residual of Lemma~\ref{prop:split}, and let $\mathcal S_\perp=\{s\in\mathbb R^{\mathcal E}:B'Fs=0\}$. Then,
\begin{enumerate}
\item[(i)] $\Theta_I(\mathbb R^{\mathcal E})=\mathbb R$ for every value of $r$,
\item[(ii)] $\Theta_I(\mathcal S_\perp)=\{\theta^{\mathrm{AKM}}\}$ for every value of $r$, and
\item[(iii)] $\Theta_I(\{0\})=\{\theta^{\mathrm{AKM}}\}$ if $r=0$, and $\Theta_I(\{0\})=\emptyset$ if $r\neq0$.
\end{enumerate}
\end{theorem}

By part (i), every value of $\theta$ is consistent with the cell means in any network if selection is unrestricted, as with two firms in Section~\ref{sec:twofirms}. Hence, whatever the value of $r$, AKM may be unbiased or have any amount of bias. By part (ii), orthogonality identifies $\theta$ as $\theta^{\mathrm{AKM}}$. Neither set depends on $r$, so goodness-of-fit tests are uninformative about $\theta$ in either case.\footnote{Lemma~\ref{prop:split} and Theorem~\ref{thm:ident} are the mover versions of known results on specification tests in moment models. Theorems~1 and~2 of \citet{newey1985} show that under local misspecification, the noncentrality of a specification test depends only on the part of the misspecification that the parameters cannot absorb, and the asymptotic bias of the estimator only on the complementary part.} The residual is informative about $\theta$ only under an assumption that links it to $\gamma$, such as the shared sign in Section~\ref{sec:signed}.

By part (iii), a goodness-of-fit test can refute exogenous mobility, which requires $r=0$ as well as $\gamma=0$. One reason to run these tests could therefore be to test the implications of exogenous mobility, as discussed in Section~\ref{sec:twofirms-bound}. In that case, it is possible to derive the sharp testable implications of the stronger assumptions usually made for AKM, which could give tests with more power. We do not derive them because it is beyond the scope of this paper.

\section{Identification under shared signs}\label{sec:signed}

We have now established that an assumption on selection is necessary to learn about the firm effects from the cell means. In this section, we impose the shared sign of Section~\ref{sec:twofirms} on every reciprocal pair. This assumption includes, for example, exogenous mobility and the match sorting that CHK and many subsequent papers discuss.

\subsection{Bounds on firm effects}\label{sec:shared}

Fix a set $P$ of reciprocal pairs and estimate AKM on their cells. One pair of
firms can have several reciprocal pairs, one for each move type. Until Section~\ref{sec:grouped},
$\mathcal E$ is the set of edges of the pairs in $P$, so
Assumption~\ref{as:connected} requires the pairs in $P$ to connect all
firms. The \emph{graph of pairs} has the firms as nodes and one link for each
pair in $P$, so two pairs between the same two firms form a cycle in it.

\begin{assumption}[Shared sign]\label{as:sign}
For every pair $p=\{j,k\}\in P$, there is $\sigma_p\in\{-1,1\}$ such that $\sigma_p s_{jk}\ge0$ and $\sigma_p s_{kj}\ge0$.
\end{assumption}

The sign $\sigma_p$ can differ across pairs and need not be known to the researcher. In the notation of Definition~\ref{def:idset}, Assumption~\ref{as:sign} allows the selection vectors in $\mathcal S_P=\{s\in\mathbb R^{\mathcal E}:\ s_{jk}s_{kj}\ge0\text{ for every }\{j,k\}\in P\}$. Selection is a mean over the movers in each cell, so the assumption places no sign restriction on the drift or the effect of any individual mover. Note that selection in every cell is relative to the one subpopulation $\mathcal W$ of Definition~\ref{def:psi}. Suppose instead that the subpopulation varies by pair, as with the incumbents of the two firms in each pair. Then, the gaps $\mathrm E[\beta_i(j,k)\mid W_i\in\mathcal W_{jk}]$ can fail to add up along chains of moves, in which case no vector of firm effects has such gaps as its differences.

Consider the case with two firms, one move type $\tau$, and no drift, and let $e=(1,2,\tau)$. Then, $\theta=\psi_2-\psi_1$, and \eqref{eq:selW} gives
\[
s_{12}=\mathrm{E}\big[\beta_i(1,2)\mid e_i=e\big]-\theta\qquad\text{and}\qquad s_{21}=\theta-\mathrm{E}\big[\beta_i(1,2)\mid e_i=\bar e\big].
\]
The shared sign of Assumption~\ref{as:sign} therefore holds if and only if $\theta$ lies between the mean effects of movers up and of movers down. Whether it holds when the subpopulation is all workers then depends on how stayers compare with movers.

\begin{proposition}[Shared-sign bounds]\label{prop:E}
Suppose Assumption~\ref{as:connected} holds, and let $\theta=a'\psi$ with $a'\one=0$. For each pair $p=\{j,k\}\in P$, let $I_p=[\min\{m_{jk},-m_{kj}\},\,\max\{m_{jk},-m_{kj}\}]$ be the interval between the gain of movers up and the loss of movers down.
\begin{enumerate}
\item[(i)] \emph{Pair interval.} The two cells of pair $p$ share a sign if and
  only if $|\check s_p|\le|\bar s_p|$, and if and only if $\psi_k-\psi_j\in
  I_p$. When they share a sign and $g_p\neq0$, the sign is that of $g_p$.
\item[(ii)] \emph{Identified set.} The normalized firm effects consistent with the cell means and Assumption~\ref{as:sign} form the set $\Psi_I=\{\tilde\psi:\ \one'\tilde\psi=0,\ \tilde\psi_k-\tilde\psi_j\in I_p\ \text{for every } p\in P\}$, and the identified set for $\theta$ is $\Theta=\Theta_I(\mathcal S_P)=\{a'\tilde\psi:\ \tilde\psi\in\Psi_I\}$.
\item[(iii)] \emph{No bias.} If $g_p=0$ for every pair, then $\Theta=\{\theta^{\mathrm{AKM}}\}$ when $r=0$, and $\Theta$ is empty otherwise. Hence, $\theta^{\mathrm{AKM}}=\theta$ under Assumption~\ref{as:sign}.
\end{enumerate}
\end{proposition}

Part (i) is the interval \eqref{eq:int2} applied to each pair. The set $\Theta$ is empty if the cell means refute Assumption~\ref{as:sign} and otherwise a closed interval whose ends are the optimal values of two linear programs. If every symmetry gap is zero, a shared sign requires that selection is zero in every cell, so part (iii) follows from Theorem~\ref{thm:ident}(iii). The cell means can then still refute the shared sign, because symmetry on every pair does not imply that $r=0$. In the example with three firms in Section~\ref{sec:bias}, the intervals $I_p$ require $\psi_2-\psi_1=\psi_3-\psi_2=\psi_1-\psi_3=1$, which is impossible because these differences sum to zero.

By part (iii) of Proposition~\ref{prop:E}, a symmetric figure rules out bias under a shared sign. Selection of the form $s=Bv$, as in Example~\ref{ex:monopsony}, has opposite signs in the two directions of every pair on which it is not zero, so the shared sign rules it out unless $s=0$. Symmetry becomes sufficient for unbiased firm effects, although it is still not necessary, as Example~\ref{ex:balance} shows. AKM's estimand can lie outside the identified set in part (ii) only when the graph of pairs has a cycle.\footnote{When the graph of pairs is a tree, the differences $\tilde\psi_k-\tilde\psi_j$ on the $J-1$ pairs can take any values for normalized $\tilde\psi$, so AKM's least-squares problem separates by pair. On each pair, $\psi^{\mathrm{AKM}}_k-\psi^{\mathrm{AKM}}_j=(f_{jk}m_{jk}-f_{kj}m_{kj})/(f_{jk}+f_{kj})$ is a flow-weighted mean of $m_{jk}$ and $-m_{kj}$, so it lies in $I_p$. Hence $\psi^{\mathrm{AKM}}\in\Psi_I$. With a cycle, $\theta^{\mathrm{AKM}}$ can lie outside $\Theta$. Suppose that there are two firms and two move types with equal flows in all four cells, and that the interval is $[0,1]$ for one type and $[0,5]$ for the other. Then, $\Theta=[0,1]$ for $\theta=\psi_2-\psi_1$, but $\theta^{\mathrm{AKM}}=1.5$ because AKM averages the two midpoints.} When it lies outside, the figure shows that AKM is biased for every subpopulation of interest relative to which the shared sign holds on every pair.

A sign known in advance gives the same identified set as the shared sign, unless it is inconsistent with the cell means. Because $s_{jk}+s_{kj}=g_p$ is identified, the common sign on every pair with $g_p\neq0$ is identified as the sign of $g_p$ by part (i). Both selections are zero on a pair with $g_p=0$. That is, the identified set under Assumption~\ref{as:sign} is the identified set under the restriction $\sigma_ps_{jk}\ge0$ and $\sigma_ps_{kj}\ge0$, with $\sigma_p$ equal to the sign of $g_p$ on pairs with $g_p\neq0$ and to either sign on the others. On the other hand, a sign fixed in advance that is opposite to the sign of a nonzero symmetry gap is inconsistent with the cell means. A sign known in advance adds information only on cells without a reverse, such as displaced moves.

A shared sign makes a test of symmetry informative about AKM bias, but reporting AKM only when the test does not reject still suffers from pretest issues. As with tests of pre-trends in difference-in-differences \citep{roth2022}, AKM's confidence interval can then have coverage far below the nominal level. Section~\ref{sec:inference} gives confidence sets for these bounds. They are computed without a preliminary test of the sign or of symmetry. Their coverage is guaranteed only if the set is reported whether or not such a test passes.

\subsection{Common AKM parameters}\label{sec:params}

The framework of Section~\ref{sec:shared} applies to most of the parameters researchers report from AKM. Table~\ref{tab:params} lists the parameters researchers report or reuse. Of the 159 papers in our survey (Appendix~\ref{S-app:survey}), 142 reuse their estimates, and 129 make at least one use listed in the table. For the parameters that are contrasts or contrasts divided by an observed quantity, the identified set follows from Proposition~\ref{prop:E}(ii). The framework also bounds parameters that are not contrasts, such as the variance of firm effects.

\begin{table}[htbp]\centering
\caption{Common AKM parameters}\label{tab:params}
\small
\begin{threeparttable}
\setlength{\tabcolsep}{4pt}
\begin{tabular}{>{\raggedright}p{2.7cm}>{\raggedright}p{4.2cm}>{\raggedright}p{2.6cm}cc>{\raggedright\arraybackslash}p{3.2cm}}
\toprule
 & (1) & (2) & (3) & (4) & (5)\\
Parameter & $\eta(\psi)$ & Empirical use & Papers & Prop. & Bound\\
\midrule
Gap between group means & $\sum_{j\in g'}\frac{q_j}{p_{g'}}\psi_j-\sum_{j\in g}\frac{q_j}{p_g}\psi_j$ & Reading the event study & --- & \ref{prop:E}(ii) & Sharp interval\\
Slope of effects on a characteristic $x$ & $\sum_jq_j(x_j-\bar x)\psi_j/\Var_q(x)$ & Rent sharing; city-size premiums & 78 & \ref{prop:E}(ii) & Sharp interval\\
Gap decomposition & $\sum_j(q^A_j-q^B_j)\psi_j$ & Gender, racial, displaced-worker gaps & 29 & \ref{prop:E}(ii) & Sharp interval\\
Place share & $(\Psi_{\rm high}-\Psi_{\rm low})/(\bar y_{\rm high}-\bar y_{\rm low})$, or $\Cov_q(\bar y_j,\psi_j)/\Var_q(\bar y_j)$ & Geographic variation & 18 & \ref{prop:E}(ii) & Sharp interval\\
Covariance share & $\sum_jq_j(\bar y_j-\bar y)\psi_j/\Var(y)$ & Firm share, sorting term split equally between workers and firms & 15 & \ref{prop:E}(ii) & Sharp interval\\
Ratio of two contrasts & $\sum_ja_j\psi^F_j/\sum_ja_j\psi^M_j$ & Relative bargaining power & 32 & \ref{prop:params}(i) & Sharp interval if the denominator has one sign\\
Variance; variance share & $\sum_jq_j(\psi_j-\bar\psi)^2\ [/\Var(y)]$ & Headline decomposition & 84 & \ref{prop:params}(ii) & Floor (Corollary~\ref{cor:floor}); upper end at a vertex with firm-level pairs\\
Covariance of firm pay with the rest of pay (sorting) & $\sum_jq_j(\bar y_j-\bar y)\psi_j-\sum_jq_j(\psi_j-\bar\psi)^2$ & Worker--firm sorting & 69 & \ref{prop:params}(ii) & Concave: upper end a convex program, lower end at a vertex\\
Slope of an outcome on effects & $\frac{\sum_jq_j(\bar z_j-\bar z)\psi_j}{\sum_jq_j(\psi_j-\bar\psi)^2}$ & Separations, other outcomes & 71 & \ref{prop:params}(ii) & Range over $\Psi_I$ if the variance is positive throughout\\
\bottomrule
\end{tabular}
\tabnote{This table lists the parameters researchers report or reuse, each as a function of the firm effects, and the result that bounds it. $q_j$ is firm $j$'s share of person-years, $p_g$ the share of group $g$, $\Psi_g$ and $\bar y_g$ the $q$-weighted means of $\psi_j$ and $\bar y_j$ in group $g$, $\bar y_j$ and $\bar z_j$ firm means of log wages and of an outcome $z$, and $q^A_j$ and $q^B_j$ the shares of group $A$'s and group $B$'s person-years at firm $j$. $\bar x$, $\bar y$, $\bar z$, and $\bar\psi$ are the $q$-weighted means of $x_j$, $\bar y_j$, $\bar z_j$, and $\psi_j$. $\Var_q$ and $\Cov_q$ weight firms by $q_j$, and $a_j=q_j(x_j-\bar x)$. $\psi^F$ and $\psi^M$ are the firm effects of two groups of workers, such as women and men. Regressions include an intercept. ``Papers'' counts papers in the survey of Appendix~\ref{S-app:survey} with at least one use of each kind. Gaps between groups of people are counted as gap decompositions and gaps between groups of places as place shares.}
\end{threeparttable}
\end{table}

Let $\eta(\psi)$ be a parameter that depends on the firm effects and possibly on observed quantities, such as the share $q_j$ of person-years at firm $j$ and the firm's mean log wage $\bar y_j$. To define its identified set, we replace $a'\tilde\psi$ in Definition~\ref{def:idset} by $\eta(\tilde\psi)$ and impose the normalization $\one'\tilde\psi=0$ of Definition~\ref{def:psi}. The normalization does not matter for the parameters in Table~\ref{tab:params}, because their values do not change when a constant is added to all firm effects.

\begin{proposition}[Ratios and nonlinear parameters]\label{prop:params}
Suppose Assumptions~\ref{as:connected} and~\ref{as:sign} hold.
\begin{itemize}
\item[(i)] If $\eta(\psi)=a'\psi/b'\psi$ with $a'\one=b'\one=0$ and $b'\tilde\psi>0$ throughout $\Psi_I$, the identified set for $\eta(\psi)$ is an interval whose ends are the optimal values of two linear programs.
\item[(ii)] If $\eta$ is any continuous function of the firm effects and observed data, its identified set is the closed interval $\{\eta(\tilde\psi):\tilde\psi\in\Psi_I\}$. If $\eta$ is convex, the lower end is the optimal value of a convex program and the upper end is attained at a vertex of $\Psi_I$.
\end{itemize}
\end{proposition}

Each parameter in Table~\ref{tab:params} except the ratio is a function of the firm effects for one subpopulation, and we bound it under the shared sign for that subpopulation. For the ratio, we use the cell means of each group's own movers and assume the shared sign for each group. Proposition~\ref{prop:params}(i) then applies to the vector $(\psi^F,\psi^M)$ with $\one'\psi^F=\one'\psi^M=0$ when each group's pairs connect all firms and the denominator is positive throughout the identified set.

The parameters that researchers report most often are the variance of firm effects and its share of wage variance. Because the variance is a convex quadratic function of the firm effects, we can compute the lower end of its identified set by minimizing it over $\Psi_I$, as in Proposition~\ref{prop:params}(ii). In the following corollary, we give a lower bound in closed form that follows from a positive lower bound on the gap between the mean effects of two groups of firms.

\begin{corollary}[Variance floor]\label{cor:floor}
Let $V=\sum_jq_j(\psi_j-\bar\psi)^2$ with $\bar\psi=\sum_jq_j\psi_j$, and for a group $g$ of firms, let $p_g=\sum_{j\in g}q_j$ and $\Psi_g=\sum_{j\in g}q_j\psi_j/p_g$. Let $\theta_L$ be a lower bound on the gap $\Psi_h-\Psi_g$ between two disjoint groups $g$ and $h$. If $\theta_L>0$, then $V\ge\theta_L^2\,p_gp_h/(p_g+p_h)$. Given only this bound on the gap, the floor is attained when firms within each of the two groups share one effect, $\Psi_h-\Psi_g=\theta_L$, and every other firm's effect equals $(p_g\Psi_g+p_h\Psi_h)/(p_g+p_h)$. Dividing the floor by $\Var(y)$ gives a floor on the firm share of wage variance.
\end{corollary}

The variance also has a finite upper bound, because $\Psi_I$ is bounded when the pairs in $P$ connect all firms. Proposition~\ref{prop:params}(ii) applies to the sorting term as well and, if the variance is positive throughout $\Psi_I$, to the slope of a regression on firm effects. Both of these parameters combine a covariance with the variance. For each of them, we evaluate the covariance and the variance at the same vector in $\Psi_I$, because separate bounds on the two would give only an outer bound. Note that the sorting term equals $\Cov(\alpha_i,\psi_{J_{it}})$ only if the wage error is uncorrelated with firm effects.

Suppose that all workers were paid their wage at a common reference firm. Even with constant effects, the fall in wage variance would generally differ from the variance of firm effects. This fall is the variance of workers' own gains relative to the reference firm plus twice the covariance of these gains with pay at that firm.\footnote{For a related reallocation exercise, \citet{blm2019} compare a variance decomposition with the change in earnings variance under random reassignment of workers across firms.} With many firms, the workers at each firm are a different subpopulation, so Propositions~\ref{prop:E} and~\ref{prop:params} do not generally bound these moments without further restrictions.

\subsection{Panel AKM}\label{sec:panel}

Most applications estimate AKM on a panel with worker, firm, and year effects. The identification results of Section~\ref{sec:sees} and the bounds of this section carry over to panel AKM. We condition on its regressors, assume that its estimated firm effects are unique up to a constant, and let $\theta^{\mathrm P}$ be the mean of its estimate of $\theta$.

The two-period mover estimator is least squares on the wage changes around a move. After its estimated year effects are subtracted, panel AKM is least squares on the wage changes between every two observations of the same worker, weighted by the inverse of the worker's number of observations. Hence, by Proposition~\ref{S-prop:Spanel}(d), Lemma~\ref{prop:split} and Theorem~\ref{thm:ident} hold for panel AKM with these pairs of observations in place of the moves. Selection again splits into the bias of panel AKM and a residual. Goodness-of-fit tests of panel AKM can detect only the residual.

The bounds of Sections~\ref{sec:shared} and~\ref{sec:params} are for the firm effects themselves, so they do not depend on how AKM is estimated. Under Assumption~\ref{as:sign}, the identified set for $\theta$ is still $\Theta$, and the identified set for the bias $\theta^{\mathrm P}-\theta$ of panel AKM is $\{\theta^{\mathrm P}-t:t\in\Theta\}$.\footnote{In a panel, drift in the cell means includes the change in year effects around a move, less any trend subtracted from the wage changes.} Hence, panel AKM is biased if $\theta^{\mathrm P}$ lies outside $\Theta$.

A symmetric figure still identifies $\theta$ under the shared sign, because $\Theta=\{\theta^{\mathrm{AKM}}\}$. The bias of panel AKM is then the difference $\theta^{\mathrm P}-\theta^{\mathrm{AKM}}$ between the two estimands, which is identified. They can differ because panel AKM also uses wage changes over longer horizons, gives more weight to workers with longer spells, and estimates year effects from all workers, including stayers. In Appendix~\ref{S-app:panel}, we give examples in which the figure is symmetric and panel AKM is biased.

\section{Inference}\label{sec:inference}

For each vector of signs, we use the conditional $\chi^2$ test of \citet{coxshi2023} to test whether a value of the parameter is consistent with the inequalities of Assumption~\ref{as:sign} under those signs. The confidence set consists of the values that the test accepts for at least one vector of signs.

\subsection{Confidence sets}\label{sec:cs}

Let $\hat m$ be the vector of estimated cell means on the edges of the pairs in $P$. Under Assumption~\ref{as:sampling}, its covariance matrix $\Sigma$ is diagonal with entries $\varsigma_e^2$. For simplicity, we discuss inference under $\hat m\sim N(m,\Sigma)$ with $\Sigma$ known, but the results also hold asymptotically with an estimate of $\Sigma$, as $\min_ef_e\to\infty$ for fixed firms and cells.\footnote{This holds when each $\varsigma_e^2$ is estimated by the sample variance of the wage changes in cell $e$ divided by $f_e$, under the conditions of \citet{coxshi2023} that we state in Appendix~\ref{S-app:inference}.} For a contrast $\theta=a'\psi$ with $a'\one=0$, a value $\theta_0$, and a sign $\sigma_p\in\{-1,1\}$ for each pair $p\in P$, let
\begin{equation}\label{eq:CS}
T_\sigma(\theta_0)=\min_{\mu,\tilde\psi}\ (\hat m-\mu)'\Sigma^{-1}(\hat m-\mu)\quad\text{subject to}\quad a'\tilde\psi=\theta_0\ \text{ and }\ \sigma_p\big(\mu_e-(B\tilde\psi)_e\big)\ge0
\end{equation}
for both edges $e$ of every pair $p\in P$. The inequalities are those of Assumption~\ref{as:sign} with $\mu$ in place of $m$.

Let $\hat r_\sigma(\theta_0)$ be the number of linearly independent restrictions that the inequalities binding at every minimizing $\tilde\psi$ place on $\mu$.\footnote{The exact formula is given in Appendix~\ref{S-app:inference}.} The test for $\sigma$ rejects $\theta_0$ when $T_\sigma(\theta_0)>\chi^2_{\hat r_\sigma(\theta_0),1-\alpha}$, where $\chi^2_{d,1-\alpha}$ is the $1-\alpha$ quantile of the $\chi^2$ distribution with $d$ degrees of freedom and $\chi^2_{0,1-\alpha}=0$. The confidence set for $\theta$ is the set of values that the test accepts for at least one sign vector,
\[
\hat\Theta=\bigcup_{\sigma\in\{-1,1\}^P}\big\{\theta_0\in\mathbb R:\ T_\sigma(\theta_0)\le\chi^2_{\hat r_\sigma(\theta_0),1-\alpha}\big\}.
\]

For the variance and other parameters that are not contrasts, we start from a confidence set for the whole vector $\psi$. To test a vector $\tilde\psi$ with $\one'\tilde\psi=0$, we hold it fixed in \eqref{eq:CS}, drop the restriction $a'\tilde\psi=\theta_0$, and let $T_\sigma(\tilde\psi)$ be the minimum over $\mu$. Each inequality then restricts a different cell, so $\hat r_\sigma(\tilde\psi)$ is the number of binding inequalities. The confidence set consists of the vectors that the test accepts for at least one sign vector,
\[
\hat{\mathcal A}=\bigcup_{\sigma\in\{-1,1\}^P}\big\{\tilde\psi:\ \one'\tilde\psi=0,\ T_\sigma(\tilde\psi)\le\chi^2_{\hat r_\sigma(\tilde\psi),1-\alpha}\big\}.
\]
For a parameter $\eta(\psi)$ as in Proposition~\ref{prop:params}, the confidence set is
\[
\hat\Theta_\eta=\big\{\eta(\tilde\psi):\ \tilde\psi\in\hat{\mathcal A}\text{ and }\eta(\tilde\psi)\text{ is defined}\big\}.
\]
The confidence set for a ratio can be unbounded, because the denominator can be arbitrarily close to zero on $\hat{\mathcal A}$ even if it is positive throughout $\Psi_I$.

\begin{proposition}[Coverage]\label{prop:csfirm}
Suppose that Assumption~\ref{as:sign} holds, that $\hat m\sim N(m,\Sigma)$ with $\Sigma$ known and nonsingular, and that $0<\alpha<1/2$.
\begin{enumerate}
\item[(i)] $\Pr(\theta\in\hat\Theta)\ge1-\alpha$.
\item[(ii)] $\Pr(\psi\in\hat{\mathcal A})\ge1-\alpha$, and hence $\Pr(\eta(\psi)\in\hat\Theta_\eta)\ge1-\alpha$ for every function $\eta$ of the firm effects that is defined at $\psi$.
\end{enumerate}
\end{proposition}

The signs do not have to be known because the confidence set is the union under
all possible sign vectors, and under Assumption~\ref{as:sign} one of them is
true. At the true parameter, the test for the true sign vector has level
$\alpha$. Because the confidence set contains every value that this test
accepts, it covers the true parameter with probability at least $1-\alpha$,
without a correction for multiple testing. Note that the coverage in part (ii)
holds simultaneously for every function of the firm effects that is defined at
$\psi$.

Although knowing the signs does not change the identified set, as discussed in Section~\ref{sec:shared}, it generally gives a smaller confidence set. The test for the known sign vector is then enough, while $\hat\Theta$ also contains the values that the test accepts only for other sign vectors. The two sets coincide when the symmetry gaps are large relative to their standard errors, because the test then rejects every value for the other sign vectors. However, the smaller confidence set can fail to cover the true parameter if the sign of any pair is wrong, while $\hat\Theta$ remains valid.

We also report a specification test, which rejects Assumption~\ref{as:sign} when the test without the restriction $a'\tilde\psi=\theta_0$ rejects for every $\sigma$. We report it whether or not it rejects, because the confidence set can be short when the restrictions are close to rejection even if the data are not precise \citep{andrewskwon2024}. Like the goodness-of-fit tests in Section~\ref{sec:bias}, the specification test can refute an assumption on selection but cannot confirm it. Note that it does not necessarily reject when the plug-in intervals of the pairs have no common solution, which can happen because of sampling error even when Assumption~\ref{as:sign} holds.

\textit{Set estimate.} Beside each confidence set we report a set estimate, which is the set of parameter values at which $\min_\sigma T_\sigma$ is smallest. It equals the bounds implied by the cell means closest to $\hat m$ that satisfy the restrictions for some sign vector. Under Assumption~\ref{as:sign}, it is consistent for the identified set by Theorem~3.2 of \citet{chernozhukovhongtamer2007}.\footnote{The limit is $\min_ef_e\to\infty$ for fixed firms and cells. The theorem requires that the minimizers approximate the whole identified set, which need not hold in general. This condition holds here because the closest cell means that satisfy the restrictions converge to $m$ and the bounds are continuous in the cell means.}

\subsection{Grouped event studies}\label{sec:grouped}

The confidence sets in Section~\ref{sec:cs} rely on a limit with fixed cells and
many movers in every cell, which likely does not provide a good approximation in
typical datasets. Larger samples usually have movers between more pairs of firms, and most of these cells have few movers, so their mean wage changes need not be approximately normal \citep[n.~14]{kline2024}. In addition, many pairs of firms have movers in one direction only, and Assumption~\ref{as:sign} places no restriction on their cells. Even for the reciprocal pairs, the union over the $2^{|P|}$ sign vectors is hard to compute when there are many of them.

We aggregate the cells to a group level, following standard practice. Researchers usually plot the mean wage changes of movers between quartiles of estimated firm pay. With one move type, there are then at most six pairs and 64 sign vectors however large the sample is, and the number of movers in each grouped cell grows with the sample. The limit in Section~\ref{sec:cs} is therefore more plausible for the grouped cells. We treat the groups as fixed, so they should be formed independently of the cell means, for example from AKM estimates on other workers. Otherwise, the group of a firm depends on the wage changes of its own movers.

\textit{Grouped cells.} Fix a partition of firms into groups and a move type, and let $q_j$, $p_g$, and $\Psi_g$ be as in Corollary~\ref{cor:floor}. For groups $g\neq h$, let $\pi_{jk}$ be the share of movers from $g$ to $h$ in the population who move from firm $j$ to firm $k$, and let $M_{gh}=\sum_{j\in g,\,k\in h}\pi_{jk}m_{jk}$ be their mean wage change. Summing $m_{jk}=\psi_k-\psi_j+s_{jk}$ with the shares $\pi_{jk}$ gives
\begin{equation}\label{eq:Mgh}
M_{gh}=\Psi_h-\Psi_g+S_{gh}+C_{gh},
\end{equation}
with selection $S_{gh}=\sum\pi_{jk}s_{jk}$ and composition $C_{gh}=\sum\pi_{jk}\big[(\psi_k-\Psi_h)-(\psi_j-\Psi_g)\big]$. Composition is zero if the firms that movers leave and join have, on average, the mean effects of their groups. If they do not, the grouped figure can be asymmetric even when AKM fits every pair of firms. \citet[Section~4.2.2]{hlmsw2026} make this point by writing the grouped event study as an average of sums over reciprocal pairs of firms plus a difference in composition. To bound the gap $\Psi_h-\Psi_g$ by the gain and the loss in a grouped figure, we therefore need a shared sign for selection and composition together. Let $P_G$ be a set of pairs of groups with movers in both directions.

\begin{assumption}[Grouped shared sign]\label{as:groupsign}
For every pair $\{g,h\}\in P_G$, there is $\sigma\in\{-1,1\}$ such that $\sigma(S_{gh}+C_{gh})\ge0$ and $\sigma(S_{hg}+C_{hg})\ge0$.
\end{assumption}

As in Proposition~\ref{prop:E}(i), Assumption~\ref{as:groupsign} holds on a pair if and only if $\Psi_h-\Psi_g$ lies between $M_{gh}$ and $-M_{hg}$. When the pairs in $P_G$ connect all groups, we obtain the identified set for any contrast of the group means from these intervals, as in part (ii). If every group is a single firm, composition is zero and Assumption~\ref{as:groupsign} is Assumption~\ref{as:sign}.

Assumption~\ref{as:groupsign} can fail even when Assumption~\ref{as:sign} holds for every pair of firms, because averaging can reverse a shared sign. Suppose that composition is zero and that two pairs of firms each account for half of the movers in each direction. If selection in the two directions is $(4,1)$ on one pair and $(-1,-4)$ on the other, it averages $1.5$ in one direction and $-1.5$ in the other. Composition can also have opposite signs in the two directions. Suppose that selection is zero and that the gap between two groups is 10, but that movers in both directions move between firms whose effects differ by 14 on average. Then, $C_{gh}=4$ and $C_{hg}=-4$, so the figure is symmetric but the interval contains only 14. Finally, grouped cells include moves between firms with movers in one direction only, on which Assumption~\ref{as:sign} places no restriction.

Lemma~\ref{S-lem:Sagg} in Appendix~\ref{S-app:groups} gives sufficient conditions for Assumption~\ref{as:groupsign}. Average selection has a shared sign if selection has the same sign in every firm cell of the group pair. Suppose instead that selection on each pair of firms has one sign in the directions with movers. It is then enough that, under the weights in the lemma, this sign is uncorrelated with the share of the pair's selection that falls on the move from $g$ to $h$. Assumption~\ref{as:groupsign} then holds if composition does not reverse the shared sign in either direction. Because researchers commonly use grouped event studies to address concerns about AKM's assumptions, one could argue that they already make assumptions of this kind implicitly.

\textit{Sensitivity analysis.} Because a shared sign can fail at the group level even when it holds at the firm level, we also consider violations of Assumption~\ref{as:groupsign} by up to a slack $\omega\ge0$. That is, we only require $\sigma(S_{gh}+C_{gh})\ge-\omega$ and $\sigma(S_{hg}+C_{hg})\ge-\omega$, which moves each end of the interval between $M_{gh}$ and $-M_{hg}$ out by $\omega$. We report confidence sets at several values of $\omega$. The \emph{breakdown value} of a conclusion is the infimum of the slacks at which the identified set no longer implies it \citep{klinesantos2013,mastenpoirier2020}. Suppose, for example, that $P_G$ contains one pair of groups and that $M_{gh}\ge-M_{hg}>0$. The identified set for $\Psi_h-\Psi_g$ at slack $\omega$ is then $[-M_{hg}-\omega,\,M_{gh}+\omega]$. Its lower end reaches zero when the slack equals the mean loss $-M_{hg}$ of movers from $h$ to $g$, so this loss is the breakdown value of the conclusion $\Psi_h-\Psi_g>0$.

A violation can come from selection whose sign differs within a group pair, from composition, or from both, and the grouped means do not separate these sources. To obtain a benchmark for $\omega$, we consider composition alone. If average selection has a shared sign, as under Lemma~\ref{S-lem:Sagg}(i) or (ii), the assumption holds at slack $\omega$ whenever $|C_{gh}|\le\omega$ in every cell. In Appendix~\ref{S-app:sensitivity}, we define the slack that composition would require if AKM's estimates were the true firm effects and selection were zero.

\textit{Confidence sets.} Let $M$ be the vector of grouped means on the cells of the pairs in $P_G$, let $\hat M$ be its estimate, and let $\Sigma$ be the covariance matrix of $\hat M$ given the number of movers in each of these cells. The origin and destination firms of these movers are then random, so $\Sigma$ includes the variation of the cell means $m_{jk}$ within each grouped cell. The usual clustered estimate of $\Sigma$, computed from deviations from the grouped means, includes this variation. We define the statistic \eqref{eq:CS} with groups in place of firms, $\hat M$ in place of $\hat m$, $P_G$ in place of $P$, and $-\omega$ in place of zero in the inequalities. The confidence set $\hat\Theta$ for a contrast $b'\Psi$ of the group means with $b'\one=0$, the specification test, and the set estimate are then as in Section~\ref{sec:cs}. We recompute them at each stated $\omega$, because the inequalities that bind and the degrees of freedom can change with $\omega$.

\textit{Variation within groups.} The grouped figure directly bounds the gap between two group means. Other parameters also depend on how firm effects vary within groups. For a contrast $\theta=a'\psi$ with $a'\one=0$, let $x_j=a_j/q_j$ be the weight of firm $j$ per unit of employment, and let $A_g=\sum_{j\in g}a_j$. We can write the contrast as the sum of a part between groups and a part within them,
\[
\theta=\sum_gA_g\Psi_g+R(\psi),\qquad R(\psi)=\sum_gp_g\Cov_g(x,\psi),
\]
where $\Cov_g$ and $\Var_g$ are the covariance and variance within group $g$ under the weights $q_j/p_g$. Similarly, the variance of firm effects in Corollary~\ref{cor:floor} is
\[
V=V_B(\Psi)+W(\psi),\qquad V_B(\Psi)=\sum_gp_g\Big(\Psi_g-\sum_hp_h\Psi_h\Big)^2,\qquad W(\psi)=\sum_gp_g\Var_g(\psi).
\]
The grouped cells restrict the group means but not the deviations of firm effects from them, as we show in Proposition~\ref{S-prop:groups}. The floor of Corollary~\ref{cor:floor} does not depend on these deviations, because it uses only the between part. For other parameters, we take the within parts of AKM's estimand as the reference and assume that, for a stated $\delta\ge0$,
\begin{equation}\label{eq:tau}
\big|R(\psi)-R(\psi^{\mathrm{AKM}})\big|\le\delta s_x\qquad\text{and}\qquad\big|W(\psi)^{1/2}-W(\psi^{\mathrm{AKM}})^{1/2}\big|\le\delta,
\end{equation}
where $s_x=\big(\sum_gp_g\Var_g(x)\big)^{1/2}$ and $\delta$ is in the units of the outcome. We use each restriction only for the parameters that depend on that within part. By Lemma~\ref{S-lem:Stau}, both hold if the AKM bias has a standard deviation of at most $\delta$ within every group. Our benchmark is $\delta=0$, under which the within parts are those of AKM's estimand, although the effects of individual firms can still differ from AKM's. We also take $\delta=0$ when every group is a single firm, because both within parts are then zero. In the application, we raise $\omega$ and $\delta$ one at a time, holding the other at zero.

For a contrast $\theta=a'\psi$ whose weights vary within groups, we take $b_g=A_g$, so that $b'\Psi$ is the between part of $\theta$. For $V_B$ and other functions of the group means that are not contrasts, we fix the whole vector $\tilde\Psi$ in the statistic for grouped cells in place of the restriction $b'\tilde\Psi=\theta_0$. Each binding inequality then restricts a different cell, so $\hat r_\sigma$ is the number of binding inequalities. Let $\hat{\mathcal A}$ be the set of vectors $\tilde\Psi$ that this test accepts for at least one $\sigma$. The confidence sets for $\theta$ and for the variance $V$ are
\begin{equation}\label{eq:CSparams}
\begin{aligned}
\hat\Theta_\theta&=\big\{t+R(\psi^{\mathrm{AKM}})+v:\ t\in\hat\Theta,\ |v|\le\delta s_x\big\},\\
\hat\Theta_V&=\big\{V_B(\tilde\Psi)+w:\ \tilde\Psi\in\hat{\mathcal A},\ w\ge0,\ \big|w^{1/2}-W(\psi^{\mathrm{AKM}})^{1/2}\big|\le\delta\big\}.
\end{aligned}
\end{equation}
In the application we replace $R(\psi^{\mathrm{AKM}})$ and $W(\psi^{\mathrm{AKM}})$ with leave-out estimates of the within parts of panel AKM's estimand, which Appendix~\ref{S-app:groups} uses as the reference in a panel, and treat them as known. The leave-out estimator of \citet{kss2020} assumes that the conditional mean of panel AKM is correct and can be biased under selection, so we use its estimates as benchmarks. Their sampling error can be added with a union bound, as in Remark~\ref{S-rem:Stau}.

\begin{proposition}[Coverage with grouped cells]\label{prop:cs}
Suppose that Assumption~\ref{as:groupsign} holds at slack $\omega$, that $\hat M\sim N(M,\Sigma)$ with $\Sigma$ known and nonsingular, and that $0<\alpha<1/2$.
\begin{enumerate}
\item[(i)] $\Pr(b'\Psi\in\hat\Theta)\ge1-\alpha$.
\item[(ii)] $\Pr(\Psi\in\hat{\mathcal A})\ge1-\alpha$.
\item[(iii)] If \eqref{eq:tau} holds, then $\Pr(\theta\in\hat\Theta_\theta)\ge1-\alpha$ and $\Pr(V\in\hat\Theta_V)\ge1-\alpha$.
\end{enumerate}
\end{proposition}

With an estimated covariance matrix, the coverage holds in the limit if, as the number of movers in every grouped cell grows with the groups fixed, the grouped means are jointly asymptotically normal and the covariance matrix is estimated consistently.\footnote{Appendix~\ref{S-app:inference} gives these conditions.}

\section{Applications}\label{sec:apps}

We first show how to bound differences in firm pay using only published tables of wage changes and mover counts. We then use microdata on Russian public procurement from \citet{bhs2023} to compute bounds and confidence sets for quartile gaps, regression slopes, and standard-deviation shares.

\subsection{Published tables}\label{sec:published}

Nine firm papers in our survey report raw mean wage changes and mover counts in both directions between the highest and lowest groups of jobs ranked by coworker pay or estimated firm effects. We illustrate the bounds using eight tables from six of these papers.\footnote{The papers are CHK, \citet{cck2016}, \citet{macis2016}, \citet{bruns2019}, \citet{lmw2020}, and \citet{casarico2024}. We use raw wage changes because all six papers report them. Raw changes include ordinary wage growth, so selection includes that growth. \citet{cck2016} and \citet{bruns2019} also report changes net of wage growth predicted from stayers. In the samples we use from these papers, the bounds from the netted changes are inside the raw bounds.} The data are from Germany, Portugal, Italy, and Washington State. We bound the difference in mean firm effects between the top and bottom quartiles by imposing the grouped shared sign of Assumption~\ref{as:groupsign} on this pair. For example, in CHK 2002--09 movers from the bottom to the top quartile gain 47 log points while movers from the top to the bottom lose 35, so the mean firm effect is 35 to 47 log points higher in the top quartile than in the bottom. Across the papers, the lower bound on this top--bottom difference ranges from 9 to 36 log points and the width of the bounds is 10 to 25 log points. In Appendix~\ref{S-app:published}, we report the sources, the bounds for each table and the directional flows, and compute bounds on firm inequality shares. We obtain informative lower bounds on firm covariance shares, whereas lower bounds on firm variance shares are relatively small without microdata to measure within-quartile dispersion or group weights.

\subsection{Russian public procurement}\label{sec:bhs}

We next apply our method to microdata from \citet[hereafter BHS]{bhs2023}, where we can estimate within-quartile dispersion and observe frequent switches on both sides of the market. BHS study why Russian organizations, such as schools and hospitals, pay different prices for standardized off-the-shelf goods, and estimate an additive log-price equation with bureaucrat (i.e., procurement officer), organization, and good and month fixed effects on 11.3 million purchases.\footnote{The purchases involve 37,722 bureaucrats and 44,560 organizations. We use BHS's analysis sample of 616 connected sets, each with at least three bureaucrats and organizations. Effects are comparable only within a connected set, so, as in BHS, we normalize them to mean zero in each set and pool the sets. Every switch compares two partners in the same set.} We bound three parameters of the kinds AKM papers report in Table~\ref{tab:params}: the gap between top-quartile and bottom-quartile effects, the slope on mean prices (Table~\ref{tab:params}'s place share), and the variance of effects, which BHS report as a standard deviation share of price dispersion.

To check exogenous mobility, BHS present a figure of the mover event study of organizations switching bureaucrats, which is possible because during the sample period an organization works with 5.6 bureaucrats on average. To complement this, we build an event study of bureaucrats switching organizations, since a bureaucrat works with 6.6 organizations on average. As in BHS, we group bureaucrats and organizations into quartiles each half-year and assign them by leave-out mean prices; each mover event compares prices just before and just after the switch.\footnote{We weight each switch equally while BHS weight switches by their purchases, and when a unit buys through several partners in overlapping spells we assign each purchase to its own spell. Appendix~\ref{S-app:bhs} discusses these choices and shows the results with BHS's weights and week positions and with all price controls estimated away from switches. Bureaucrat effects are averages over all organizations and organization effects are averages over all bureaucrats, the populations of Section~\ref{sec:model}.}

\begin{figure}[htbp]
    {\centering
    \caption{Event studies in Russian public procurement}\label{fig:bhs}
    \begin{tabular}{@{}c@{}}
    \hspace{0.03\textwidth}(A) Bureaucrat effects \\[2pt]
    \includegraphics[width=0.76\textwidth]{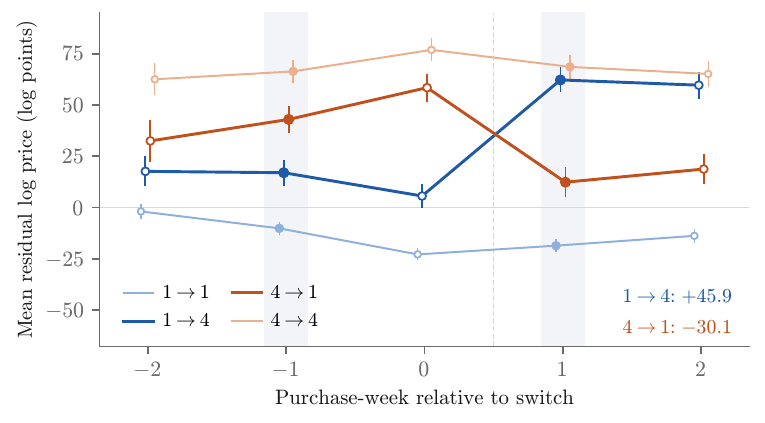} \\[6pt]
    \hspace{0.03\textwidth}(B) Organization effects \\[2pt]
    \includegraphics[width=0.76\textwidth]{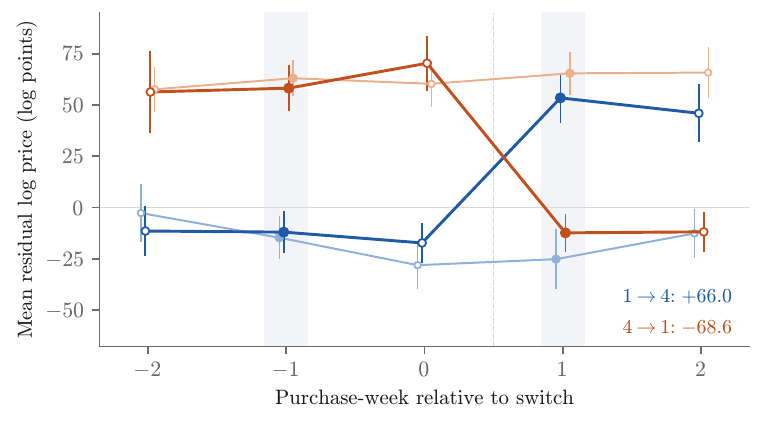}
    \end{tabular}\par}
    \tabnote{This figure plots mean log prices, in log points, around switches within and between the bottom and top half-year quartiles in all 616 connected sets of the BHS data. Switches are weighted equally. Prices are net of good, month, and control-cell effects and log quantity. Panel A plots prices for organizations that switch bureaucrats, by bureaucrat quartile. Panel B plots prices for bureaucrats who switch organizations, by organization quartile. Week 0 is the last purchase-week with the old partner and week 1 the first with the new one. A line $g\to h$ is drawn for switches from quartile $g$ to quartile $h$, and same-quartile lines are drawn lightly. The shaded weeks are $-1$ and 1. The changes between them shown at the lower right are computed from the 3,088 (Panel A) and 15,287 (Panel B) balanced switches observed in both weeks. Each weekly mean is computed from the switches observed in that week. Bars are 95 percent confidence intervals clustered by moving unit.}
\end{figure}

Panel A of Figure~\ref{fig:bhs} shows asymmetric price changes when organizations switch between bottom- and top-quartile bureaucrats. Organizations switching from a bottom-quartile to a top-quartile bureaucrat pay 45.9 log points more in residualized prices. Organizations switching the other way pay 30.1 less. The symmetry gap is then 15.8 log points ($p = 0.008$).\footnote{With BHS's purchase weights the rise is 41.6 log points and the fall is 19.6, close to the 18 percent drop (19.8 log points) that BHS report. The symmetry gap under these weights is 22.0 log points ($p = 0.003$).} Under the grouped shared sign of Assumption~\ref{as:groupsign}, we bound the gap between the mean effects of top-quartile and bottom-quartile bureaucrats at $[30.1, 45.9]$ log points and calculate a 95 percent confidence set of $[21.0, 53.7]$. For comparison, the fitted gap from full-panel AKM on the same switches is 41.1 log points.\footnote{The breakdown value for a positive gap is 30.1 log points. The lower bound remains positive for any smaller slack $\omega$ on selection and composition together in each cell (Section~\ref{sec:grouped}).}

If the switchers in each quartile represent their quartile, exogenous mobility implies price rises and falls of equal size. Under the alternative BHS discuss testing, sorting on bureaucrat--organization match effects, prices would fall more on switches to low-price bureaucrats than they rise on switches to high-price ones. In Panel A, the rise instead exceeds the fall. The data are then inconsistent with match-effect sorting, as BHS note, and also with exogenous mobility. Consequently, we cannot motivate Assumption~\ref{as:groupsign} by match-effect sorting. The assumption could hold instead if a switch itself raises prices for some time, for example, if a bureaucrat new to an organization does not yet know its suppliers or needs and so pays more.\footnote{We keep BHS's half-year quartiles to stay close to their application. In Appendix~\ref{S-app:bhs} we show how the symmetry of the figure changes with one fixed quartile per unit and equal weight per switch, as in the fixed-quartile rows of Table~\ref{tab:bhs}.}

Panel B of Figure~\ref{fig:bhs}, which follows bureaucrats who move between organizations, shows nearly symmetric price changes on moves between the bottom and top quartiles. Bureaucrats who move from a bottom-quartile to a top-quartile organization pay 66.0 log points more, and those who move the other way pay 68.6 less. The symmetry gap is $-2.6$ log points ($p = 0.77$). Under the grouped shared sign, the bound on the gap between the mean effects of top-quartile and bottom-quartile organizations is $[66.0, 68.6]$ log points, with a 95 percent confidence set $[52.6, 84.1]$. Full-panel AKM's fitted gap on these moves, 70.4 log points, lies 1.8 log points above the bound and inside the confidence set.

Here the match-effect sorting BHS consider can motivate Assumption~\ref{as:groupsign}. For example, suppose bureaucrats specialize in particular goods. When bureaucrats buy for several organizations at once, purchases can be directed toward bureaucrat--organization pairs whose goods fit that specialization. Such sorting would lower prices on moves in both directions and be consistent with the slightly larger falls than rises in Panel B.

\begin{table}[htbp]\centering
\caption{Bounds and point estimates in Russian public procurement}\label{tab:bhs}
\small
\setlength{\defaultaddspace}{.2em}
\begin{threeparttable}
\begin{tabular*}{\textwidth}{@{\extracolsep{\fill}}l*{3}{c}}
\toprule
 & (1) & (2) & (3)\\
 & Bureaucrats & Organizations & Combined\\
\midrule
\addlinespace
\multicolumn{4}{c}{\emph{Panel A: Top--bottom gap}}\\
\addlinespace
\multicolumn{4}{l}{\emph{Half-year quartiles, full sample}}\\
Symmetry gap & 15.8 & $-2.6$ & \\
$p$-value, symmetry gap & 0.008 & 0.77 & \\
AKM estimate & 41.1 & 70.4 & \\
Set estimate & $[30.1, 45.9]$ & $[66.0, 68.6]$ & \\
95\% confidence set & $[21.0, 53.7]$ & $[52.6, 84.1]$ & \\
\addlinespace
\multicolumn{4}{l}{\emph{Fixed quartiles, leave-out sample}}\\
AKM estimate & 31.2 & 82.5 & \\
Set estimate & 16.8 & $[52.6, 58.6]$ & \\
95\% confidence set & $[11.1, 23.8]$ & $[36.0, 77.6]$ & \\
\addlinespace
\multicolumn{4}{c}{\emph{Panel B: Slope on mean prices (fixed quartiles, leave-out sample)}}\\
\addlinespace
Leave-out estimate & 0.346 & 0.759 & \\
Set estimate & 0.280 & $[0.607, 0.638]$ & \\
95\% confidence set & $[0.253, 0.314]$ & $[0.528, 0.748]$ & \\
\addlinespace
\multicolumn{4}{c}{\emph{Panel C: Standard-deviation share (fixed quartiles, leave-out sample)}}\\
\addlinespace
Published estimate (full sample) & 20.5 & 26.4 & 38.2\\
Leave-out estimate & 19.5 & 34.4 & 37.7\\
\addlinespace
\multicolumn{4}{l}{\emph{Quartile gaps only}}\\
Set estimate & $\ge 4.3$ & $\ge 14.6$ & \\
95\% confidence set & $\ge 2.9$ & $\ge 10.0$ & \\
\addlinespace
\multicolumn{4}{l}{\emph{With within-quartile variance}}\\
Set estimate & 18.4 & $[29.2, 30.2]$ & $[31.3, 32.2]$\\
95\% confidence set & $[18.0, 19.2]$ & $[27.0, 34.5]$ & $[28.4, 37.7]$\\
\bottomrule
\end{tabular*}
\tabnote{This table reports bounds under the grouped shared sign of Assumption~\ref{as:groupsign} at zero slack ($\omega=0$) and point estimates for three parameters of bureaucrat and organization effects in the BHS data. The set estimates are those of Section~\ref{sec:grouped}, and the 95 percent confidence sets are those of Proposition~\ref{prop:cs}. Gaps in Panel A are in log points, and standard-deviation shares in Panel C are in percent of BHS's 1.280 log-unit standard deviation of log prices net of good and month effects. The upper half of Panel A is on BHS's half-year quartiles in all 616 connected sets, with bureaucrats from Panel A and organizations from Panel B of Figure~\ref{fig:bhs}. Each of its confidence sets is the smallest interval that contains the 95 percent confidence intervals for the rise and the fall. Its AKM estimate is the mean of full-panel AKM's fitted change over the balanced $1\leftrightarrow 4$ switches. The lower half of Panel A and Panels B and C are on the KSS leave-out connected sample (43.5 percent of purchases) with quartiles fixed on all 616 sets, and report KSS leave-out point estimates on that sample. Their confidence sets use the twelve grouped means, with a union over the 64 sign vectors of the six quartile pairs. The confidence set for the bureaucrat gap is $[11.1, 11.3]\cup[11.5, 23.8]$, and we report the smallest interval that contains it. The AKM estimate in the lower half of Panel A is the difference between the purchase-weighted mean full-panel AKM effects of the top and bottom fixed quartiles. Published estimates in Panel C are BHS's full-sample covariance-shrunk shares (cited in their text as 21, 26, and 39 percent). In Panel C, the rows for quartile gaps only apply Corollary~\ref{cor:floor} to the top--bottom gap, with within-quartile variance unrestricted. In Panel B and the rows with within-quartile variance in Panel C, we set $\delta=0$ in \eqref{eq:tau} and hold the KSS within-quartile variance and covariance estimates fixed. Column 3 combines 97.5 percent confidence regions for the two networks and holds the KSS estimate of the remaining covariance fixed (Appendix~\ref{S-app:bhs-kss}).}
\end{threeparttable}
\end{table}

In Panels B and C of Table~\ref{tab:bhs}, we bound the slope on mean prices and the standard deviation of effects using fixed quartiles and the leave-out variance estimator of \citet[hereafter KSS]{kss2020}. To do so, we use a leave-out connected sample containing 43 percent of purchases, and we assign bureaucrats and organizations to fixed quartiles based on their mean residual prices outside switch events. Across all four quartiles, the six pairwise plug-in intervals have no common solution in either network. For bureaucrats, we obtain $[22.9, 23.0]$ log points when comparing quartiles 1 and 4 directly and $[2.7, 11.3]$ when adding the bounds from 1 to 2 and from 2 to 4. Such discrepancies can arise from sampling error alone. The specification test of Section~\ref{sec:grouped} does not reject the grouped restrictions ($p = 0.24$ for bureaucrats and $p = 0.97$ for organizations).

Table~\ref{tab:bhs} reports the confidence sets of Proposition~\ref{prop:cs} at $\omega=0$ on the fixed quartiles, computed from the twelve grouped means and their clustered covariance matrix. For the gap between the top and bottom quartiles, in the lower half of Panel A, they are $[11.1, 23.8]$ log points for bureaucrats and $[36.0, 77.6]$ for organizations. The set estimates of the gap are 16.8 log points for bureaucrats and $[52.6, 58.6]$ for organizations. The bureaucrat estimate is a single value because the closest grouped means that satisfy the restrictions determine the gap exactly. We treat the quartiles as fixed in these sets.

The full-panel AKM estimates of the two gaps, 31.2 and 82.5 log points, lie above their sets. These estimates are themselves noisy and use the same movers, so the comparison is not a test of AKM bias. If AKM's estimates were the true effects and selection were zero, composition alone would require a slack of 3.5 log points for bureaucrats and 3.6 for organizations. In Appendix~\ref{S-app:bhs-kss}, we find that the AKM estimates enter their sets at a slack between 3 and 5 log points for bureaucrats and between 2 and 3 for organizations.

In Panel B, we bound the slope of effects on units' mean prices, $\Cov_q(\bar y,\psi)/\Var_q(\bar y)$, using the KSS within-quartile covariance. For this bound and the bounds with within-quartile variance in Panel C, we impose \eqref{eq:tau} at $\delta=0$. The within-quartile covariance with mean prices and the within-quartile variance of true effects then equal those of panel AKM's estimand. We use the KSS estimates of these moments as benchmarks.\footnote{Confidence sets in Panels B and C hold the KSS within-quartile estimates fixed, so they cover sampling error in the grouped means only.} The set estimate is 0.280 for bureaucrats in column 1 and $[0.607, 0.638]$ for organizations in column 2, with 95 percent confidence sets $[0.253, 0.314]$ and $[0.528, 0.748]$. The leave-out estimates of 0.346 and 0.759 lie above these sets.

In Panel C, we bound BHS's headline parameter, the standard deviation of effects as a share of the outcome's standard deviation, 1.280 log units. BHS's covariance-shrunk estimates on the full sample are 20.5 percent for bureaucrats in column 1, 26.4 percent for organizations in column 2, and 38.2 percent for the two combined in column 3 (cited in their text as 21, 26, and 39 percent), and the leave-out estimates on the KSS sample are 19.5, 34.4, and 37.7 percent. Even without KSS, by Corollary~\ref{cor:floor} the gaps between quartiles alone bound this share from below at 4.3 percent for bureaucrats in column 1 and 14.6 percent for organizations in column 2, more than half of BHS's 26.4 percent as a standard deviation and about 30 percent of it as a variance. Applied to the lower ends of the confidence sets for the gaps, the floors are 2.9 and 10.0 percent with 95 percent confidence. As we show in Appendix~\ref{S-app:bhs-groups}, the bureaucrat floor is small because half-year rankings sort on contemporaneous prices and fixing quartiles shrinks the gap between bureaucrat quartiles.

With the KSS within-quartile variances at $\delta=0$, the set estimates are 18.4 percent in column 1, $[29.2, 30.2]$ percent in column 2, and $[31.3, 32.2]$ percent in column 3. The 95 percent confidence set for bureaucrats, $[18.0, 19.2]$ percent, lies below the leave-out estimate of 19.5 and BHS's 20.5 percent. The confidence set for organizations, $[27.0, 34.5]$ percent, contains the leave-out estimate of 34.4 and lies above BHS's 26.4 percent. The leave-out estimates of the two slopes in Panel B and of the bureaucrat and organization shares in Panel C are within their confidence sets once $\delta$ reaches 1.5 log points. The 95 percent lower bounds on the organization shares minus the bureaucrat shares stay positive for every $\delta$ up to 5 log points, as we report in Appendix~\ref{S-app:bhs-kss}. Much of the variation in Panels B and C lies within the fixed quartiles. For bureaucrats and organizations, 69 and 53 percent of the variance of $\bar y$ is within quartiles, as is 83 and 53 percent of the leave-out effect variance. At $\delta=0$, most of the bureaucrat bounds and over half of the organization bounds therefore come from KSS rather than the quartile gaps.

\appendix
\section{Proofs}\label{app:proofs}

\textbf{Proof of Lemma~\ref{prop:split}.} Under Assumption~\ref{as:connected}, the null space of $L$ is spanned by $\one$. Indeed, $x'Lx=\sum_{e\in\mathcal E}f_e\big((Bx)_e\big)^2=0$ implies $Bx=0$, because every flow is positive, and hence, by Assumption~\ref{as:connected}, that $x$ is a multiple of $\one$. Because $L$ is symmetric, $LL^{+}=L^{+}L$ is the orthogonal projection onto $\{x\in\mathbb R^J:\one'x=0\}$, which is the range of both $L$ and $L^{+}$. Moreover $\one'B'Fs=(B\one)'Fs=0$, so $B'Fs$ lies in the range of $L$.

(a) By the definition of $s$, $m=B\psi+s$, so $\psi^{\mathrm{AKM}}=L^{+}B'F(B\psi+s)=L^{+}L\psi+L^{+}B'Fs=\psi+L^{+}B'Fs$, where the last step uses $\one'\psi=0$. If $B'Fs=0$, then $\psi^{\mathrm{AKM}}=\psi$. Conversely, if $L^{+}B'Fs=0$, then $B'Fs=LL^{+}B'Fs=0$, because $B'Fs$ lies in the range of $L$. For a contrast $\theta=a'\psi$, it follows that $\theta^{\mathrm{AKM}}-\theta=a'L^{+}B'Fs=w's$, because $L^{+}$ is symmetric.

(b) Set $\gamma=L^{+}B'Fs$ and $r=s-B\gamma$. Then $\one'\gamma=0$ and $B'Fr=B'Fs-LL^{+}B'Fs=0$. If also $s=B\gamma_1+r_1$ with $\one'\gamma_1=0$ and $B'Fr_1=0$, then $B(\gamma-\gamma_1)=r_1-r$ and
\[
(\gamma-\gamma_1)'L(\gamma-\gamma_1)=(\gamma-\gamma_1)'B'F(r_1-r)=0,
\]
so $\gamma-\gamma_1$ is constant. It is therefore zero, because $\one'(\gamma-\gamma_1)=0$, and $r_1=r$. By part (a), $\gamma=\psi^{\mathrm{AKM}}-\psi$. Finally, $m-B\psi^{\mathrm{AKM}}=B\psi+B\gamma+r-B(\psi+\gamma)=r$.

(c) Because $B'c=0$, $c'm=c'(B\psi^{\mathrm{AKM}}+r)=c'r$. $\square$

\textbf{Proof of \eqref{eq:compare}.} Under exogenous mobility, $\mathrm{E}[\tilde w'\hat m]=\tilde w'B\psi=(B'\tilde w)'\psi$. This equals $a'\psi$ for every $\psi$ with $\one'\psi=0$ if and only if $B'\tilde w-a$ is a multiple of $\one$, and, because $\one'B'\tilde w=(B\one)'\tilde w=0$ and $\one'a=0$, if and only if $B'\tilde w=a$. The weights of AKM satisfy $B'w=B'FBL^{+}a=LL^{+}a=a$. Hence, for every $\tilde w$ with $B'\tilde w=a$, $B'(\tilde w-w)=0$ and
\[
\mathrm{E}[\tilde w'\hat m]-\mathrm{E}\,\hat\theta=(\tilde w-w)'m=(\tilde w-w)'(B\psi^{\mathrm{AKM}}+r)=(\tilde w-w)'r.
\]
The bias of $\tilde w'\hat m$ is $\tilde w'm-a'\psi=\tilde w'(B\psi+s)-a'\psi=\tilde w's$, and that of AKM is $w's$, so this mean is also $(\tilde w-w)'s$. $\square$

\textbf{Proof of Theorem~\ref{thm:ident}.} By Lemma~\ref{prop:split}(b), $m=B\psi^{\mathrm{AKM}}+r$ with $B'Fr=0$, so every $\tilde\psi\in\mathbb R^J$ gives $m-B\tilde\psi=B(\psi^{\mathrm{AKM}}-\tilde\psi)+r$. By Assumption~\ref{as:connected}, $Bx=0$ only if $x$ is a multiple of $\one$, and then $a'x=0$ because $a'\one=0$.

(i) For $t\in\mathbb R$, the vector $\tilde\psi=\psi^{\mathrm{AKM}}+(t-\theta^{\mathrm{AKM}})a/(a'a)$ has $a'\tilde\psi=t$, so $t\in\Theta_I(\mathbb R^{\mathcal E})$.

(ii) Because $B'Fr=0$, $B'F(m-B\tilde\psi)=L(\psi^{\mathrm{AKM}}-\tilde\psi)$, which is zero for $\tilde\psi=\psi^{\mathrm{AKM}}$. If it is zero, then $\sum_{e\in\mathcal E}f_e\big((B(\psi^{\mathrm{AKM}}-\tilde\psi))_e\big)^2=(\psi^{\mathrm{AKM}}-\tilde\psi)'L(\psi^{\mathrm{AKM}}-\tilde\psi)=0$, so that $B(\psi^{\mathrm{AKM}}-\tilde\psi)=0$ and $a'\tilde\psi=\theta^{\mathrm{AKM}}$.

(iii) If $m-B\tilde\psi=0$, then $r=B(\tilde\psi-\psi^{\mathrm{AKM}})$, so that $r'Fr=(\tilde\psi-\psi^{\mathrm{AKM}})'B'Fr=0$, and $r=0$ because every flow is positive. Hence $\Theta_I(\{0\})=\emptyset$ if $r\neq0$. If $r=0$, then $m-B\tilde\psi=0$ if and only if $B(\psi^{\mathrm{AKM}}-\tilde\psi)=0$. This holds for $\tilde\psi=\psi^{\mathrm{AKM}}$, and it implies $a'\tilde\psi=\theta^{\mathrm{AKM}}$. $\square$

\textbf{Proof of Proposition~\ref{prop:E}.} For pair $p=\{j,k\}$ and any vector $\tilde\psi$, write $\tilde\Delta_p=\tilde\psi_k-\tilde\psi_j$, and $\Delta_p$ at the true $\psi$.

(i) Selection is $s_{jk}=m_{jk}-\Delta_p$ and $s_{kj}=m_{kj}+\Delta_p$. For reals $x$ and $y$, $xy\ge0$ if and only if $(x-y)^2\le(x+y)^2$, so $s_{jk}$ and $s_{kj}$ share a sign if and only if $|\check s_p|\le|\bar s_p|$. Their product is nonnegative exactly when $\Delta_p$ lies between $-m_{kj}$ and $m_{jk}$, that is, in $I_p$. For the second sentence, $s_{jk}+s_{kj}=m_{jk}+m_{kj}=g_p$, so two selections with a common weak sign have a sum of that sign, and when $g_p\neq0$ the common sign is the sign of $g_p$.

(ii) By part (i) with $\tilde\psi$ in place of $\psi$, the selection $m-B\tilde\psi$ lies in $\mathcal S_P$ if and only if $\tilde\Delta_p\in I_p$ for every $p\in P$. Hence $\Psi_I$ is the set of normalized firm effects consistent with the cell means and Assumption~\ref{as:sign}, and $\Theta_I(\mathcal S_P)=\{a'\tilde\psi:\tilde\psi\in\Psi_I\}$, because $a'\one=0$ makes the normalization immaterial. Under Assumption~\ref{as:sign}, $\psi\in\Psi_I$ by part (i), so $\theta\in\Theta$. Each $I_p$ is closed and bounded and the pairs connect all firms, so $\Psi_I$ is a compact polyhedron. $\Theta$ is therefore a closed interval when it is nonempty, with ends the maximum and minimum of $a'\tilde\psi$ over $\Psi_I$, two linear programs.

(iii) Every gap is zero, so each pair interval $I_p$ is the single point $m_{jk}=-m_{kj}$. Every cell belongs to a pair, so $\Psi_I$ is the set of $\tilde\psi$ with $\one'\tilde\psi=0$ and $B\tilde\psi=m$. This set is not empty if and only if $m=B\tilde\psi$ for some $\tilde\psi$, that is, if and only if $r=0$. It then contains only $\psi^{\mathrm{AKM}}$, because $\psi^{\mathrm{AKM}}=L^{+}B'FB\tilde\psi=L^{+}L\tilde\psi=\tilde\psi$ for every $\tilde\psi\in\Psi_I$. Under Assumption~\ref{as:sign}, $\psi\in\Psi_I$ by part (ii), so $\Psi_I$ is not empty and $\theta=\theta^{\mathrm{AKM}}$. $\square$

\textbf{Proof of Proposition~\ref{prop:params}.} By Proposition~\ref{prop:E}(ii), $\Psi_I$ is the identified set for $\psi$, so the identified set for $\eta(\psi)$ is $\{\eta(\tilde\psi):\tilde\psi\in\Psi_I\}$. The set $\Psi_I$ is a polyhedron that contains $\psi$ under Assumption~\ref{as:sign}. Under Assumption~\ref{as:connected}, the pairs in $P$ connect all firms, so $\Psi_I$ is bounded and therefore compact.

(i) Because $\Psi_I$ is compact and $b'\tilde\psi>0$ on it, $\rho=1/b'\tilde\psi$ is bounded and bounded away from zero on $\Psi_I$. The map $\tilde\psi\mapsto(\rho\tilde\psi,\rho)$ is one to one from $\Psi_I$ onto the points with $\rho>0$ of the set
\begin{equation}\label{eq:ratiolp}
\big\{(x,\rho)\in\mathbb R^J\times\mathbb R:\ x_k-x_j\in\rho I_p\text{ for every }p=\{j,k\}\in P,\ \one'x=0,\ b'x=1,\ \rho\ge0\big\},
\end{equation}
where $\rho I_p=\{\rho t:t\in I_p\}$. Under this map, the ratio $a'\tilde\psi/b'\tilde\psi$ equals $a'x$. Suppose that a point of \eqref{eq:ratiolp} has $\rho=0$. Then $x_k=x_j$ on every pair. Because the pairs connect all firms and $\one'x=0$, it follows that $x=0$, which contradicts $b'x=1$. Every point of \eqref{eq:ratiolp} therefore has $\rho>0$, so the set \eqref{eq:ratiolp} is the image of $\Psi_I$ under the map. The identified set is an interval because $\Psi_I$ is convex and the ratio is continuous on $\Psi_I$. Its ends are the optimal values of the two linear programs that maximize and minimize $a'x$ over \eqref{eq:ratiolp}.

(ii) Because $\Psi_I$ is compact and convex, its image under the continuous function $\eta$ is compact and connected, so it is a closed interval. If $\eta$ is convex, its minimum over the polyhedron $\Psi_I$ is the optimal value of a convex program. Because $\Psi_I$ is a polytope, a convex $\eta$ also attains its maximum over $\Psi_I$ at a vertex. $\square$

\textbf{Proof of Corollary~\ref{cor:floor}.} Write $c=(p_g\Psi_g+p_h\Psi_h)/(p_g+p_h)$. Since $\bar\psi$ minimizes $\sum_jq_j(\psi_j-x)^2$ over $x$, $V=\min_x\sum_jq_j(\psi_j-x)^2$. Dropping firms outside $g$ and $h$ can only lower the sum, and within each group $\sum_{j\in g}q_j(\psi_j-x)^2\ge p_g(\Psi_g-x)^2$ by Jensen's inequality. Completing the square,
\[
p_g(\Psi_g-x)^2+p_h(\Psi_h-x)^2=\frac{p_gp_h}{p_g+p_h}(\Psi_h-\Psi_g)^2+(p_g+p_h)(x-c)^2.
\]
Hence $V\ge\frac{p_gp_h}{p_g+p_h}(\Psi_h-\Psi_g)^2\ge\frac{p_gp_h}{p_g+p_h}\theta_L^2$, and every inequality holds with equality in the stated configuration, at $x=c$. $\square$

\textbf{Proof of Proposition~\ref{prop:csfirm}.} Let $\sigma$ be a sign vector for which Assumption~\ref{as:sign} holds. Because $m=B\psi+s$, $\sigma_p\big(m_e-(B\psi)_e\big)=\sigma_ps_e\ge0$ for both edges $e$ of every pair $p\in P$, so $(\mu,\tilde\psi)=(m,\psi)$ satisfies the constraints in \eqref{eq:CS} at $\theta_0=\theta$.

(i) The test for $\sigma$ at $\theta$ is therefore a test of a true hypothesis. Its constraints are linear in $\mu$ and in the nuisance parameter $\tilde\psi$, with known coefficients. For such hypotheses and a normal $\hat m$ with known covariance matrix, the conditional $\chi^2$ test of \citet{coxshi2023}, with the degrees of freedom of Appendix~\ref{S-app:inference}, rejects with probability at most $\alpha$. The confidence set contains $\theta$ whenever the test for $\sigma$ accepts it, so $\Pr(\theta\in\hat\Theta)\ge1-\alpha$.

(ii) With $\tilde\psi=\psi$ fixed, $\mu=m$ satisfies the constraints, so the test for $\sigma$ at $\psi$ is again a test of a true hypothesis. Its constraints are linear inequalities on $\mu$ alone, with one inequality for each cell. The conditional $\chi^2$ test of \citet{coxshi2023} with as many degrees of freedom as binding inequalities rejects it with probability at most $\alpha$. Hence $\psi\in\hat{\mathcal A}$ with probability at least $1-\alpha$. Whenever $\psi\in\hat{\mathcal A}$, the set $\hat\Theta_\eta$ contains $\eta(\psi)$ for every $\eta$ defined at $\psi$. $\square$

\textbf{Proof of Proposition~\ref{prop:cs}.} Let $\Psi$ be the true group means and $\sigma$ a sign vector for which Assumption~\ref{as:groupsign} holds at slack $\omega$. By \eqref{eq:Mgh}, $M_{gh}-\Psi_h+\Psi_g=S_{gh}+C_{gh}$ in every cell, so $(\mu,\tilde\Psi)=(M,\Psi)$ satisfies the constraints of the test at $\theta_0=b'\Psi$. Parts (i) and (ii) follow as in the proof of Proposition~\ref{prop:csfirm}, with $\hat M$, $M$, and $\Psi$ in place of $\hat m$, $m$, and $\psi$ and the known constant $-\omega$ in place of zero in the inequalities.

(iii) By the two splits above \eqref{eq:tau}, $\theta=\sum_gA_g\Psi_g+R(\psi)$ and $V=V_B(\Psi)+W(\psi)$, where $W(\psi)\ge0$. Under \eqref{eq:tau}, $|R(\psi)-R(\psi^{\mathrm{AKM}})|\le\delta s_x$ and $|W(\psi)^{1/2}-W(\psi^{\mathrm{AKM}})^{1/2}|\le\delta$. Hence $\theta\in\hat\Theta_\theta$ whenever $\sum_gA_g\Psi_g\in\hat\Theta$ with $b_g=A_g$, which has probability at least $1-\alpha$ by part (i). Likewise, $V\in\hat\Theta_V$ whenever $\Psi\in\hat{\mathcal A}$, which has probability at least $1-\alpha$ by part (ii). $\square$

\clearpage
\singlespacing

\onlineappendix
\suppressfloats[t]
\null
\vskip 2em
\begin{center}
{\LARGE Online Appendix to ``AKM When Mobility May Be Endogenous''\par}
\vskip 1.5em
{\large\lineskip .5em
\begin{tabular}[t]{c}Soonwoo Kwon\end{tabular}\hskip 1em plus .17fil
\begin{tabular}[t]{c}Matthew Pecenco\end{tabular}\par}
\vskip 1em
{\large December 23, 2026}
\end{center}
\par
\vskip 1.5em

\noindent This online appendix collects the material behind the paper's results. Appendix~\ref{S-app:survey} describes the survey of practice. Appendix~\ref{S-app:roy} presents a static Roy model with any number of firms in which pairwise balance holds with positive mean selection in both directions, and Solon's two-sector model as its special case. Appendix~\ref{S-app:match} shows that selection absorbed by the firm effects does not enter the gain in fit from a worker--firm match model. Appendix~\ref{S-app:panel} extends the identification results of Sections~\ref{sec:sees} and~\ref{sec:signed} of the paper to panel AKM and gives exact examples in which the figure is symmetric and panel AKM is biased. Appendix~\ref{S-app:groups} gives sufficient conditions for the grouped shared sign and the bounds on parameters whose weights vary within groups. Appendix~\ref{S-app:sensitivity} defines breakdown values and gives a benchmark for the slack. Appendix~\ref{S-app:inference} gives the details of the confidence sets and the conditions under which they have the stated coverage. Appendix~\ref{S-app:published} documents the published mover tables, and Appendix~\ref{S-app:bhs} documents our use of the data from BHS. Results numbered without a letter are in the paper. Amounts are log points (100 times log units) unless a caption or paragraph says log units.

\section{Survey of mover studies}\label{S-app:survey}

The counts in the introduction and Sections~\ref{sec:params} and~\ref{sec:published} come from a survey of 159 empirical papers that estimate unit effects from people who move between units as in AKM.

\subsection*{Sample}

We constructed the sample from articles published from 2010 through October 2026 in 16 economics journals.\footnote{\emph{American Economic Review}, \emph{AER: Insights}, the four empirical \emph{American Economic Journals}, \emph{Econometrica}, \emph{Economic Journal}, \emph{Journal of the European Economic Association}, \emph{Journal of Health Economics}, \emph{Journal of Human Resources}, \emph{Journal of Labor Economics}, \emph{Journal of Political Economy}, \emph{Quarterly Journal of Economics}, \emph{Review of Economic Studies}, and \emph{Review of Economics and Statistics} along with articles in the April 2023 special issue of the \emph{Journal of Econometrics}.} Within these journals, we considered every article in Scopus that cited one of the following papers (\citealp[AKM]{S-akm1999}, \citealp{S-bertrandschoar2003}, \citealp[CHK]{S-chk2013}, or \citealp{S-fgw2016}). We used OpenAlex for \emph{AER: Insights} and added four qualifying articles from an earlier topic- and reference-based search whose published reference lists cite one of the four seed papers in the 16 journals.

For inclusion in this survey, an article must meet two criteria. First, the paper analyzes its own microdata. Second, it estimates unit effects identified from people who move between units, in an additive two-way model or in the design of \citet{S-fgw2016}, or at least shows a mover event study for such effects.\footnote{The design of \citet{S-fgw2016} relates movers' outcome changes to the gap between origin and destination.} Consequently, we exclude many reviews, handbook chapters and comments, and papers that only use unit effects estimated in other papers. After screening 394 candidate articles, 159 qualified.

Of the 159 papers, 104 estimate firm or establishment effects on wages or earnings (referred to as firm papers), and 55 estimate effects of other units, comprising places (25), managers (11), physicians or practices (6), and other settings such as schools, courts, procurement organizations, or employer effects on non-wage outcomes (13). We coded 154 of the 159 papers from the published article and 5 recent articles from an accepted manuscript or working paper.

\subsection*{Coding}

We recorded twelve main features of each paper.
\begin{enumerate}
\item Whether unit effects are a central result of the paper or an input to another question.
\item How the paper addresses bias from endogenous mobility, specifically classifying whether it assesses mobility bias in its own setting, relies on mobility tests in another paper, states an exogenous-mobility assumption or a concern without assessing it, or does not discuss mobility bias. We refer to the first two categories as engaged with mobility bias and the last two as not engaged.
\item Whether it shows some diagnostic, such as a mover event study, of the design. We call a diagnostic strict if it plots outcomes around moves between groups of units, or tabulates or plots the gains of movers in one direction against the losses of movers in the other. We call a diagnostic related if it is another test of the additive model on movers, such as a regression of outcome changes on changes in estimated effects.
\item Whether the paper presents the diagnostic in reply to a concern. The paper is coded to have done so if it first discusses an identification concern and then uses the diagnostic to assess the concern.
\item The strongest claim the paper makes about the diagnostic. For example, the claim in the paper can concern the additive model fit, an assumption, or other form of credibility. We also recorded the other evidence the paper cites for that claim.
\item Whether the diagnostic was constructed using raw changes or changes net of those of stayers or of other movers.
\item For papers with a diagnostic, whether the paper states a magnitude for judging the asymmetry, either a numerical threshold or a comparison with an economic quantity, and whether it sets that magnitude before seeing its result.
\item Whether the paper reports means, standard errors, and flow counts across groups for the diagnostics.
\item Whether the paper reports a formal statistical test of a restriction the model places on movers, such as a test of symmetry, and whether it states an explicit null hypothesis.
\item For papers that formally reject a restriction on movers, whether they continue to report their AKM estimates, defend them as credible or approximately valid, adjust them, or estimate an alternative model.
\item Whether the paper discusses a stated sign for selection (e.g.\ assuming positive selection) or provides an explanation that implies one, such as through the Roy model or by invoking a comparative-advantage argument. We also recorded whether the paper uses evidence to rule out selection of that direction, or whether they instead assume selection of that form in estimation or in arguing that bias is small. Finally, we recorded whether the named selection has the same sign on moves up and down or a sign that depends on the direction of the move.
\item The types of parameters built from the AKM unit effects, based on the classification of types in Table~\ref{S-tab:s1uses}.
\end{enumerate}

Three large language models (GPT-6.1-Sol, Claude Fable 5.2, and Gemini 4 Neon) coded every paper. For each paper, the models used a codebook along with decision rules and worked examples. We use the code the majority of models agreed on; the three agreed on 92.2 percent of codes (94 to 96 percent pairwise).

\subsection*{Results}

Table~\ref{S-tab:s1engagement} classifies how papers discuss and address bias from endogenous mobility. Columns (1--2) of Panel A show that 42 percent of firm papers (43 of 103) assess mobility bias in their own setting, compared with 87 percent of non-firm papers (48 of 55). Six firm papers and 1 non-firm paper rely on mobility tests in earlier studies. Among the papers that assess mobility bias in their own setting, 86 percent of firm papers and 88 percent of non-firm papers present at least one mover diagnostic exhibit. Panel C describes the 60 firm papers that do not assess mobility bias in their own data. Among them, 73 percent estimate firm effects exclusively as an input to another question.

Panel A of Table~\ref{S-tab:s1practice} reports how mover diagnostics are used across the 38 firm papers (Columns 1--2) and 42 non-firm papers (Columns 3--4) that present one. The vast majority provide the diagnostic in reply to identification concerns. Most of these papers then explain that exogenous mobility holds approximately or that the estimates are credible, usually from the figure together with flat pre-move paths or other evidence.\footnote{\citet[CHK]{S-chk2013} find gains and losses of similar size and read them, together with small wage changes for moves within a quartile and a small gain in fit from match dummies, as evidence against endogenous mobility. The paper also checks for learning about worker ability and transitory wage shocks by the absence of wage trends or dips before a move, and argues that offer shopping cannot explain the wage losses of workers who move to lower-paying firms.} Authors rarely claim that exogenous mobility holds without qualification, and none of the 80 papers with a diagnostic sets a magnitude in advance for judging departures from symmetry. Only 16 of the 38 firm papers report standard errors for a given diagnostic, and hence many conclusions rest on visual evaluation. Only 4 firm papers construct the figure net of other movers' changes.

Panel B shows that it is uncommon for firm papers to formally test the restrictions on movers; every paper that does rejects at least one restriction. Among non-firm papers, formal tests are more common and rejections are less frequent. Columns (1--2) show that 8 of the 104 firm papers report a formal test of the restrictions the model places on movers. In non-firm papers, columns (3--4) show 28 papers report at least one formal test and 13 reject. When papers state an explicit null hypothesis, it is almost always an exact point restriction, such as symmetry or no pre-trends. Relating to the discussion of flow weights in Section~\ref{sec:twofirms}, only 11 firm papers print both the mean changes and the numbers of movers by direction. Nine of the eleven print raw changes between groups of firms ranked by pay or estimated effects, and Section~\ref{sec:published} uses six of them.

Panel C illustrates how researchers also often discuss selection when specifying alternatives their tests are meant to rule out. Of the 49 firm papers that engage with mobility bias, 25 discuss the direction of selection, and 19 of these conclude that evidence from their sample rules out such selection. None assumes a sign restriction to bound bias. Most commonly, papers discuss CHK's sorting on match quality, under which movers in both directions are positively selected. In non-firm papers, 6 assume a direction or proportional selection in bounding, adjusting, or arguing that bias is small (\citealp{S-allcott2019,S-hut2020,S-molitor2018,S-fgw2021,S-ding2026,S-delarocapuga2017}; see also \citealp{S-mansfield2015}), and the selection discussed includes sicker patients moving to areas that use more care.

Turning from mover diagnostics to how papers use the estimated effects, Table~\ref{S-tab:s1uses} reports the parameter counts behind Section~\ref{sec:params}. Of the 159 papers, 142 use their estimated effects beyond estimation, and 129 make at least one use in the table's rows. The most common are variances and variance shares, sorting covariances or correlations, slopes of effects on unit characteristics, and regressions with the effects on the right. The covariance share $\mathrm{Cov}(y,\psi)/\mathrm{Var}(y)$ appears in 15. Table~\ref{S-tab:s1list} lists the papers.

\begin{table}[htbp]\centering
\caption{Engagement with endogenous mobility and use of mover diagnostics}\label{S-tab:s1engagement}
\small
\begin{threeparttable}
\begin{tabular}{lcccc}\toprule
 & \multicolumn{2}{c}{Firm papers} & \multicolumn{2}{c}{Other units} \\ \cmidrule(lr){2-3}\cmidrule(lr){4-5}
 & (1) & (2) & (3) & (4) \\
 & Count & Share & Count & Share \\ \midrule
\addlinespace
\multicolumn{5}{c}{\emph{Panel A: How papers address endogenous mobility}} \\
\addlinespace
Assess mobility bias in their own setting & 43 & 42 & 48 & 87 \\
\quad Of these, show a mover diagnostic & 36 & 86 & 42 & 88 \\
Rely on tests or evidence in another paper & 6 & 6 & 1 & 2 \\
State the assumption or a concern only & 12 & 12 & 5 & 9 \\
No discussion of mobility bias & 42 & 41 & 1 & 2 \\
\addlinespace
\multicolumn{5}{c}{\emph{Panel B: Engagement and mover diagnostics}} \\
\addlinespace
Engaged (assess or rely) and show a diagnostic & 36 & 35 & 42 & 76 \\
Engaged and show no diagnostic & 12 & 12 & 7 & 13 \\
Not engaged and show a diagnostic & 2 & 2 & 0 & 0 \\
Not engaged and show no diagnostic & 52 & 51 & 6 & 11 \\
\addlinespace
\multicolumn{5}{c}{\emph{Panel C: Role of unit effects among papers not assessing mobility}} \\
\addlinespace
Unit effects are a central result & 16 & 27 & 4 & 57 \\
Unit effects are an input to another question & 44 & 73 & 3 & 43 \\
\midrule Papers & 104 & & 55 & \\
\bottomrule
\end{tabular}
\tabnote{This table classifies how the 159 surveyed papers address bias from endogenous mobility and how that classification relates to showing a mover diagnostic and to the role of unit effects in the paper. Shares are in percent. In Panel A, the four categories are mutually exclusive; a paper that both assesses mobility bias in its own setting and cites external validation is coded as assessing in its own setting. The indented row gives the share showing a mover diagnostic among papers with a majority code that assess mobility bias in their own setting (42 firm and 48 other papers). In Panel B, engaged papers combine those that assess mobility bias in their own setting and those that explicitly rely on named mobility tests in another paper. Panel C restricts attention to papers not coded as assessing mobility bias in their own setting (60 firm papers with a majority code and 7 other papers) and reports whether unit effects are a central result or an input to another question. Counts exclude two cases in which the three coders gave no majority code (one firm paper on engagement and one firm paper on the diagnostic, giving bases of 103 in Panel A, 102 in Panel B, and 60 in Panel C for firm papers).}
\end{threeparttable}
\end{table}

\begin{table}[htbp]\centering
\caption{How researchers use the mover diagnostic}\label{S-tab:s1practice}
\small
\begin{threeparttable}
\begin{tabular}{lcccc}\toprule
 & \multicolumn{2}{c}{Firm papers} & \multicolumn{2}{c}{Other units} \\ \cmidrule(lr){2-3}\cmidrule(lr){4-5}
 & (1) & (2) & (3) & (4) \\
 & Count & Share & Count & Share \\ \midrule
\addlinespace
\multicolumn{5}{c}{\emph{Panel A: Diagnostic usage}} \\
\addlinespace
Show a mover diagnostic & 38 & 37 & 42 & 76 \\
\quad Present it in reply to identification concerns & 27 & 71 & 41 & 98 \\
\quad Conclude exogenous mobility or credible estimates & 26 & 68 & 35 & 83 \\
\quad \quad Exogenous mobility holds approximately & 18 & 69 & 16 & 46 \\
\quad \quad Estimates are credible & 8 & 31 & 19 & 54 \\
\quad Report standard errors for the diagnostic & 16 & 42 & 36 & 86 \\
\quad Build it from raw changes & 30 & 79 & 30 & 71 \\
\quad Build it net of stayers\textquoteright\ changes & 3 & 8 & 0 & 0 \\
\quad Build it net of other movers\textquoteright\ changes & 4 & 11 & 10 & 24 \\
\quad Construction not stated & 1 & 3 & 2 & 5 \\
\quad State a magnitude for judging the asymmetry & 1 & 3 & 1 & 2 \\
\quad \quad Set it in advance & 0 & 0 & 0 & 0 \\
\addlinespace
\multicolumn{5}{c}{\emph{Panel B: Formal tests and tabulated cells}} \\
\addlinespace
Report a formal test of the restrictions on movers & 8 & 8 & 28 & 51 \\
\quad Reject at least one restriction & 8 & 100 & 13 & 46 \\
\quad \quad Still treat the estimates as credible & 5 & 63 & 10 & 77 \\
Print mean changes and mover counts by direction & 11 & 11 & 1 & 2 \\
\addlinespace
\multicolumn{5}{c}{\emph{Panel C: Selection}} \\
\addlinespace
Discuss the direction of selection & 25 & 24 & 38 & 69 \\
\quad Rule it out with evidence from their own sample & 19 & 76 & 27 & 71 \\
\quad Assume a direction in estimating or arguing bias is small & 0 & 0 & 6 & 16 \\
\quad Same sign on moves up and down & 16 & 67 & 9 & 24 \\
\quad \quad Of these, rule it out with their own evidence & 13 & 81 & 6 & 75 \\
\quad Sign depends on the direction of the move & 6 & 25 & 22 & 59 \\
\midrule Papers & 104 & & 55 & \\
\bottomrule
\end{tabular}
\tabnote{This table reports the number of papers with each feature and its share, in percent, across the 159 papers in the venue-defined sample. Shares in unindented rows are of papers with a majority code in the column group, and shares in indented rows are of papers with a majority code in the parent row one level up. A formal test is an inferential test (a statistic with a standard error, $p$-value, or critical value, or a stated rejection at a level) of symmetry, of exogenous mobility, or of another restriction the model places on movers. The eight firm papers that report one are Bassier, Dube, and Naidu (2022), B{\"o}hm, Esmkhani, and Gallipoli (2025), Bonhomme, Lamadon, and Manresa (2019), Card, Cardoso, and Kline (2016), Card, Rothstein, and Yi (2024), Card, Rothstein, and Yi (2025), Kline, Saggio, and S{\o}lvsten (2020), and Macis and Schivardi (2016). In Panel C, the named selection has the same sign on moves up and down when it shifts movers\textquoteright\ outcome changes in the same direction relative to the unit-effect gap on both moves, as with match gains, and its sign depends on the direction when moves to higher- and lower-effect units are selected in opposite directions; mechanisms stated for one direction only or without a determinable two-way pattern make up the remainder. The nested row requires at least two coders to agree on both the shared-sign pattern and its rejection for the same mechanism. A paper states a magnitude when it compares the asymmetry with a numerical threshold or a named economic quantity, and sets it in advance when it states that criterion apart from its result. A paper still treats the estimates as credible when it argues that they remain credible or that the rejected restriction fails by an unimportant amount.}
\end{threeparttable}
\end{table}

\begin{table}[htbp]\centering
\caption{Uses of the estimated effects}\label{S-tab:s1uses}
\small
\begin{threeparttable}
\begin{tabular}{l*{3}{c}}
\toprule
 & (1) & (2) & (3) \\
 & Firm papers & Other units & All papers \\
\midrule
Slope of effects on a unit characteristic & 47 & 31 & 78 \\
Decomposition of a gap between groups of people & 25 & 4 & 29 \\
Unit share of a gap between two groups of units & 7 & 11 & 18 \\
Covariance share $\mathrm{Cov}(y,\psi)/\mathrm{Var}(y)$ & 7 & 8 & 15 \\
Ratio of two contrasts & 25 & 7 & 32 \\
Variance or variance share of effects & 58 & 26 & 84 \\
Sorting covariance or correlation & 53 & 16 & 69 \\
Effects on the right of a regression & 48 & 23 & 71 \\
\midrule
Any use beyond estimation & 98 & 44 & 142 \\
Any use in the rows above & 87 & 42 & 129 \\
\midrule Papers & 104 & 55 & 159 \\
\bottomrule
\end{tabular}
\tabnote{This table reports the number of papers that make at least one use of each kind with their own estimated effects, across the 104 firm papers (column 1), the 55 papers on other units (column 2), and all 159 papers (column 3); a paper counts once per row. Decompositions of gaps between groups of people use mean effects. Rankings, sample splits by effect quantiles, inputs to structural models, and counterfactual reassignments are counted in ``Any use beyond estimation'' when not already in one of the eight rows above. A gap between groups of places is counted as a unit share.}
\end{threeparttable}
\end{table}

\clearpage
{\small
\begin{longtable}{>{\raggedright\arraybackslash}p{0.60\textwidth}l>{\raggedright\arraybackslash}p{0.19\textwidth}}
\caption{Papers in the survey}\label{S-tab:s1list}\\
\toprule Paper & Venue & Unit \\ \midrule\endfirsthead
\toprule Paper & Venue & Unit \\ \midrule\endhead
\bottomrule\endfoot
\multicolumn{3}{l}{\emph{Panel A: Firm and establishment wage papers (104)}} \\[2pt]
Abowd, J.M., McKinney, K.L., and Zhao, N.L. (2018), ``Earnings Inequality and Mobility Trends in the United States: Nationally Representative Estimates from Longitudinally Linked Employer-Employee Data'' & JOLE & firm \\
Addison, J., Portugal, P., and de Almeida Vilares, H. (2023), ``Union Membership Density and Wages: The Role of Worker, Firm, and Job-Title Heterogeneity'' & JoE & firm \\
Ahammer, A., Pruckner, G.J., and Stiftinger, F. (2026), ``The Labor and Health Economics of Breast Cancer'' & JHE & firm \\
Alvarez, J., Benguria, F., Engbom, N., and Moser, C. (2018), ``Firms and the Decline in Earnings Inequality in Brazil'' & AEJ:Macro & firm \\
Arellano-Bover, J. and Saltiel, F. (2026), ``Differences in On-the-Job Learning Across Firms'' & JOLE & firm \\
Arellano-Bover, J., and San, S. (2026), ``The Role of Firms and Job Mobility in the Assimilation of Immigrants: Former Soviet Union Jews in Israel 1990--2019'' & JEEA & firm \\
Arnold, D. (2022), ``The Impact of Privatization of State-Owned Enterprises on Workers'' & AEJ:Applied & firm \\
Bagger, J. and Lentz, R. (2019), ``An Empirical Model of Wage Dispersion with Sorting'' & ReStud & firm \\
Bana, S., Bedard, K., Rossin-Slater, M., and Stearns, J. (2023), ``Unequal Use of Social Insurance Benefits: The Role of Employers'' & JoE & firm \\
Barth, E., Davis, J., and Freeman, R.B. (2018), ``Augmenting the Human Capital Earnings Equation with Measures of Where People Work'' & JOLE & firm \\
Barth, E., Davis, J., Freeman, R., and McElheran, K. (2023), ``Twisting the Demand Curve: Digitalization and the Older Workforce'' & JoE & firm \\
Bartolucci, C., Devicienti, F., and Monzón, I. (2018), ``Identifying Sorting in Practice'' & AEJ:Applied & firm \\
Bassier, I., Dube, A., and Naidu, S. (2022), ``Monopsony in Movers: The Elasticity of Labor Supply to Firm Wage Policies'' & JHR & firm \\
Battisti, M., Schönberg, U., and Dustmann, C. (2023), ``Technological and Organizational Change and the Careers of Workers'' & JEEA & firm \\
Bertheau, A., Acabbi, E.M., Barcel{\'o}, C., Gulyas, A., Lombardi, S., and Saggio, R. (2023), ``The Unequal Consequences of Job Loss across Countries'' & AER:I & firm \\
Bonhomme, S., Holzheu, K., Lamadon, T., Manresa, E., Mogstad, M., and Setzler, B. (2023), ``How Much Should We Trust Estimates of Firm Effects and Worker Sorting?'' & JOLE & firm \\
Bonhomme, S., Lamadon, T., and Manresa, E. (2019), ``A Distributional Framework for Matched Employer Employee Data'' & ECMA & firm \\
Bruns, B. (2019), ``Changes in Workplace Heterogeneity and How They Widen the Gender Wage Gap'' & AEJ:Applied & firm \\
Butschek, S. and Sauermann, J. (2024), ``The Effect of Employment Protection on Firms' Worker Selection'' & JHR & firm \\
Bíró, A. and Elek, P. (2025), ``Firm Quality and Health Maintenance'' & JHE & firm \\
Böhm, M.J., Esmkhani, K., and Gallipoli, G. (2025), ``Firm Heterogeneity in Skill Returns'' & JOLE & firm \\
Card, D., Cardoso, A.R., and Kline, P. (2016), ``Bargaining, Sorting, and the Gender Wage Gap: Quantifying the Impact of Firms on the Relative Pay of Women'' & QJE & firm \\
Card, D., Cardoso, A.R., Heining, J., and Kline, P. (2018), ``Firms and Labor Market Inequality: Evidence and Some Theory'' & JOLE & firm \\
Card, D., Heining, J., and Kline, P. (2013), ``Workplace Heterogeneity and the Rise of West German Wage Inequality'' & QJE & firm \\
Card, D., Rothstein, J., and Yi, M. (2024), ``Industry Wage Differentials: A Firm-Based Approach'' & JOLE & firm \\
Card, D., Rothstein, J., and Yi, M. (2025), ``Location, Location, Location'' & AEJ:Applied & firm \\
Carlsson, M., Messina, J., and Skans, O.N. (2016), ``Wage Adjustment and Productivity Shocks'' & EJ & firm \\
Carneiro, A., Portugal, P., Raposo, P., and Rodrigues, P. (2023), ``The Persistence of Wages'' & JoE & firm \\
Casarico, A., and Lattanzio, S. (2024), ``What Firms Do: Gender Inequality in Linked Employer--Employee Data'' & JOLE & firm \\
Cornelissen, T., Dustmann, C., and Schönberg, U. (2017), ``Peer Effects in the Workplace'' & AER & firm \\
Corradini, V., Lagos, L., and Sharma, G. (2025), ``Collective Bargaining for Women: How Unions Can Create Female-Friendly Jobs'' & QJE & firm \\
Coube, M., Fontes, L.F., and Rocha, R. (2026), ``Public Services Under Private Management'' & QJE & firm \\
Coudin, E., Maillard, S., T{\^o}, M., and Tr{\'e}guier, J. (2026), ``Mothers' Sorting into Lower-Paying Firms: The Gendered Firm Premium Differentials After Childbirth in the French Labor Market'' & JHR & firm \\
Crane, L., Hyatt, H., and Murray, S. (2023), ``Cyclical Labor Market Sorting'' & JoE & firm \\
Daruich, D., Di Addario, S., and Saggio, R. (2023), ``The Effects of Partial Employment Protection Reforms: Evidence from Italy'' & ReStud & firm \\
Dauth, W., Findeisen, S., Moretti, E., and Suedekum, J. (2022), ``Matching in Cities'' & JEEA & firm \\
Davidson, C., Heyman, F., Matusz, S., Sjöholm, F., and Zhu, S.C. (2012), ``Liberalized Trade and Worker-Firm Matching'' & AER & firm \\
De Melo, R.L. (2018), ``Firm Wage Differentials and Labor Market Sorting: Reconciling Theory and Evidence'' & JPE & firm \\
Demir, B., Fieler, A.C., Xu, D.Y., and Yang, K.K. (2024), ``O-Ring Production Networks'' & JPE & firm \\
Di Addario, S., Kline, P., Saggio, R., and Sølvsten, M. (2023), ``It Ain't Where You're from, It's Where You're at: Hiring Origins, Firm Heterogeneity, and Wages'' & JoE & firm \\
Dodini, S., Stansbury, A., and Willén, A. (2026), ``Who Pays for Unions?'' & QJE & firm \\
Dostie, B., Li, J., Card, D., and Parent, D. (2023), ``Employer Policies and the Immigrant--Native Earnings Gap'' & JoE & firm \\
Drenik, A., J{\"a}ger, S., Plotkin, P., and Schoefer, B. (2023), ``Paying Outsourced Labor: Direct Evidence from Linked Temp Agency--Worker--Client Data'' & ReStat & firm \\
Dustmann, C., Glitz, A., Schönberg, U., and Brücker, H. (2016), ``Referral-Based Job Search Networks'' & ReStud & firm \\
Dustmann, C., Lindner, A., Sch{\"o}nberg, U., Umkehrer, M., and vom Berge, P. (2022), ``Reallocation Effects of the Minimum Wage'' & QJE & firm \\
Eliason, M., Hensvik, L., Kramarz, F., and Skans, O. (2023), ``Social Connections and the Sorting of Workers to Firms'' & JoE & firm \\
Engbom, N. and Moser, C. (2022), ``Earnings Inequality and the Minimum Wage: Evidence from Brazil'' & AER & firm \\
Engbom, N., Moser, C., and Sauermann, J. (2023), ``Firm Pay Dynamics'' & JoE & firm \\
Fackler, D., Mueller, S., and Stegmaier, J. (2021), ``Explaining Wage Losses After Job Displacement: Employer Size and Lost Firm Wage Premiums'' & JEEA & firm \\
Flabbi, L., Macis, M., Moro, A., and Schivardi, F. (2019), ``Do Female Executives Make a Difference? The Impact of Female Leadership on Gender Gaps and Firm Performance'' & EJ & firm \\
Fluchtmann, J., Glenny, A.M., Harmon, N., and Maibom, J. (2024), ``Unemployed Job Search Across People and Over Time: Evidence from Applied-for Jobs'' & JOLE & firm \\
Fluchtmann, J., Glenny, A.M., Harmon, N.A., and Maibom, J. (2024), ``The Gender Application Gap: Do Men and Women Apply for the Same Jobs?'' & AEJ:Policy & firm \\
Folke, O. and Rickne, J. (2022), ``Sexual Harassment and Gender Inequality in the Labor Market'' & QJE & firm \\
Fr{\'i}as, J.A., Kaplan, D.S., Verhoogen, E., and Alfaro-Serrano, D. (2024), ``Exports and Wage Premiums: Evidence from Mexican Employer--Employee Data'' & ReStat & firm \\
Gallen, Y. (2024), ``Motherhood and the Gender Productivity Gap'' & JEEA & firm \\
Garin, A. and Silvério, F. (2024), ``How Responsive Are Wages to Firm-Specific Changes in Labour Demand? Evidence from Idiosyncratic Export Demand Shocks'' & ReStud & firm \\
Gathmann, C., Helm, I., and Schönberg, U. (2020), ``Spillover Effects of Mass Layoffs'' & JEEA & firm \\
Gendron-Carrier, N. (2026), ``Prior Work Experience and Entrepreneurship: The Careers of Young Entrepreneurs'' & JOLE & firm \\
Gerard, F., Lagos, L., Severnini, E., and Card, D. (2021), ``Assortative Matching or Exclusionary Hiring? The Impact of Employment and Pay Policies on Racial Wage Differences in Brazil'' & AER & firm \\
Goldschmidt, D. and Schmieder, J.F. (2017), ``The Rise of Domestic Outsourcing and the Evolution of the German Wage Structure'' & QJE & firm \\
Haanwinckel, D. (2025), ``Supply, Demand, Institutions, and Firms: A Theory of Labor Market Sorting and the Wage Distribution'' & AER & firm \\
Halla, M., Schmieder, J., and Weber, A. (2020), ``Job Displacement, Family Dynamics, and Spousal Labor Supply'' & AEJ:Applied & firm \\
Haltiwanger, J., Hyatt, H.R., and Spletzer, J.R. (2024), ``Rising Top, Falling Bottom: Industries and Rising Wage Inequality'' & AER & firm \\
Harju, J., Jäger, S., and Schoefer, B. (2025), ``Voice at Work'' & AEJ:Applied & firm \\
Huitfeldt, I., Kostøl, A., Nimczik, J., and Weber, A. (2023), ``Internal Labor Markets: A Worker Flow Approach'' & JoE & firm \\
Irarrazabal, A., Moxnes, A., and Ulltveit-Moe, K.H. (2013), ``Heterogeneous Firms or Heterogeneous Workers? Implications for Exporter Premiums and the Gains from Trade'' & ReStat & firm \\
Jarosch, G., Nimczik, J.S., and Sorkin, I. (2024), ``Granular Search, Market Structure, and Wages'' & ReStud & firm \\
Johnston, A.C. and Johnston, C. (2019), ``Is Compassion a Good Career Move? Nonprofit Earnings Differentials from Job Changes'' & JHR & firm \\
Jäger, S., Schoefer, B., and Heining, J. (2021), ``Labor in the Boardroom'' & QJE & firm \\
Jäger, S., Schoefer, B., Young, S., and Zweimüller, J. (2020), ``Wages and the Value of Nonemployment'' & QJE & firm \\
Kleven, H., Kreiner, C., Larsen, K., and Søgaard, J. (2025), ``Micro Versus Macro Labor Supply Elasticities: The Role of Dynamic Returns to Effort'' & AER & firm \\
Kline, P., Saggio, R., and Sølvsten, M. (2020), ``Leave-Out Estimation of Variance Components'' & ECMA & firm \\
Labanca, C. and Pozzoli, D. (2022), ``Constraints on Hours Within the Firm'' & JOLE & firm \\
Labanca, C. and Pozzoli, D. (2026), ``Hours Constraints and Wage Differentials Across Firms'' & JHR & firm \\
Lachowska, M., Mas, A., and Woodbury, S.A. (2020), ``Sources of Displaced Workers' Long-Term Earnings Losses'' & AER & firm \\
Lachowska, M., Mas, A., Saggio, R., and Woodbury, S. (2023), ``Do Firm Effects Drift? Evidence from Washington Administrative Data'' & JoE & firm \\
Lachowska, M., Mas, A., Saggio, R., and Woodbury, S.A. (2026), ``Work Hours Mismatch'' & ECMA & firm \\
Lagos, L. (2026), ``Union Bargaining Power and the Amenity-Wage Trade-Off'' & AER & firm \\
Lamadon, T., Mogstad, M., and Setzler, B. (2022), ``Imperfect Competition, Compensating Differentials, and Rent Sharing in the US Labor Market'' & AER & firm \\
Lavetti, K. and Schmutte, I. (2023), ``Gender Differences in Sorting on Wages and Risk'' & JoE & firm \\
Lochner, B. and Merkl, C. (2026), ``Gender-Specific Application Behaviour, Matching, and the Residual Gender Earnings Gap'' & EJ & firm \\
Lochner, B. and Schulz, B. (2024), ``Firm Productivity, Wages, and Sorting'' & JOLE & firm \\
Machado, C., Neto, V.P., and Szerman, C. (2026), ``Firm and Worker Responses to Extensions in Paid Maternity Leave'' & JHR & firm \\
Macis, M. and Schivardi, F. (2016), ``Exports and Wages: Rent Sharing, Workforce Composition, or Returns to Skills?'' & JOLE & firm \\
Morchio, I. and Moser, C. (2026), ``The Gender Pay Gap: Micro Sources and Macro Consequences'' & AER & firm \\
Mueller, A.I., Osterwalder, D., Zweimüller, J., and Kettemann, A. (2024), ``Vacancy Durations and Entry Wages: Evidence from Linked Vacancy-Employer-Employee Data'' & ReStud & firm \\
Muñoz, M. (2024), ``Trading Nontradables: The Implications of Europe's Job-Posting Policy'' & QJE & firm \\
Orefice, G. and Peri, G. (2026), ``Immigration and Worker-Firm Matching'' & ReStat & firm \\
Ost, B., Pan, W., and Webber, D. (2026), ``College Networks: The Importance of Employer Connections'' & JOLE & firm \\
Portugal, P., Reis, H., Guimarães, P., and Cardoso, A.R. (2026), ``What Lies Behind the Returns to Schooling: The Role of Labor Market Sorting and Worker Heterogeneity'' & ReStat & firm \\
Raposo, P., Portugal, P., and Carneiro, A. (2021), ``The Sources of the Wage Losses of Displaced Workers: The Role of the Reallocation of Workers into Firms, Matches, and Job Titles'' & JHR & firm \\
Rinz, K. (2022), ``Did Timing Matter? Life Cycle Differences in Effects of Exposure to the Great Recession'' & JOLE & firm \\
Schmieder, J. (2023), ``Establishment Age and Wages'' & JoE & firm \\
Schmieder, J.F., von Wachter, T., and Heining, J. (2023), ``The Costs of Job Displacement Over the Business Cycle and Its Sources: Evidence from Germany'' & AER & firm \\
Serafinelli, M. (2019), ```Good' Firms, Worker Flows, and Local Productivity'' & JOLE & firm \\
Setzler, B. and Tintelnot, F. (2021), ``The Effects of Foreign Multinationals on Workers and Firms in the United States'' & QJE & firm \\
Song, J., Price, D.J., Guvenen, F., Bloom, N., and Von Wachter, T. (2019), ``Firming Up Inequality'' & QJE & firm \\
Sorkin, I. (2017), ``The Role of Firms in Gender Earnings Inequality: Evidence from the United States'' & AER & firm \\
Sorkin, I. (2018), ``Ranking Firms Using Revealed Preference'' & QJE & firm \\
Staiger, M. (2026), ``The Intergenerational Transmission of Employers and the Earnings of Young Workers'' & ReStat & firm \\
Stoyanov, A. and Zubanov, N. (2012), ``Productivity Spillovers Across Firms Through Worker Mobility'' & AEJ:Applied & firm \\
Taber, C. and Vejlin, R. (2020), ``Estimation of a Roy/Search/Compensating Differential Model of the Labor Market'' & ECMA & firm \\
Wong, H.C. (2026), ``Understanding High-Wage Firms: Monopoly, Monopsony, and Bargaining Power'' & AER & firm \\
Woodcock, S. (2023), ``The Determinants of Displaced Workers' Wages: Sorting, Matching, Selection, and the Hartz Reforms'' & JoE & firm \\
\addlinespace
\multicolumn{3}{l}{\emph{Panel B: Other unit effects (55)}} \\[2pt]
Abrams, D., Galbiati, R., Henry, E., and Philippe, A. (2022), ``When in Rome... On Local Norms and Sentencing Decisions'' & JEEA & place \\
Adhvaryu, A., Bassi, V., Nyshadham, A., and Tamayo, J. (2026), ``No Line Left Behind: Assortative Matching Inside the Firm'' & ReStat & manager \\
Adhvaryu, A., Gauthier, J.-F., Nyshadham, A., and Tamayo, J. (2024), ``Absenteeism, Productivity, and Relational Contracts Inside the Firm'' & JEEA & manager \\
Agha, L., Ericson, K.M., and Zhao, X. (2023), ``The Impact of Organizational Boundaries on Health Care Coordination and Utilization'' & AEJ:Policy & place \\
Allcott, H., Diamond, R., Dubé, J.-P., Handbury, J., Rahkovsky, I., and Schnell, M. (2019), ``Food Deserts and the Causes of Nutritional Inequality'' & QJE & place \\
Avdic, D., Ivets, M., Lagerqvist, B., and Sriubaite, I. (2023), ``Providers, Peers and Patients. How Do Physicians' Practice Environments Affect Patient Outcomes?'' & JHE & physician \\
Bailey, M., Johnston, D., Koenen, M., Kuchler, T., Russel, D., and Stroebel, J. (2026), ``The Social Integration of International Migrants: Evidence from the Networks of Syrians in Germany'' & JPE & place \\
Bargain, O., Etienne, A., and Melly, B. (2026), ``Is the Public Sector Losing the Battle for Talent? Evidence from Long French Panel Data'' & EJ & employment sector \\
Bednar, S. and Gicheva, D. (2014), ``Are Female Supervisors More Female-Friendly?'' & AER & manager \\
Benson, A., Li, D., and Shue, K. (2019), ``Promotions and the Peter Principle'' & QJE & manager \\
Best, M.C., Hjort, J., and Szakonyi, D. (2023), ``Individuals and Organizations as Sources of State Effectiveness'' & AER & public procurement organization \\
Bilal, A. (2023), ``The Geography of Unemployment'' & QJE & firm (non-wage) \\
Bjerre-Nielsen, A. and Gandil, M.H. (2024), ``Attendance Boundary Policies and the Limits to Combating School Segregation'' & AEJ:Policy & school \\
Böhm, M.J., Metzger, D., and Strömberg, P. (2023), ```Since You're So Rich, You Must Be Really Smart': Talent, Rent Sharing, and the Finance Wage Premium'' & ReStud & industry sector \\
Cantoni, E. and Pons, V. (2022), ``Does Context Outweigh Individual Characteristics in Driving Voting Behavior? Evidence from Relocations Within the United States'' & AER & place \\
Chyn, E. and Shenhav, N. (2025), ``Place Effects and Geographic Inequality in Health at Birth'' & AEJ:Policy & place \\
Dahis, R., Schiavon, L., and Scot, T. (2025), ``Selecting Top Bureaucrats: Admission Exams and Performance in Brazil'' & ReStat & court \\
De la Roca, J., and Puga, D. (2017), ``Learning by Working in Big Cities'' & ReStud & place \\
Ding, H. (2026), ``Geographic Variation in Mental Health Treatment Utilization: Evidence from Migration'' & AEJ:Policy & place \\
Doyle, J.J. and Staiger, B. (2025), ``Physician Group Influences on Treatment Intensity and Health: Evidence from Physician Switchers'' & AEJ:Policy & physician \\
Feigenberg, B. and Miller, C. (2021), ``Racial Divisions and Criminal Justice: Evidence from Southern State Courts'' & AEJ:Policy & place \\
Fenizia, A. (2022), ``Managers and Productivity in the Public Sector'' & ECMA & manager \\
Finkelstein, A., Gentzkow, M., and Li, D. (2025), ``What Drives Risky Prescription Opioid Use? Evidence from Migration'' & QJE & place \\
Finkelstein, A., Gentzkow, M., and Williams, H. (2016), ``Sources of Geographic Variation in Health Care: Evidence from Patient Migration'' & QJE & place \\
Finkelstein, A., Gentzkow, M., and Williams, H. (2021), ``Place-Based Drivers of Mortality: Evidence from Migration'' & AER & place \\
Frederiksen, A., Kahn, L.B., and Lange, F. (2020), ``Supervisors and Performance Management Systems'' & JPE & manager \\
Geruso, M. and Layton, T. (2020), ``Upcoding: Evidence from Medicare on Squishy Risk Adjustment'' & JPE & insurance sector \\
Giupponi, G., Joyce, R., Lindner, A., Waters, T., Wernham, T., and Xu, X. (2024), ``The Employment and Distributional Impacts of Nationwide Minimum Wage Changes'' & JOLE & place \\
Godøy, A. and Huitfeldt, I. (2020), ``Regional Variation in Health Care Utilization and Mortality'' & JHE & place \\
Gottlieb, J.D., Polyakova, M., Rinz, K., Shiplett, H., and Udalova, V. (2025), ``The Earnings and Labor Supply of U.S. Physicians'' & QJE & place \\
Hegde, D., Ljungqvist, A., and Raj, M. (2026), ``Racial Promotion Gaps'' & AER & manager \\
Hinnosaar, M. and Liu, E.M. (2022), ``Malleability of Alcohol Consumption: Evidence from Migrants'' & JHE & place \\
Hirsch, B., Jahn, E.J., Manning, A., and Oberfichtner, M. (2022), ``The Urban Wage Premium in Imperfect Labor Markets'' & JHR & place \\
Holz, N. (2026), ``Patient Sorting and Downstream Spending: Evidence from an Information Disclosure Program'' & JHE & physician \\
Hut, S. (2020), ``Determinants of Dietary Choice in the US: Evidence from Consumer Migration'' & JHE & place \\
Jackson, C.K. (2013), ``Match Quality, Worker Productivity, and Worker Mobility: Direct Evidence from Teachers'' & ReStat & school \\
Jelveh, Z., Kogut, B., and Naidu, S. (2024), ``Political Language in Economics'' & EJ & journal \\
Lachowska, M., Sorkin, I., and Woodbury, S.A. (2025), ``Employers and Unemployment Insurance Take-Up'' & AER & firm (non-wage) \\
Lazear, E.P., Shaw, K.L., and Stanton, C.T. (2015), ``The Value of Bosses'' & JOLE & manager \\
Limodio, N. (2021), ``Bureaucrat Allocation in the Public Sector: Evidence from the World Bank'' & EJ & place \\
Lyubich, E. (2025), ``The Role of People Versus Places in Individual Carbon Emissions'' & AER & place \\
Mansfield, R.K. (2015), ``Teacher Quality and Student Inequality'' & JOLE & school-course \\
Martellini, P., Schoellman, T., and Sockin, J. (2024), ``The Global Distribution of College Graduate Quality'' & JPE & place \\
Molitor, D. (2018), ``The Evolution of Physician Practice Styles: Evidence from Cardiologist Migration'' & AEJ:Policy & place \\
Muñoz, P. and Otero, C. (2025), ``Managers and Public Hospital Performance'' & AER & manager \\
Muñoz, P. and Prem, M. (2024), ``Managers' Productivity and Recruitment in the Public Sector'' & AEJ:Policy & manager \\
Rivera, R. (2025), ``Do Peers Matter in the Police Academy?'' & AEJ:Applied & police assignment \\
Sacarny, A. (2018), ``Adoption and Learning Across Hospitals: The Case of a Revenue-Generating Practice'' & JHE & physician \\
Salm, M. and Wübker, A. (2020), ``Sources of Regional Variation in Healthcare Utilization in Germany'' & JHE & place \\
Saxby, K., Buchmueller, T., de New, S.C., and Petrie, D. (2025), ``Regional Variation in Mental Healthcare Utilization and Suicide: Evidence from Movers in Australia'' & JHE & place \\
Simeonova, E., Skipper, N., and Thingholm, P.R. (2024), ``Physician Health Management Skills and Patient Outcomes'' & JHR & physician \\
Simonsen, M., Skipper, L., Skipper, N., and Thingholm, P.R. (2021), ``Discontinuity in Care: Practice Closures Among Primary Care Providers and Patient Health Care Utilization'' & JHE & physician \\
Weidmann, B., Vecci, J., Said, F., Bhalotra, S., Adhvaryu, A., Nyshadham, A., Tamayo, J., and Deming, D. (2026), ``How Do You Identify a Good Manager?'' & QJE & manager \\
Zeltzer, D., Einav, L., Chasid, A., and Balicer, R.D. (2021), ``Supply-Side Variation in the Use of Emergency Departments'' & JHE & place \\
Zwick, E. (2021), ``The Costs of Corporate Tax Complexity'' & AEJ:Policy & tax preparer \\
\end{longtable}
}

\section{AKM bias and goodness-of-fit tests}\label{S-app:mobility}

\subsection{Static Roy and Solon models}\label{S-app:roy}

To illustrate the pairwise balance of Example~\ref{ex:balance} and the job-to-job shared sign of Section~\ref{sec:twofirms}, we present a static Roy model with any number of firms. In this model, mean selection is positive in both directions, so the population figure is asymmetric and exogenous mobility fails. Even so, pairwise balance holds on every pair, so the population two-period mover estimator without time effects recovers the firm effects. Between any two firms, workers who move in the more common direction are willing to switch for modest match gains on average, whereas workers who move in the opposite direction have larger match gains on average. \citet{S-solon1988}'s two-sector model is the two-firm special case.

\subsubsection*{Static Roy model}

\textit{Model setup.} There are $J$ firms with fixed pay premia $\psi_1,\dots,\psi_J$ and initial employment shares $\pi_1,\dots,\pi_J$. In period 0, each worker starts in an initial job and receives one new offer, where a worker at firm $j$ receives an offer from firm $k$ with probability $\lambda_{jk}$. The aggregate mass of offers from firm $k$ to workers at firm $j$ is therefore $O_{jk}=\pi_j\lambda_{jk}$.

In period $t\in\{0,1\}$, worker $i$ at firm $j$ earns $\alpha_i+\psi_j+\eta_{ij}+\varepsilon_{it}$, where $\alpha_i$ is a worker effect, $\eta_{ij}$ is a match effect, and $\varepsilon_{it}$ is a transitory shock. Considering firms $j$ and $k$, the firm pay difference is $\psi_k-\psi_j$, the match difference is $X_{jk}=\eta_{ik}-\eta_{ij}$, and the nonpay amenity difference is $a_{jk}$. The worker decides to move in period 1 from $j$ to $k$ when the utility gain from moving is positive, $U_{jk}=\psi_k-\psi_j+X_{jk}+a_{jk} > 0$. The resulting mover flow from $j$ to $k$ is the offer mass times the acceptance probability, $f_{jk}=O_{jk}\Pr(U_{jk}>0\mid j,k)$. Mean selection on moves from $j$ to $k$ is the average change in match quality and transitory pay among movers, $s_{jk}=\mathrm E[X_{jk}+\varepsilon_{i1}-\varepsilon_{i0}\mid j,k,U_{jk}>0]$.

\textit{Assumptions.} For every ordered pair of distinct firms $(j,k)$:
\begin{enumerate}
\item[(i)] \emph{Zero-mean match differences:} $\mathrm E[X_{jk}\mid j,k]=0$ with $\mathrm E[|X_{jk}|\mid j,k]<\infty$, as when initial jobs are unselected fresh draws and mean firm pay differences are in $\psi$.
\item[(ii)] \emph{No drift:} transitory wage changes have mean zero given each directed move, $\mathrm E[\varepsilon_{i1}-\varepsilon_{i0}\mid j,k,U_{jk}>0]=0$.
\item[(iii)] \emph{Match--amenity independence:} $X_{jk}$ and $a_{jk}$ are independent given $(j,k)$. Writing $h_{jk}(x)=\Pr(a_{jk}>-(\psi_k-\psi_j)-x)$ for the probability of moving given $X_{jk}=x$, $h_{jk}(X_{jk})$ is not almost surely constant.
\item[(iv)] \emph{Equal offer masses:} $O_{jk}=O_{kj}$ (as when offers are drawn from all firms in proportion to firm size, $\lambda_{jk}=\pi_k$, so $O_{jk}=\pi_j\pi_k=O_{kj}$).
\item[(v)] \emph{Symmetric draws and no ties:} $(X_{kj},a_{kj})$ has the same distribution as $(-X_{jk},-a_{jk})$, as when initial and offered jobs are unselected draws, and utility ties have probability zero ($\Pr(U_{jk}=0)=0$).
\end{enumerate}

\textit{Result.} Under assumptions (i)--(iii), selection is positive on every offered direction ($s_{jk}>0$ whenever $O_{jk}>0$), so on every pair offered in both directions ($O_{jk}>0$ and $O_{kj}>0$) the shared sign holds and the symmetry gap is positive ($g_{jk}>0$). Under assumptions (i)--(ii) and (iv)--(v), pairwise balance ($f_{jk}s_{jk}=f_{kj}s_{kj}$) holds on every pair, with a direction that has no movers contributing zero, so $B'Fs=0$ and the population two-period mover estimator without time effects recovers $\psi$ on a connected mover graph up to the normalization. Under all five assumptions (i)--(v), both properties hold together.

\textit{Proof.} First suppose (i)--(iii) hold and fix an offered direction ($O_{jk}>0$). By (ii), $s_{jk}=\mathrm E[X_{jk}\mid j,k,U_{jk}>0]$, so $f_{jk}s_{jk}=O_{jk}\mathrm E[X_{jk}1\{U_{jk}>0\}]$ is the offer mass times the mean match gain per offer (counting rejected offers as zero). By (iii), $\mathrm E[X_{jk}1\{U_{jk}>0\}]=\mathrm E[X_{jk}h_{jk}(X_{jk})]$ with $h_{jk}$ nondecreasing. Because $\mathrm E[X_{jk}]=0$ by (i), this expectation equals $\Cov(X_{jk},h_{jk}(X_{jk}))$. Since $h_{jk}$ is nondecreasing and $h_{jk}(X_{jk})$ is not almost surely constant by (iii), an independent copy $X_{jk}'$ of $X_{jk}$ gives
\[
C_{jk}=\mathrm E[X_{jk}h_{jk}(X_{jk})]=\tfrac12\mathrm E\big[(X_{jk}-X_{jk}')(h_{jk}(X_{jk})-h_{jk}(X_{jk}'))\big]>0.
\]
This implies $q_{jk}=\Pr(U_{jk}>0\mid j,k)\in(0,1)$, since $q_{jk}\in\{0,1\}$ would make $h_{jk}(X_{jk})$ constant and $C_{jk}=0$. Dividing $f_{jk}s_{jk}=O_{jk}C_{jk}$ by $f_{jk}=O_{jk}q_{jk}$ gives $s_{jk}=C_{jk}/q_{jk}>0$. When both directions are offered, $s_{jk}>0$ and $s_{kj}>0$, so the shared sign holds and $g_{jk}=s_{jk}+s_{kj}>0$.

Next suppose (i)--(ii) and (iv)--(v) hold. Fix a pair of distinct firms and write $O=O_{jk}=O_{kj}$, $X=X_{jk}$, and $U=U_{jk}$. By (ii), $f_{jk}s_{jk}=O\,\mathrm E[X1\{U>0\}]$ and $f_{kj}s_{kj}=O\,\mathrm E[X_{kj}1\{U_{kj}>0\}]$. By (iv)--(v), $(X_{kj},U_{kj})$ has the same distribution as $(-X,-U)$ and $1\{U<0\}=1-1\{U>0\}$ almost surely, so
\[
f_{kj}s_{kj}=-O\,\mathrm E[X1\{U<0\}]=O\,\mathrm E[X1\{U>0\}]-O\,\mathrm E[X]=f_{jk}s_{jk}.
\]
With this equality, moves in the two directions cancel in $B'Fs$, so $B'Fs=0$ and Lemma~\ref{prop:split}(a) implies $\psi^{\mathrm{AKM}}=\psi$.

Finally, under all of (i)--(v) with $q=q_{jk}$ and $C=C_{jk}$, assumption (v) gives $q_{kj}=\Pr(U_{kj}>0\mid k,j)=\Pr(-U>0\mid j,k)=\Pr(U<0\mid j,k)=1-q$ and, with (i), $C_{kj}=-\mathrm E[X1\{U<0\}]=C$. Hence $s_{jk}=C/q$, $s_{kj}=C/(1-q)$, and $g_{jk}=C/[q(1-q)]$. The flows $Oq$ and $O(1-q)$ then offset $C/q$ and $C/(1-q)$, leaving $f_{jk}s_{jk}=f_{kj}s_{kj}=OC$. $\square$

\textit{When pairwise balance or the shared sign fails.} Pairwise balance can fail even when mean selection is positive in both directions. Under (i), (ii), and (v), the mean match gain per offer is the same in both directions. If this gain is nonzero, unequal offer masses break pairwise balance. Mean selection is positive in both directions as long as (iii) also holds.

Consider two firms with equal firm effects, a standard normal match difference, and no amenity difference. Workers accept half of all offers in each direction, so a two-to-one ratio of offer masses implies a two-to-one ratio of mover flows. Mean selection among movers is $\sqrt{2/\pi}\approx 0.798$ log units in both directions. The AKM estimand of the gap is therefore $\sqrt{2/\pi}/3\approx 0.266$ log units in absolute value, even though the true gap is zero. The shared-sign interval $[-0.798,0.798]$ still contains the true gap.

By contrast, in a job ladder model, which can arise here with multiple periods, incumbent workers who have moved before may hold better matches on average than workers in freshly drawn jobs, which can break both (i) and (v). For example, workers moving up to a higher-paying firm may give up good incumbent matches for small new ones on average ($s_{jk}<0$), while workers moving to lower-paying firms do so only for large match gains on average ($s_{kj}>0$).

\subsubsection*{Two-sector model in Solon (1988)}

\citet{S-solon1988} studies two sectors with mean wage gap $\theta$. Each worker draws an initial job and one offer independently from the same distributions, a share $p$ of them in sector 1, and moves if the offer raises $w-ad$, where $d$ indicates sector 1. For cross-sector moves, this is the model above with $J=2$ and the sectors as firms. Offer masses are $O_{01}=O_{10}=p(1-p)$. Because initial and offered matches are independent draws from the same distribution and the amenity difference is a fixed $\pm a$, $(X_{10},a_{10})$ has the distribution of $(-X_{01},-a_{01})$. The match difference has mean zero, there is no transitory drift, ties have probability zero, and the amenity, being constant, is independent of the match. The result above therefore gives pairwise balance and positive selection in both directions, and within-sector job changes have zero rows in $B$.\footnote{The cancellation appears in a step of Solon's working paper \citep[5--6]{S-solon1986}. It gives $\mathrm E[\Delta w^*\Delta d^*]=\theta p(1-p)=\theta\,\mathrm E[(\Delta d^*)^2]$, where starred changes are zero for stayers, so the selection terms of the two directions cancel and the regression without an intercept is consistent.}

Solon's own estimator has an intercept. Its bias requires a net flow between sectors as well as nonzero mean selection, and his consistency condition $a=\theta$ is the condition of zero net flow. The same mechanism appears in example (iv) of Appendix~\ref{S-app:panel}, in a panel with year effects.

\subsection{The match-model comparison}\label{S-app:match}

\citet{S-chk2013} fit a model with a dummy for every worker--firm match and interpret its small improvement in fit (which we call the \emph{gain}) as limiting the scope for selection on match effects. In this section, we assess the question from Section~\ref{sec:bias} of how AKM bias can be large when the match model improves fit only slightly. We show that the gain comes only from AKM's residual, within-cell dispersion among movers, and transitory noise, while selection absorbed by the firm effects does not enter the gain.

\subsubsection*{Two firms}

In the two-firm monopsony example of Section~\ref{sec:twofirms}, AKM bias can be arbitrarily large with no improvement in fit from the match model. Movers earn $c$ more than incumbents at firm 2 and the same as incumbents at firm 1, so upward movers gain $\theta+c$ and downward movers lose $\theta+c$. Absent within-direction dispersion or noise, AKM estimates the gap as $\theta+c$ when the incumbent gap is $\theta$ and fits every mover's wage change exactly. The match model has the same fit as AKM for any value of $c$ because selection is all in the ``flipping part'' ($\check s=c$, $\bar s=0$).

More generally, the gain in fit arises from the part of movers' wage changes left in the AKM residual. Write $a=(f_{12}-f_{21})/(f_{12}+f_{21})$ for the flow asymmetry in \eqref{eq:bias2}. Because AKM's population fit is $\theta^{\mathrm{AKM}}$ on moves up and $-\theta^{\mathrm{AKM}}$ on moves down, the mean AKM residuals are
\begin{equation}\label{S-eq:unfit2}
m_{12}-\theta^{\mathrm{AKM}}=(1-a)\,\bar s,\qquad m_{21}+\theta^{\mathrm{AKM}}=(1+a)\,\bar s .
\end{equation}
With weights $(1+a)/2$ and $(1-a)/2$, the shares of movers up and down, the mean squared difference $Q$ between a mover's wage change and the change AKM fits is
\begin{equation}\label{S-eq:match2}
Q=\;\underbrace{\;\bar s^{2}\;}_{\mathclap{\substack{\text{common}\\ \text{part}}}}\quad-\quad\underbrace{\;(a\bar s)^{2}\;}_{\mathclap{\substack{\text{absorbed}\\ \text{in the bias}}}}\qquad+\qquad\underbrace{\;\bar V\;}_{\mathclap{\substack{\text{differences}\\ \text{among movers}}}}\;,
\end{equation}
where $\bar V$ is the flow-weighted variance of movers' wage changes within each direction.\footnote{Here $Q$ is defined from noise-free spell means per mover.} The flipping part does not appear in $Q$, and $(a\bar s)^2$ is subtracted because AKM's fitted gap includes $a\bar s$ from the common part. Under sorting on match quality as in \citet{S-chk2013}, with two-way flows, positive selection in both directions makes $(1-a^2)\bar s^2$ positive, and within-direction dispersion $\bar V$ adds to $Q$ when gains vary among movers. In the static Roy model of Appendix~\ref{S-app:roy}, AKM is unbiased under pairwise balance while $Q$ can be arbitrarily large,\footnote{For example, with two firms, equal offer masses, no amenities, and match changes of $\pm c$ with equal probability and $c>|\theta|$, only offers with a gain of $c$ are accepted in either direction. Then AKM is unbiased, $\bar V=0$, and $Q=c^2$.} so a small gain in fit, like $r=0$ in Section~\ref{sec:bias} of the paper, is neither necessary nor sufficient for unbiased AKM.

\subsubsection*{Mover networks}

In a panel with $J$ connected firms and no controls, stayers and within-spell wage variation do not enter the match model's gain in fit, which depends only on movers' spell-mean changes. Take a panel of $N$ person-years without covariates or year effects, in which each stayer has one spell and each of the $N_m$ movers switches once between two distinct firms with two spells of length $n$. We estimate AKM as $y_{it}=\alpha_i+\psi_{J(i,t)}+\varepsilon_{it}$, and for the match model we replace $\psi_{J(i,t)}$ with a dummy for every worker--firm match. On the connected graph AKM has rank $k_A$ equal to the number of workers plus $J-1$, while the match model has rank $k_M$ equal to the number of worker--firm spells (workers plus $N_m$), so $k_M-k_A=N_m-J+1$. Deviations from each spell mean are identical in both models because every spell mean is unconstrained in the match model, and every stayer's single spell mean is already absorbed by $\alpha_i$ in AKM. Profiling out $\alpha_i$ for each mover gives raw gain $G=\mathrm{SSR}_A-\mathrm{SSR}_M$ equal to
\begin{equation}\label{S-eq:Sgain}
G=h\sum_i d_i^2,\qquad h=\frac{n}{2},
\end{equation}
with the sum over movers and $d_i=\Delta\bar y_i-(B\hat\psi)_{e_i}$ equal to mover $i$'s change in spell means minus AKM's fitted firm-effect change.\footnote{With unequal mover spell lengths $n_{i1}$ and $n_{i2}$, replace $h$ by $h_i=n_{i1}n_{i2}/(n_{i1}+n_{i2})$ in \eqref{S-eq:Sgain}. In \eqref{S-eq:Sgainnet} the first two terms become $\sum_e H_e(r_e^H)^2+\sum_i h_i(1-\ell_i^H)V_{e_i}$ with $H_e=\sum_{i\in e}h_i$ and $H_{\mathcal E}=\mathrm{diag}(H_e)$. Here $r^H$ is the residual from projecting $s$ onto $B$ with weights $H_e$ and $\ell_i^H=h_i(\iota_k-\iota_j)'(B'H_{\mathcal E}B)^+(\iota_k-\iota_j)$ for mover $i$ in cell $(j\to k)$, so absorbed selection $B\gamma$ still does not enter $\mathrm E[G]$. With two firms, equal mover spells, and no noise, $G=hN_mQ$ holds in sample when $Q$ in \eqref{S-eq:match2} is computed from empirical spell-mean changes and within-direction variances with divisor $f_e$; changes in spell means need not equal immediate changes around the move.}

Condition on mobility and spell lengths, and suppose that within each spell wages equal a latent match mean plus year-level noise $\varepsilon_{it}$ that is independent across all person-years, with mean zero and variance $\sigma^2$ conditional on the latent match means. Write mover $i$'s noise-free spell-mean change as $(B\psi)_{e_i}+s_{e_i}+u_i$, where the deviations $u_i$ are independent across movers with mean zero and variance $V_{e_i}$. Let $f_e$ be the number of movers in cell $e$ (so $\sum_ef_e=N_m$ in $L=B'FB$). With $r$ the residual of Lemma~\ref{prop:split}, $\iota_j$ the $j$th unit vector, and $\ell_e=(\iota_k-\iota_j)'L^+(\iota_k-\iota_j)$ a mover's leverage in cell $e=(j\to k)$,
\begin{equation}\label{S-eq:Sgainnet}
\mathrm E[G]=h\sum_ef_er_e^2+h\sum_ef_e(1-\ell_e)V_e+\sigma^2(N_m-J+1).
\end{equation}
Write $G_0$ for the sum of the first two terms, the expected gain without transitory noise.\footnote{With $B_m$ the mover-level incidence matrix ($B_m'B_m=L$) and $P_m=B_mL^+B_m'$, we have $G=h\,\Delta\bar y'(I-P_m)\Delta\bar y$. Here $(I-P_m)\mathrm E[\Delta\bar y]$ has entries $r_{e_i}$, $\mathrm{Var}(\Delta\bar y_i)=V_{e_i}+\sigma^2/h$, and $(P_m)_{ii}=\ell_{e_i}$ with $\mathrm{tr}(I-P_m)=N_m-J+1$. \citet[\S3.2.2]{S-kline2024} estimates the mover-weighted mean squared cell residual net of sampling noise on nonbridge cells (cells whose removal leaves the mover graph connected) with repeated movers.} Because $r$ is the residual from projecting $s$ onto the column space of $B$, absorbed selection $B\gamma$ does not enter $r$ or $\mathrm E[G]$, and the first term is zero if and only if $r=0$. The second term is positive whenever $V_e>0$ in a cell with at least two movers, and the third is positive under transitory noise whenever $N_m>J-1$. With two firms and one cell per direction, $\sum_ef_er_e^2/N_m=(1-a^2)\bar s^2$ and $\ell_e=1/N_m$, so $G_0/(hN_m)=Q-\bar V/N_m$ with $\bar V=\sum_ef_eV_e/N_m$.

\textit{CHK's statistic.} \citet{S-chk2013} report the square root of
\[
D=\frac{\mathrm{SSR}_A}{N-k_A}-\frac{\mathrm{SSR}_M}{N-k_M},\qquad\text{so that}\qquad G=(N-k_A)D+(k_M-k_A)\,\mathrm{MSE}_M,
\]
where $\mathrm{MSE}_M=\mathrm{SSR}_M/(N-k_M)$ and $N>k_M$. Under these noise assumptions, $\mathrm E[\mathrm{MSE}_M]=\sigma^2$ so noise cancels in expectation and $\mathrm E[D]=G_0/(N-k_A)$, which still does not depend on absorbed selection $B\gamma$.\footnote{When every worker--firm match is observed once, $N=k_M$, so $\mathrm{SSR}_M=0$ and $D$ is undefined even though $G$ is defined. Under heteroskedastic or serially correlated errors noise need not cancel, and in finite samples a realized $D$ can be close to zero or negative even when movers' changes depart from AKM's fit.} With two firms and movers accounting for share $q_m=2nN_m/N$ of person-years, $hN_m/N=q_m/4$ and $\mathrm E[D]=[N/(N-k_A)](q_m/4)(Q-\bar V/N_m)$. In a large panel with many years per worker ($N/(N-k_A)\approx 1$) and movers at 20 percent of person-years, $\mathrm E[D]$ is about $0.05\,Q$ and $\sqrt{\mathrm E[D]}$ is about $0.22\sqrt{Q}$.

\textit{Covariates and general panels.} With common covariates, such as the year effects of Appendix~\ref{S-app:panel}, and any number of moves or spell lengths per worker, a time-invariant firm-specific shift $\gamma_{J(i,t)}$ lies in the column space of both designs, so both models' residuals and $G$ are unchanged. If the shift applies only to movers, it equals $\gamma_{J(i,t)}$ minus a constant on each stayer's single spell, which still lies in the column space of both designs.

\section{Bounds and inference}\label{S-app:bounds}

\subsection{Panel AKM}\label{S-app:panel}

In this section, we extend Lemma~\ref{prop:split}, Theorem~\ref{thm:ident}, and the bounds of Proposition~\ref{prop:E} of the paper to panel AKM with worker, firm, and year effects. Even when the immediate-move figure is symmetric and immediate moves share a sign, panel AKM can differ from the two-period mover estimator through its all-pairs weights and through year effects.

\medskip\noindent\textit{Setup.} Consider a panel of $N$ worker-period observations generated by
\begin{equation}\label{S-eq:Spanel-level}
y = A\alpha + D\psi + Z\beta + \nu,
\end{equation}
where $A$, $D$, and $Z$ are the matrices of worker, firm, and year indicators (or other time-varying controls), treated as fixed, with conditional mean selection $\mu = \mathrm E[\nu \mid A, D, Z]$. Normalize $\one'\psi = \one'\hat\psi = 0$ on the $J$ connected firms. Let $R$ be the residual-maker for $[A, Z]$, and assume $H = D'RD$ has rank $J - 1$, so panel OLS is $\hat\psi = H^+D'Ry$. For any firm contrast $\theta = a'\psi$ ($a'\one = 0$) defined for the subpopulation $\mathcal W$ of Definition~\ref{def:psi} of the paper and a fixed horizon, write $\hat\theta_P = a'\hat\psi$ for the panel AKM estimator and $\hat\theta_M$ for the two-period mover estimator of $\theta$, with conditional means $\theta^{\mathrm P} = \mathrm E[\hat\theta_P \mid A, D, Z]$ and $\theta^{\mathrm{AKM}} = \mathrm E[\hat\theta_M \mid A, D, Z]$, as in Section~\ref{sec:panel} of the paper.

By the Frisch--Waugh--Lovell theorem, panel OLS is weighted least squares on every chronological within-worker pair of observations, with weight $1/T_i$ for a worker observed $T_i$ times. Let $M_A = I - A(A'A)^+A'$ be the within-worker demeaning matrix. Any two observation vectors $v$ and $x$ satisfy the within-worker identity
\begin{equation}\label{S-eq:Spanel-pairs}
T_i^{-1}\sum_{s<t}(v_{it} - v_{is})(x_{it} - x_{is}) = \sum_{t=1}^{T_i} v_{it}x_{it} - T_i\bar v_i\bar x_i
\end{equation}
for every worker $i$ with $T_i \ge 1$ (with the empty sum zero when $T_i = 1$). Stacking every chronological within-worker pair $(i, s, t)$ with $s < t$ via the pair-differencing matrix $Q$ and the diagonal matrix $F_P$ with entry $1/T_i$ on each pair of worker $i$ therefore gives $Q'F_PQ = M_A$. Write $B_P = QD$ for the differenced firm indicators, $C = QZ$ for the differenced controls, $d = Q\mu$ for pair-differenced mean selection, and $M_C = I - C(C'F_PC)^+C'F_P$ for the residual-maker for $C$ in the $F_P$ inner product.

\begin{propS}[Panel AKM]\label{S-prop:Spanel}
Under \eqref{S-eq:Spanel-level} with $\mathrm{rank}(H) = J - 1$ and $\one'\psi = \one'\hat\psi = 0$, the following hold.
\begin{enumerate}
\item[(a)] Panel AKM's conditional bias is
\[
\gamma^{\mathrm P} = \mathrm E[\hat\psi - \psi \mid A, D, Z] = H^+D'R\mu = (B_P'F_PM_CB_P)^+B_P'F_PM_Cd,
\]
and $\gamma^{\mathrm P} = 0$ if and only if $B_P'F_PM_Cd = 0$.
\item[(b)] Pair-residualized selection decomposes as $M_Cd = M_CB_P\gamma^{\mathrm P} + r$ with $B_P'F_Pr = 0$ and $C'F_Pr = 0$. Adding $D\tilde\gamma$ to $\mu$ (or to $y$) for any $\tilde\gamma$ with $\one'\tilde\gamma = 0$ shifts $\gamma^{\mathrm P}$ (or $\hat\psi$) by $\tilde\gamma$ and leaves $r$ and the level regression residual $Ry - RD\hat\psi$ unchanged.
\item[(c)] For any contrast $\theta = a'\psi$ with $a'\one = 0$, if $\hat\theta_M - \theta \in [\ell_M, u_M]$, then
\[
\hat\theta_P - \theta \in \big[\hat\theta_P - \hat\theta_M + \ell_M,\ \hat\theta_P - \hat\theta_M + u_M\big].
\]
If Assumption~\ref{as:sign} of the paper, given $(A, D, Z)$, is the only restriction on selection, the identified sets for $\theta$ and for $\theta^{\mathrm P}-\theta$ given the panel are the set $\Theta$ of Proposition~\ref{prop:E}(ii) of the paper and $\{\theta^{\mathrm P}-t:t\in\Theta\}$.
\item[(d)] Let $C\beta^{\mathrm P}$ be the conditional mean of $C\hat\beta$, where $\hat\beta$ is panel AKM's estimate of $\beta$. For firms $j\neq k$, let $f^P_{jk} = \sum_{i,\,s<t}\one\{J(i,s)=j,\,J(i,t)=k\}/T_i$, and when $f^P_{jk}>0$, let $m^P_{jk}$ be the $1/T_i$-weighted mean of $\mathrm E[Qy \mid A, D, Z] - C\beta^{\mathrm P}$ over the pairs with $J(i,s)=j$ and $J(i,t)=k$. Then $\psi+\gamma^{\mathrm P}$ is the estimand of the two-period mover estimator with flows $f^P$ and cell means $m^P$. Hence, Lemma~\ref{prop:split} and Theorem~\ref{thm:ident} of the paper hold with $f^P$, $m^P$, and selection $s^P_{jk}=m^P_{jk}-(\psi_k-\psi_j)$ in place of $f$, $m$, and $s$.
\end{enumerate}
\end{propS}

\medskip\noindent\textit{Proof of Proposition~\ref{S-prop:Spanel}.} (a) Concentrating out $[A, Z]$ in \eqref{S-eq:Spanel-level} gives $H\hat\psi = D'Ry = H\psi + D'R\nu$. Because $H = (RD)'(RD)$ has rank $J - 1$ and $RD\one = 0$, any vector $x$ with $Hx = 0$ satisfies $RDx = 0$ and $x'D'R\mu = 0$. Under $\one'\psi = \one'\hat\psi = 0$, taking conditional expectations gives $\gamma^{\mathrm P} = H^+D'R\mu$. From \eqref{S-eq:Spanel-pairs}, $Q'F_PQ = M_A$, $Q'F_PC = M_AZ$, and $C'F_PC = Z'M_AZ$, so
\[
Q'F_PM_CQ = M_A - M_AZ(Z'M_AZ)^+Z'M_A = R.
\]
Pre-multiplying by $D'$ and post-multiplying by $D$ and $\mu$ gives $H = B_P'F_PM_CB_P$ and $D'R\mu = B_P'F_PM_Cd$. Because $B_P'F_PM_Cd$ lies in the range of $H$, $H^+B_P'F_PM_Cd = 0$ holds if and only if $B_P'F_PM_Cd = 0$.

(b) Set $r = M_Cd - M_CB_P\gamma^{\mathrm P}$. Because $M_C'F_P = F_PM_C$ and $C'F_PM_C = 0$, we have $C'F_Pr = 0$ and $B_P'F_Pr = B_P'F_PM_Cd - H\gamma^{\mathrm P} = 0$. Adding $D\tilde\gamma$ with $\one'\tilde\gamma = 0$ to $\mu$ replaces $d$ by $d + B_P\tilde\gamma$, shifts $\gamma^{\mathrm P}$ by $H^+H\tilde\gamma = \tilde\gamma - \one(\one'\tilde\gamma)/J = \tilde\gamma$, and adds $M_CB_P\tilde\gamma - M_CB_P\tilde\gamma = 0$ to $r$; adding $D\tilde\gamma$ to $y$ shifts $\hat\psi$ by $\tilde\gamma$ and adds $RD\tilde\gamma - RD\tilde\gamma = 0$ to $Ry - RD\hat\psi$.

(c) Write $\hat\theta_P - \theta = (\hat\theta_P - \hat\theta_M) + (\hat\theta_M - \theta)$ and apply $\hat\theta_M - \theta \in [\ell_M, u_M]$. By Proposition~\ref{prop:E}(ii) of the paper, the normalized firm effects consistent with the cell means and the shared sign form the set $\Psi_I$. For every $\tilde\psi\in\Psi_I$, the potential wages $y_{it}+\tilde\psi_l-\tilde\psi_{J(i,t)}$, $l\in\mathcal J$, in every period $t$ of the panel have firm effects $\tilde\psi$ and leave all observed wages unchanged. The cell means and $\theta^{\mathrm P}$ are therefore unchanged, so no $\tilde\psi\in\Psi_I$ can be ruled out.

(d) Because $C\beta^{\mathrm P}$ is the $F_P$-weighted projection of $\mathrm E[Qy \mid A, D, Z] - B_P(\psi+\gamma^{\mathrm P})$ on $C$, (b) gives $\mathrm E[Qy \mid A, D, Z] - C\beta^{\mathrm P} = B_P(\psi+\gamma^{\mathrm P}) + r$ with $B_P'F_Pr=0$. Pairs at the same firm have zero rows in $B_P$. Summing over the pairs of each cell with weights $1/T_i$ therefore shows that $\psi+\gamma^{\mathrm P}$ solves the normal equations of the two-period mover estimator with flows $f^P$ and cell means $m^P$. Because $H$ has rank $J-1$, $B_P$ has rank $J-1$ as well, so the cells connect all firms. The lemma and the theorem hold for all positive flows and all cell means on such a network. $\square$

Suppose that the two-period mover estimator uses the reciprocal pairs of the immediate-move figure, which connect all firms, and that, given $(A,D,Z)$, their cell means have zero symmetry gaps and their selection satisfies the shared sign of Assumption~\ref{as:sign} in the paper. Then $\theta^{\mathrm{AKM}} = \theta$ by Proposition~\ref{prop:E}(iii) of the paper. Proposition~\ref{S-prop:Spanel}(c) applied in conditional expectation gives $\theta^{\mathrm P} - \theta = \theta^{\mathrm P} - \theta^{\mathrm{AKM}}$, so panel AKM is unbiased if and only if $\theta^{\mathrm P} = \theta^{\mathrm{AKM}}$.

In the examples below, true worker, firm, and year effects are zero and the listed errors are fixed given the firm paths, so they equal selection $\mu$ and adding true effects of the kinds included in the regression leaves its bias unchanged. Every immediate-move cell mean is zero in examples (i)--(iii) and in the second case of (iv), yet panel AKM is biased in at least one of the reported specifications. In the first case of (iv), the immediate-move means are $+1$ and $+2$ and cancel once weighted by flows without year effects, while with year effects panel AKM is biased.

\subsubsection*{All-pairs weights}

The all-pairs flows $f^P$ of Proposition~\ref{S-prop:Spanel}(d) can differ from the flows of the immediate-move figure. A worker who moves once, with $n_0$ periods at the origin firm and $n_1$ at the destination firm, contributes the difference of spell means, net of the estimated year effects, with weight $n_0n_1/(n_0 + n_1)$. Workers who move more than once also have non-adjacent pairs $(i, s, t)$ across intervening spells, which do not enter the immediate-move figure, so panel OLS is not first-difference OLS.

\medskip\noindent\textit{(i) Within-spell growth.} Two workers are observed on the same four dates. One spends two periods at firm A and then two at B, with errors $(0, 0, 0, 2)$, and the other spends two periods at B and then two at A, with errors $(0, 0, 0, 0)$. Neither error jumps at the move date, so both immediate-move bars and their gap are zero. Panel OLS compares spell means, which differ by $1$ for the first worker and $0$ for the second, giving a B-minus-A bias of $1/2$ both without and with year effects.

\medskip\noindent\textit{(ii) Duration reweighting.} Three workers each move once with constant errors within each spell. The first spends one period at A and one at B with error jump $+1$, the second spends three periods at A and three at B with error jump $-1$, and the third spends one period at B and one at A with error jump $0$, so the immediate-move mean is zero in both directions. Panel OLS weights the three moves by $n_0n_1/(n_0 + n_1) = 1/2$, $3/2$, and $1/2$, giving a B-minus-A bias of $(1/2 - 3/2)/(5/2) = -2/5$ without year effects.

\medskip\noindent\textit{(iii) Repeat movers.} Four workers are observed on the same three dates on firms A, B, and C with firm paths and errors $(\text{A,B,C}) \mapsto (-1, 0, 0)$, $(\text{A,C,B}) \mapsto (0, 0, 0)$, $(\text{C,A,B}) \mapsto (0, 0, -1)$, and $(\text{C,B,A}) \mapsto (0, 0, 0)$. The two immediate $\text{A}\to\text{B}$ moves have changes $+1$ and $-1$, and the other six immediate moves have change $0$, so every directed immediate-move cell has mean $0$. Panel OLS also includes the first-to-third job pairs ($\text{A}\to\text{C}$ change $+1$, $\text{C}\to\text{B}$ change $-1$, and two zeros). Because each worker visits every firm once, without year effects the panel contrast equals the difference in firm means, giving a C-minus-A bias of $0 - (-1/4) = 1/4$; with year effects, panel OLS again gives a C-minus-A bias of $1/4$.

\subsubsection*{Year effects}

With year indicators $Z$, same-firm pairs have zero rows in $B_P$ and enter $\hat\psi$ through $C = QZ$. In a balanced two-date panel on firms A and B with sector-change indicator $D_{\Delta,i} = \one\{J(i,2)=\text{B}\} - \one\{J(i,1)=\text{B}\} \in \{-1, 0, 1\}$, panel AKM coincides with first-difference OLS with an intercept, so the bias in the B-minus-A gap is
\begin{equation}\label{S-eq:Spanel-solon}
\gamma^{\mathrm P}_{\rm B} - \gamma^{\mathrm P}_{\rm A} = \frac{\Cov(D_\Delta, d)}{\Var(D_\Delta)} = \frac{\mathrm E[D_\Delta d] - \mathrm E[D_\Delta]\mathrm E[d]}{\Var(D_\Delta)},
\end{equation}
where moments are sample averages across all workers, including stayers \citep{S-solon1988}. Even when selection balances without an intercept ($\mathrm E[D_\Delta d] = 0$), $\gamma^{\mathrm P}_{\rm B} - \gamma^{\mathrm P}_{\rm A}$ is nonzero whenever net mobility $\mathrm E[D_\Delta]$ and all-worker mean drift $\mathrm E[d]$ are both nonzero.\footnote{In a general panel with year indicators alone, the cross-product $B_P'F_PC = D'M_AZ$ equals zero when each year's firm headcount equals the sum, over workers observed in that year, of their within-sample time shares at that firm, as in a balanced panel with constant firm employment shares. In that case $B_P'F_PM_C = B_P'F_P$, so year effects leave $\hat\psi$ and $\gamma^{\mathrm P}$ unchanged.}

\medskip\noindent\textit{(iv) Net mobility and year effects.} Four workers are observed at two dates with sector-change indicator $D_\Delta = (1, 1, -1, 0)'$, so $\mathrm E[D_\Delta] = 1/4$ and $\Var(D_\Delta) = 11/16$. With error changes $d = (1, 1, 2, 3)'$, $\mathrm E[D_\Delta d] = 0$ and the bias without year effects is $0$, while $\mathrm E[d] = 7/4$ gives bias $-7/11$ with year effects by \eqref{S-eq:Spanel-solon}. With error changes $d = (0, 0, 0, 1)'$ instead, every mover has zero selection change, yet $\mathrm E[d] = 1/4$ gives bias $-1/11$ with year effects through the stayer.

\subsubsection*{Direct bounds with panel weights}

Without year effects or other time-varying controls, summing $w^P = F_PB_P(B_P'F_PB_P)^+a$ within each directed cell $(j, k)$ of the all-pairs network gives cell weights $w^P_{jk}$ on the $1/T_i$-weighted cell means $m^P_{jk}$. Suppose that every cross-firm cell with $w^P_{jk}\neq0$ is observed in both directions and that $s^P_{jk}$ and $s^P_{kj}$ share a sign on each such pair. By Proposition~\ref{prop:E}(i) of the paper with $m^P$ in place of $m$, $\psi_k-\psi_j$ lies between $m^P_{jk}$ and $-m^P_{kj}$ on each such pair. Because $B_P'w^P=a$, every $\tilde\psi$ satisfies $a'\tilde\psi=\sum_{j\neq k}w^P_{jk}(\tilde\psi_k-\tilde\psi_j)$, so the minimum and maximum of $a'\tilde\psi$ subject to these intervals are finite and bound $\theta$. Assuming a shared sign on $s^P_{jk}$ does not follow from Assumption~\ref{as:sign} of the paper (and does not imply it), because $s^P_{jk}$ averages over multi-period differences that include within-spell wage growth and transitions across intervening firms and move types.

With year effects or other time-varying controls, for each feasible assignment of signs the endpoints of a direct bound are the infimum and supremum of $a'\psi$ over $\psi$ (with $\one'\psi = 0$) and $\beta$, subject to the mean change in every signed all-pairs cell, net of the implied firm and control differences, having its assigned sign. When the signs are unknown, the bound runs from the smallest to the largest endpoint across feasible sign assignments. The sign and rank conditions alone do not guarantee finite endpoints, even when stayers' error changes in same-firm cells also share the sign. Consider a two-date panel on firms A and B with one $\text{A}\to\text{B}$ mover ($D_{\Delta,1} = 1$), one $\text{B}\to\text{A}$ mover ($D_{\Delta,2} = -1$), and one firm-A stayer ($D_{\Delta,3} = 0$), all with observed wage change $\Delta y_i = 0$. For any candidate gap $\theta = \psi_{\rm B} - \psi_{\rm A} \in \mathbb{R}$, setting the common year change to $\beta = -|\theta|$ gives implied error changes
\[
(d_1, d_2, d_3) = (|\theta| - \theta,\ |\theta| + \theta,\ |\theta|) \ge 0,
\]
so $\Delta y_i = D_{\Delta,i}\theta + \beta + d_i$ holds with $d_i \ge 0$ for all three workers at every $\theta \in \mathbb{R}$, and the bound on $\theta$ is $(-\infty, +\infty)$. In this example, setting mean error change among stayers to zero gives $\beta = 0$, and the mover inequalities then imply $\theta = 0$.

\subsection{Group-level bounds}\label{S-app:groups}

We use the grouped cells of Section~\ref{sec:grouped} of the paper, with group means $\Psi_g$, selection $S_{gh}$, and composition $C_{gh}$ as in \eqref{eq:Mgh}.

\begin{asmS}[Grouped shared sign at slack $\omega$]\label{S-as:groups}
Firms are partitioned into groups, and $P_G$ is a set of pairs of groups $\{g,h\}$, each observed in both directions. For a slack $\omega\ge0$ and every $\{g,h\}\in P_G$, there is $\sigma\in\{-1,1\}$ such that $\sigma(S_{gh}+C_{gh})\ge-\omega$ and $\sigma(S_{hg}+C_{hg})\ge-\omega$.
\end{asmS}

At $\omega=0$, Assumption~\ref{S-as:groups} is Assumption~\ref{as:groupsign} of the paper. It holds on a pair if and only if $\Psi_h-\Psi_g$ lies in the interval between $M_{gh}$ and $-M_{hg}$ widened by $\omega$ at each end, as we show in the proof of Proposition~\ref{S-prop:groups}.

The next lemma gives sufficient conditions in terms of pairs of firms. Fix a pair $\{g,h\}$ of groups and a move type. Index by $p$ the pairs of firms $\{j,k\}$ with $j\in g$, $k\in h$, and movers in at least one direction between them. Let $\pi^+_p=\pi_{jk}$ be the share of movers from $g$ to $h$ who move from $j$ to $k$, and $\pi^-_p=\pi_{kj}$ the share of movers from $h$ to $g$ who move from $k$ to $j$. When a cell has no movers, we set its share and its selection to zero. Write $s^+_p=s_{jk}$ and $s^-_p=s_{kj}$, so that $S_{gh}=\sum_p\pi^+_ps^+_p$ and $S_{hg}=\sum_p\pi^-_ps^-_p$.

\begin{lemS}[Shared sign for group cells]\label{S-lem:Sagg}
\begin{enumerate}
\item[(i)] \emph{One sign for the group pair.} If there is $\sigma\in\{-1,1\}$ with $\sigma s^+_p\ge0$ whenever $\pi^+_p>0$ and $\sigma s^-_p\ge0$ whenever $\pi^-_p>0$, then $\sigma S_{gh}\ge0$ and $\sigma S_{hg}\ge0$.
\item[(ii)] \emph{Sign uncorrelated with direction.} Suppose instead that each $p$ has its own sign $\varepsilon_p\in\{-1,1\}$, with $\varepsilon_ps^+_p\ge0$ whenever $\pi^+_p>0$ and $\varepsilon_ps^-_p\ge0$ whenever $\pi^-_p>0$. Let $A_p=\pi^+_p|s^+_p|$ and $B_p=\pi^-_p|s^-_p|$, and let $r_p=A_p/(A_p+B_p)$ when $A_p+B_p>0$. If $\varepsilon_p$ and $r_p$ are uncorrelated under weights proportional to $A_p+B_p$, then $S_{gh}$ and $S_{hg}$ share a weak sign.
\item[(iii)] \emph{Composition.} If $\sigma S_{gh}\ge0$, $\sigma S_{hg}\ge0$, and $\sigma C_e\ge-|S_e|-\omega$ for both cells $e$ of the pair, then Assumption~\ref{S-as:groups} holds on the pair with slack $\omega$.
\end{enumerate}
\end{lemS}

\textit{Proof.} (i) Terms with $\pi^+_p=0$ drop out of $S_{gh}=\sum_p\pi^+_ps^+_p$, and the others are nonnegative multiples of terms with $\sigma s^+_p\ge0$, so $\sigma S_{gh}\ge0$. The same holds for $S_{hg}$. (ii) Let $c=\sum_p(A_p+B_p)$. If $c=0$, both means are zero. Otherwise let $\nu_p=(A_p+B_p)/c$, and write $E_\nu$ and $\Cov_\nu$ for the mean and covariance over $p$ under these weights. Then $S_{gh}=\sum_p\varepsilon_pA_p=c\,E_\nu[\varepsilon r]$ and $S_{hg}=\sum_p\varepsilon_pB_p=c\,E_\nu[\varepsilon(1-r)]$. With $\Cov_\nu(\varepsilon,r)=0$, these are $c\,E_\nu[r]\,E_\nu[\varepsilon]$ and $c\,(1-E_\nu[r])\,E_\nu[\varepsilon]$, which are nonnegative multiples of $E_\nu[\varepsilon]$. (iii) Because $\sigma S_e\ge0$, $\sigma(S_e+C_e)=|S_e|+\sigma C_e\ge-\omega$. $\square$

The sign in part (i) can differ across group pairs, and it applies also to cells with movers in one direction only, on which Assumption~\ref{as:sign} of the paper places no restriction. In part (ii), a pair of firms with movers in one direction only enters with $r_p$ equal to zero or one. Neither condition can be checked from the grouped means. With a shared sign on selection alone and no restriction on composition, the grouped means place no bound on a gap between groups, because composition is a free term in each cell.

\subsubsection*{Variation within groups}

Consider the firm component of the gender pay gap, which is the gap in mean firm effects between the employers of women and of men. Women may work in lower-paying quartiles, and within a quartile, women may work at the lower-paying firms. In Section~\ref{sec:grouped} of the paper, every contrast $\theta=a'\psi$ with $a'\one=0$ splits in the same way into a between part $\sum_gA_g\Psi_g$ and a within part $R(\psi)$, and the variance $V$ of firm effects splits into $V_B(\Psi)$ and $W(\psi)$. We keep the notation of that section and write $\bar u_g$ and $\sd_g(u)$ for the mean and standard deviation within group $g$ of a vector $u$ indexed by firms, under the weights $q_j/p_g$. In a panel, we state the restrictions \eqref{eq:tau} of the paper relative to the conditional mean $\psi+\gamma^{\mathrm P}$ of panel AKM, with $\gamma^{\mathrm P}$ from Proposition~\ref{S-prop:Spanel}(a), in place of AKM's estimand $\psi^{\mathrm{AKM}}$.

The data are the grouped cell means and AKM's within parts $R(\psi^{\mathrm{AKM}})$ and $W(\psi^{\mathrm{AKM}})$, and selection and composition are free terms in each cell, restricted only by Assumption~\ref{S-as:groups}. Let $I^\omega_{gh}$ be the interval between $M_{gh}$ and $-M_{hg}$, widened by $\omega$ at each end, and let
\[
\mathcal G=\big\{\tilde\Psi:\ \tilde\Psi_h-\tilde\Psi_g\in I^\omega_{gh}\ \text{for every }\{g,h\}\in P_G\big\}.
\]
A vector $\tilde\psi$ of firm effects is consistent with the grouped cells when its group means lie in $\mathcal G$. The identified set for $\theta$ is the set of values $a'\tilde\psi$ over such vectors that also meet any bound placed on the within-group pattern.

\begin{propS}[Between and within groups]\label{S-prop:groups}
Suppose Assumption~\ref{S-as:groups} holds, with selection and composition free terms in each group cell, and the pairs in $P_G$ connect all groups. Let $\theta=a'\psi$ with $a'\one=0$. (i) The split above is exact, and the AKM bias $a'\psi^{\mathrm{AKM}}-\theta$ splits the same way. (ii) With no bound on the within-group pattern, the identified set for $\theta$ is bounded if and only if $x$ is constant within every group. (iii) Suppose $|R(\psi)-R(\psi^{\mathrm{AKM}})|\le\delta s_x$. Then the identified set for $\theta$ is the between-group interval $\{\sum_gA_g\tilde\Psi_g:\ \tilde\Psi\in\mathcal G\}$, shifted by the within part $R(\psi^{\mathrm{AKM}})$ at AKM's estimand and widened at each end by $\delta s_x$. (iv) Suppose $|W(\psi)^{1/2}-W(\psi^{\mathrm{AKM}})^{1/2}|\le\delta$ and $W(\psi^{\mathrm{AKM}})>0$. Then the identified set for the variance $V$ of firm effects is the set of values $V_B(\tilde\Psi)+w$ with $\tilde\Psi\in\mathcal G$ and $w$ between $\max\{W(\psi^{\mathrm{AKM}})^{1/2}-\delta,0\}^2$ and $(W(\psi^{\mathrm{AKM}})^{1/2}+\delta)^2$, where $V_B(\tilde\Psi)=\sum_gp_g(\tilde\Psi_g-\sum_hp_h\tilde\Psi_h)^2$.
\end{propS}

Grouping firms by the parameter's own weights $x$, for example by their share of women for the gender gap, can lower the within-group spread of $x$ and with it the widening $\delta s_x$ at a given $\delta$. By part (iv), $V$ has both a floor and a ceiling at a stated $\delta$. Without $\delta$, $V$ still has the floor of Corollary~\ref{cor:floor} of the paper, but it has no ceiling when some group has two or more firms, because the grouped cells do not restrict the spread of true effects inside a group.

\textit{Proof of Proposition~\ref{S-prop:groups}.} We first show that $\mathcal G$ is the set of group means consistent with the grouped cells. Fix a pair $\{g,h\}\in P_G$ and group means $\tilde\Psi$, and let $\Delta=\tilde\Psi_h-\tilde\Psi_g$. By \eqref{eq:Mgh} of the paper, the two cells require $S_{gh}+C_{gh}=M_{gh}-\Delta$ and $S_{hg}+C_{hg}=M_{hg}+\Delta$. With $\sigma=1$, Assumption~\ref{S-as:groups} holds on the pair if and only if $M_{gh}-\Delta\ge-\omega$ and $M_{hg}+\Delta\ge-\omega$, that is, $\Delta\in[-M_{hg}-\omega,\,M_{gh}+\omega]$. With $\sigma=-1$, it holds if and only if $\Delta\in[M_{gh}-\omega,\,-M_{hg}+\omega]$. When $M_{gh}+M_{hg}\ge0$, the second interval, if nonempty, lies inside the first, and otherwise the first lies inside the second, so some sign works if and only if
\begin{equation}\label{S-eq:pairslack}
\Delta\in\big[\min\{M_{gh},-M_{hg}\}-\omega,\ \max\{M_{gh},-M_{hg}\}+\omega\big].
\end{equation}
Different pairs involve different cells, and selection and composition are free terms in each cell, so the group means consistent with the cell means and Assumption~\ref{S-as:groups} form $\mathcal G$, which therefore contains the true group means.

(i) For $j\in g$, write $\psi_j=\Psi_g+(\psi_j-\Psi_g)$. Summing $a_j\psi_j$ within group $g$ gives $A_g\Psi_g$ plus $\sum_{j\in g}q_jx_j(\psi_j-\Psi_g)=p_g\Cov_g(x,\psi)$ because the deviations have weighted mean zero within the group. The same split holds for $\psi^{\mathrm{AKM}}$, and subtracting gives the split of the AKM bias.

(ii) With selection and composition free in each cell, the cells restrict only group means, so adding to $\psi$ any vector with weighted mean zero within each group leaves every restriction unchanged. If $\sd_g(x)>0$ in some group, adding $c(x_j-\bar x_g)$ there changes $\theta$ by $c\,p_g\Var_g(x)$, which is unbounded in $c$. If $x$ is constant within every group, the within part is zero for every $\psi$, and $\theta$ equals the between part, whose range over $\mathcal G$ is finite because the pairs in $P_G$ connect all groups and every $I^\omega_{gh}$ is bounded.

(iii) By the first paragraph, the identified set for $\theta$ is the set of values $a'\tilde\psi$ over vectors $\tilde\psi$ whose group means lie in $\mathcal G$ and for which $|R(\tilde\psi)-R(\psi^{\mathrm{AKM}})|\le\delta s_x$. By part (i), $a'\tilde\psi=\sum_gA_g\tilde\Psi_g+R(\tilde\psi)$, and $R(\tilde\psi)$ depends only on the within-group deviations of $\tilde\psi$, which the group means do not restrict. Hence $a'\tilde\psi$ lies in the between-group interval plus $[R(\psi^{\mathrm{AKM}})-\delta s_x,\,R(\psi^{\mathrm{AKM}})+\delta s_x]$. The ends are attained. For the upper end, take group means $\Psi^+$ that maximize the between part over $\mathcal G$ and set $\tilde\psi_j=\Psi^+_g+(\psi^{\mathrm{AKM}}_j-\bar\psi^{\mathrm{AKM}}_g)+\delta(x_j-\bar x_g)/s_x$ for $j$ in group $g$, dropping the last term when $s_x=0$. Then $R(\tilde\psi)=R(\psi^{\mathrm{AKM}})+\delta s_x$. The lower end is attained in the same way. The set of such vectors $\tilde\psi$ is convex, so every value between the two ends is attained as well.

(iv) By the law of total variance, $V=V_B(\tilde\Psi)+W(\tilde\psi)$ for a vector $\tilde\psi$ with group means $\tilde\Psi$, and the restriction confines $W(\tilde\psi)^{1/2}$ to $[\max\{W(\psi^{\mathrm{AKM}})^{1/2}-\delta,0\},\,W(\psi^{\mathrm{AKM}})^{1/2}+\delta]$. Every such pair of values is attained. Take $\tilde\Psi\in\mathcal G$ and $c\ge0$ with $c\,W(\psi^{\mathrm{AKM}})^{1/2}$ in that interval, and set $\tilde\psi_j=\tilde\Psi_g+c(\psi^{\mathrm{AKM}}_j-\bar\psi^{\mathrm{AKM}}_g)$ for $j$ in group $g$. Then $\tilde\psi$ has group means $\tilde\Psi$ and $W(\tilde\psi)=c^2W(\psi^{\mathrm{AKM}})$. $\square$

\begin{lemS}[A bound for each group]\label{S-lem:Stau}
If the within-group standard deviation of $\psi^{\mathrm{AKM}}-\psi$ is at most $\delta$ in every group, then $|R(\psi)-R(\psi^{\mathrm{AKM}})|\le\delta\sum_gp_g\,\sd_g(x)\le\delta s_x$ and $|W(\psi)^{1/2}-W(\psi^{\mathrm{AKM}})^{1/2}|\le\delta$.
\end{lemS}

\textit{Proof.} By the Cauchy--Schwarz inequality, $|\Cov_g(x,\psi^{\mathrm{AKM}}-\psi)|\le\delta\,\sd_g(x)$ in each group, and summing with the weights $p_g$ gives the first inequality. By Jensen's inequality, $\sum_gp_g\sd_g(x)\le s_x$. The map $\psi\mapsto W(\psi)^{1/2}$ is the norm of the within-group deviations of $\psi$ under the weights $q_j$, so the triangle inequality gives $|W(\psi)^{1/2}-W(\psi^{\mathrm{AKM}})^{1/2}|\le W(\psi-\psi^{\mathrm{AKM}})^{1/2}\le\delta$. $\square$

Movers' mean wage changes alone place no bound on $\delta$. For any normalized vector $v$, replacing $\psi$ by $\psi-v$, $s$ by $s+Bv$, and selection $\mu$ in the panel by $\mu+Dv$ leaves every mover mean $m=B\psi+s$ unchanged. By Lemma~\ref{prop:split} of the paper and Proposition~\ref{S-prop:Spanel}(b), this replacement changes the bias of AKM and of panel AKM by $v$.

\subsection{Sensitivity analysis}\label{S-app:sensitivity}

At slack $\omega$, Assumption~\ref{S-as:groups} allows each grouped term $S_{gh}+C_{gh}$ to have the wrong sign by up to $\omega$. With single firms as groups, composition is zero and the slack bounds wrong-signed selection alone. By \eqref{S-eq:pairslack} with $m$ in place of $M$, each interval $I_p$ of Proposition~\ref{prop:E} of the paper then moves out by $\omega$ at each end. In concurrent work, \citet[Section~8]{S-hlmsw2026} relax their conditions of common trends, additivity, and exogeneity with tolerances instead of a sign.

\begin{defS}[Breakdown value]\label{S-def:breakdown}
Let $\Theta(\omega)$, $\omega\ge0$, be identified sets for $\theta$ with $\Theta(\omega)\subseteq\Theta(\omega')$ for $\omega\le\omega'$. The \emph{breakdown value} of a value $\bar\theta$ is $\omega(\bar\theta)=\inf\{\omega\ge0:\ \bar\theta\in\Theta(\omega)\}$, with $\omega(\bar\theta)=+\infty$ when no $\Theta(\omega)$ contains $\bar\theta$.
\end{defS}

Suppose that the identified sets are intervals and that the conclusion $\theta>\bar\theta$ holds at some slack at which the identified set is nonempty. Then the conclusion holds at every slack below $\omega(\bar\theta)$ at which the identified set is nonempty, and it fails at every slack above $\omega(\bar\theta)$. The same holds for the conclusion $\theta<\bar\theta$.

For a parameter whose weights vary within groups, the identified set at slack $\omega$ also depends on the bound $\delta$ of \eqref{eq:tau} of the paper, which we hold fixed. Write $\mathcal G(\omega)$ for the set $\mathcal G$ of Appendix~\ref{S-app:groups} at slack $\omega$.

\begin{corS}[Breakdown in the slack]\label{S-cor:scale}
Suppose the pairs in $P_G$ connect all groups, and fix the grouping, the weights $a$ of $\theta=a'\psi$ with $a'\one=0$, AKM's estimand $\psi^{\mathrm{AKM}}$, and $\delta\ge0$. For $\omega\ge0$, let $I(\omega)$ be the identified set for $\theta$ under Assumption~\ref{S-as:groups} at slack $\omega$ and under the restriction of Proposition~\ref{S-prop:groups}(iii) at $\delta$, with $I(\omega)=\emptyset$ when $\mathcal G(\omega)=\emptyset$.
\begin{enumerate}
\item[(i)] $I(\omega)\subseteq I(\omega')$ for $\omega\le\omega'$.
\item[(ii)] Let $\omega_{\rm sign}=\inf\{\omega:0\in I(\omega)\}$ and $\omega_{\rm AKM}=\inf\{\omega:\theta^{\mathrm{AKM}}\in I(\omega)\}$ be the breakdown values of $0$ and of AKM's estimand $\theta^{\mathrm{AKM}}=a'\psi^{\mathrm{AKM}}$ in the sense of Definition~\ref{S-def:breakdown}. The value $\omega_{\rm AKM}$ is finite, and $\omega_{\rm sign}$ is finite when some $A_g$ is not zero. At every $\omega$ with $\mathcal G(\omega)\neq\varnothing$, the sign of $\theta$ is identified if $\omega<\omega_{\rm sign}$, and $\theta^{\mathrm{AKM}}\notin I(\omega)$ if $\omega<\omega_{\rm AKM}$.
\end{enumerate}
\end{corS}

\textit{Proof of Corollary~\ref{S-cor:scale}.} (i) By \eqref{S-eq:pairslack}, under Assumption~\ref{S-as:groups} at slack $\omega$ the group means consistent with the grouped cells form $\mathcal G(\omega)$. When $\mathcal G(\omega)$ is nonempty, the proof of Proposition~\ref{S-prop:groups}(iii) applies with $\mathcal G(\omega)$ in place of $\mathcal G$. Hence $I(\omega)$ is the between-group interval over $\mathcal G(\omega)$, shifted by $R(\psi^{\mathrm{AKM}})$ and widened at each end by $\delta s_x$. Moving the ends of every interval out keeps every vector that met the restrictions, so $\mathcal G(\omega)\subseteq\mathcal G(\omega')$ for $\omega\le\omega'$. The infimum of the between part over $\mathcal G(\omega)$ is therefore nonincreasing in $\omega$ and the supremum nondecreasing. The shift and the widening do not depend on $\omega$, so $I(\omega)\subseteq I(\omega')$ for $\omega\le\omega'$.

(ii) The group means of $\psi^{\mathrm{AKM}}$ lie in $\mathcal G(\omega)$ once $\omega$ is large enough, and $\psi^{\mathrm{AKM}}$ meets the restriction at $\delta$, so $\theta^{\mathrm{AKM}}$ enters $I(\omega)$ at a finite $\omega$. Once $\omega$ is large enough, $\mathcal G(\omega)$ contains any given vector of group means. When some $A_g$ is not zero, some vector $\tilde\Psi$ has $\sum_gA_g\tilde\Psi_g=-R(\psi^{\mathrm{AKM}})$, so $0$ enters $I(\omega)$ at a finite $\omega$. Take $\omega$ with $\mathcal G(\omega)$ nonempty. If $\omega<\omega_{\rm sign}$, then $0\notin I(\omega)$ because otherwise $\omega\ge\omega_{\rm sign}$. By part (i) and its proof, $I(\omega)$ is an interval and the identified set for $\theta$, and every point of an interval that excludes $0$ has the same sign, so the sign of $\theta$ is identified. The same argument with $\theta^{\mathrm{AKM}}$ in place of $0$ gives $\theta^{\mathrm{AKM}}\notin I(\omega)$ for $\omega<\omega_{\rm AKM}$. $\square$

\subsubsection*{A benchmark for the slack}\label{S-app:composition}

By Lemma~\ref{S-lem:Sagg}(iii), a bound on composition is a benchmark for $\omega$ when selection keeps a shared sign after averaging. The benchmark replaces the population shares $\pi_{jk}$ with the shares of movers in the data.

\textit{A benchmark from AKM's estimates.} The benchmark takes AKM's estimates as the true firm effects. Let $\hat C_{gh}$ be the composition of cell $g\to h$ computed with $\hat\psi$ in place of $\psi$. If selection were zero, the smallest slack at which Assumption~\ref{S-as:groups} holds on the pair $\{g,h\}$ would be $\min_{\sigma\in\{-1,1\}}\max\{0,-\sigma\hat C_{gh},-\sigma\hat C_{hg}\}$. The benchmark is the largest of these values over the pairs in $P_G$. Substituting AKM's estimates for the true firm effects is the empirical assumption.

\subsection{Inference}\label{S-app:inference}

Let $P_G$ be the set of pairs of groups, $\mathcal E_G$ the set of their $2|P_G|$ directed cells, and $B_G$ the incidence matrix of these cells, with $(B_G\tilde\Psi)_e=\tilde\Psi_h-\tilde\Psi_g$ for $e=(g,h)$. Let $M$ be the vector of grouped means on $\mathcal E_G$, $\hat M$ its estimate, and $\Sigma$ the covariance matrix of $\hat M$. For a sign vector $\sigma=(\sigma_p)_{p\in P_G}$, write $\sigma_e=\sigma_p$ for both cells $e$ of pair $p$. For a contrast $\theta=b'\Psi$ of the group means with $b'\one=0$, the test for $\sigma$ at a value $\theta_0$ is a test of the hypothesis that some group means $\tilde\Psi$ satisfy
\begin{equation}\label{S-eq:Scs}
b'\tilde\Psi=\theta_0\qquad\text{and}\qquad\sigma_e\big(M_e-(B_G\tilde\Psi)_e\big)\ge-\omega\ \text{ for every }e\in\mathcal E_G.
\end{equation}
By the proof of Proposition~\ref{S-prop:groups}, the inequalities in \eqref{S-eq:Scs} are the restrictions that Assumption~\ref{S-as:groups} at slack $\omega$ with sign vector $\sigma$ places on the group means. The statistic $T_\sigma(\theta_0)$ of Section~\ref{sec:grouped} of the paper is the smallest value of $(\hat M-\mu)'\Sigma^{-1}(\hat M-\mu)$ over vectors $\mu$ that satisfy \eqref{S-eq:Scs} in place of $M$. When $\Sigma$ is estimated, its estimate $\hat\Sigma$ replaces $\Sigma$ in the statistic.

A single firm is a group with no composition. The results below at $\omega=0$ therefore also apply to the cells of pairs of firms in Section~\ref{sec:cs} of the paper, with the edges of the pairs in $P$ in place of $\mathcal E_G$, and with $P$, $B$, $m$, $\hat m$, $\psi$, and $a$ in place of $P_G$, $B_G$, $M$, $\hat M$, $\Psi$, and $b$. The inequalities in \eqref{S-eq:Scs} are then those that Assumption~\ref{as:sign} of the paper places on the firm effects with the signs $\sigma$.

\begin{asmS}[Grouped means]\label{S-as:Scs}
The groups, the pairs in $P_G$, the contrast $b$, and the slack $\omega$ are fixed, and $0<\alpha<1/2$. Conditional on the number of movers in each cell of $\mathcal E_G$, one of the following holds.
\begin{enumerate}
\item[(a)] \emph{Normal means.} $\hat M\sim N(M,\Sigma)$, and $\Sigma$ is known and nonsingular.
\item[(b)] \emph{Asymptotically normal means.} As the number of movers in every cell of $\mathcal E_G$ grows, $D^{-1/2}(\hat M-M)$ converges in distribution to $N(0,\Omega)$ and $D^{-1/2}\hat\Sigma D^{-1/2}$ converges in probability to $\Omega$. Here $D$ is the diagonal matrix of the variances of the entries of $\hat M$, $\hat\Sigma$ is the estimate of $\Sigma$, and the correlation matrix $\Omega$ is nonsingular.
\end{enumerate}
\end{asmS}

Part (b) is the condition under which \citet{S-coxshi2023} show that their test is asymptotically valid for hypotheses that are linear in a nuisance parameter, and they give sufficient conditions for it under independent sampling. Under Assumption~\ref{as:sampling} of the paper, given the number of movers in each cell of $\mathcal E_G$, the wage changes in cell $(g,h)$ are independent draws from the distribution of $\Delta y_i$ given $J_{i0}\in g$, $J_{i1}\in h$, and the move type, and the grouped means are independent. Hence $\Omega$ is the identity matrix, and the first convergence in part (b) follows from the Lindeberg--Feller central limit theorem when the fourth moments of the wage changes are bounded and their variances are bounded away from zero. For moves of type $\tau$, the variance of these draws is
\[
\Var(\Delta y_i\mid J_{i0}\in g,\,J_{i1}\in h,\,\tau_i=\tau)=\sum_{j\in g,\,k\in h}\pi_{jk}\Big(\Var\big(\Delta y_i\mid e_i=(j,k,\tau)\big)+(m_{jk}-M_{gh})^2\Big).
\]
The variance of $\hat M_{gh}$ is this variance divided by the number of movers in cell $(g,h)$, so it includes the variation of the cell means $m_{jk}$ within the grouped cell. Under the same conditions, the sample variance of these movers' wage changes, computed from deviations from $\hat M_{gh}$ and divided by the same number, satisfies the second convergence. With single firms as groups, the same argument gives part (b), with $\Omega$ the identity matrix, as the number of movers in every cell grows with the network fixed. When movers share shocks, such as a shock at their origin firm, the grouped means can be correlated. The estimate of $\Sigma$ in part (b) must then allow for this correlation, for example by clustering with many independent clusters in every cell. Part (b) holds the number of cells fixed and requires every cell mean to average many movers. Cells of pairs of firms meet neither requirement in most data, because their number grows with the sample and most of them have few movers, so the application uses grouped means.

\textit{Degrees of freedom.} When $b=0$ and $\theta_0\neq0$, no $\tilde\Psi$ satisfies $b'\tilde\Psi=\theta_0$. We then set $T_\sigma(\theta_0)=\infty$, so the test rejects for every $\sigma$. Otherwise, the cell means $\hat\mu$ that attain $T_\sigma(\theta_0)$ are unique, but several vectors $\tilde\Psi$ of group means may attain it with $\hat\mu$. Let $K$ be the set of cells whose inequality binds, $\sigma_e(\hat\mu_e-(B_G\tilde\Psi)_e)=-\omega$, at every such vector $\tilde\Psi$. Let $B_K$ hold the rows of $B_G$ in $K$, and let the columns of $N_b$ span the null space of $b'$. The degrees of freedom are
\[
\hat r_\sigma=|K|-\mathrm{rank}(B_KN_b).
\]
With this $K$, $\hat r_\sigma$ is the number of linearly independent restrictions that the binding inequalities place on $\mu$, which is the degrees of freedom of \citet{S-coxshi2023} for hypotheses that are linear in a nuisance parameter (here the group means) with known coefficients. The inequalities that bind at a single minimizing $\tilde\Psi$ include $K$. By \citet[Theorem~1]{S-coxshishimizu2025}, the same formula with these inequalities gives weakly more degrees of freedom, and the same number outside a set of measure zero, so the test remains valid with them. In the specification test, which drops the restriction $b'\tilde\Psi=\theta_0$, the degrees of freedom are $|K|-\mathrm{rank}(B_K)$. When the whole vector of group means is fixed, they are $|K|$. The test for $\sigma$ rejects when $T_\sigma(\theta_0)$ exceeds the $1-\alpha$ quantile of the $\chi^2$ distribution with $\hat r_\sigma$ degrees of freedom, and it does not reject when $\hat r_\sigma=0$.

\begin{propS}[Identified set and specification test]\label{S-prop:Scs}
Suppose Assumption~\ref{S-as:Scs}(a) holds.
\begin{enumerate}
\item[(i)] The confidence set $\hat\Theta$ of Section~\ref{sec:inference} of the paper contains each value in the identified set for $\theta$ under Assumption~\ref{S-as:groups} at slack $\omega$ with probability at least $1-\alpha$.
\item[(ii)] The specification test, which rejects when the test without the restriction $b'\tilde\Psi=\theta_0$ rejects for every $\sigma$, has size at most $\alpha$ under Assumption~\ref{S-as:groups} at slack $\omega$. Its $p$-value is the largest of the $p$-values for the separate sign vectors.
\end{enumerate}
\end{propS}

\textit{Proof.} (i) For a value $\theta_0$ in the identified set, some $\tilde\Psi$ with $b'\tilde\Psi=\theta_0$ and some $\sigma$ satisfy \eqref{S-eq:Scs}, and the argument of the proof of Proposition~\ref{prop:cs}(i) in Appendix~\ref{app:proofs} of the paper applies to that $\sigma$. (ii) The hypothesis without the restriction is true for the true $\sigma$, and the specification test rejects only if the test for that $\sigma$ rejects. It rejects at level $\alpha$ exactly when every sign vector's $p$-value is below $\alpha$. $\square$

Under Assumption~\ref{S-as:Scs}(b), Propositions~\ref{prop:csfirm} and~\ref{prop:cs} of the paper and Proposition~\ref{S-prop:Scs} hold asymptotically. The limit superior of each rejection probability is at most $\alpha$, and the limit inferior of each coverage probability is at least $1-\alpha$, by the same argument with the asymptotic validity of the conditional $\chi^2$ test \citep{S-coxshi2023} in place of its exact validity. If part (b) holds along every sequence of distributions in a class, these limits hold uniformly over the class.

The coverage of the confidence sets $\hat\Theta$ of Section~\ref{sec:inference} of the paper and of Proposition~\ref{S-prop:Scs}(i) holds for one parameter and one slack at a time.

\textit{Computation.} For a fixed $\sigma$, write $\mu_e=(B_G\tilde\Psi)_e+\sigma_e(u_e-\omega)$ for every $e\in\mathcal E_G$, so that the inequalities in \eqref{S-eq:Scs} hold with $\mu$ in place of $M$ exactly when $u\ge0$. After whitening by a square root of $\Sigma^{-1}$, $T_\sigma(\theta_0)$ is a least-squares problem in $(\tilde\Psi,u)$ with $u\ge0$ and the linear restriction $b'\tilde\Psi=\theta_0$. The test accepts only if every fitted cell mean lies within $(c\Sigma_{ee})^{1/2}$ of its estimate, where $c$ is the largest critical value. When the pairs connect the groups, this bounds the normalized group means and the values $\theta_0$ that the test can accept. On an interval of values $\theta_0$ over which the same inequalities bind, $T_\sigma(\theta_0)$ is a quadratic function of $\theta_0$. We split the bounded range of $\theta_0$ into such intervals and solve for the accepted values on each, so we find every piece of the confidence set. Because the confidence set need not be an interval, we report the smallest interval that contains its pieces. For the projections of the set $\hat{\mathcal A}$ of Section~\ref{sec:inference} of the paper, fix $\tilde\Psi$ and a set $K$ of cells. The statistic with the inequalities in $K$ binding is a quadratic function of $\tilde\Psi$. For each sign vector, the conditions under which $K$ is the set of binding inequalities at the minimum are linear inequalities in $\tilde\Psi$. We start from a box that contains every normalized vector of group means that the test can accept. A box is split only while, for some $K$, these conditions and a lower bound on the statistic allow the test to accept a point in the box, and bounds on the function over the box can still move its range by more than a set tolerance. We report the outer ends of this search, so the reported set contains the exact range.

\textit{Set estimate.} The set estimate of Section~\ref{sec:inference} equals the bounds implied by the grouped means closest to $\hat M$, in the metric of $\Sigma^{-1}$, among those that satisfy the inequalities in \eqref{S-eq:Scs} for some sign vector. When several means are equally close, it is the union of their bounds. It is never empty, but it can be a single value when $\hat M$ violates \eqref{S-eq:Scs} for every sign vector.

\begin{remS}[Within-group part]\label{S-rem:Stau}
For a parameter bounded at a stated $\delta$ as in Proposition~\ref{S-prop:groups}(iii), the interval is shifted by the within part $R(\psi^{\mathrm{AKM}})$ at AKM's estimand, which is also estimated. Suppose that an interval $J_R$ covers $R(\psi^{\mathrm{AKM}})$ with probability at least $1-\alpha'$. Add $J_R$ to the $1-\alpha$ confidence set $\hat\Theta$ for the between part, and widen the result by $\delta s_x$ at each end. By the union bound, the resulting set covers $\theta$ with probability at least $1-\alpha-\alpha'$. At a given $\omega$, this coverage holds simultaneously for every $\delta$ at which \eqref{eq:tau} of the paper holds, because the event that $\hat\Theta$ covers the between part and $J_R$ covers $R(\psi^{\mathrm{AKM}})$ does not depend on $\delta$. For the variance in Proposition~\ref{S-prop:groups}(iv), suppose that an interval $J_W$ covers $W(\psi^{\mathrm{AKM}})^{1/2}$ with probability at least $1-\alpha'$. By the same argument, the set of values $V_B(\tilde\Psi)+w$ with $\tilde\Psi$ in the set $\hat{\mathcal A}$ of Section~\ref{sec:inference} of the paper, $w\ge0$, and $w^{1/2}$ within $\delta$ of $J_W$ covers $V$ with probability at least $1-\alpha-\alpha'$. In Section~\ref{sec:bhs} of the paper we hold the KSS estimates of the within parts fixed. The resulting sets cover sampling error in the grouped means only, and they have the stated coverage when these estimates equal the within parts at panel AKM's conditional mean $\psi+\gamma^{\mathrm P}$.
\end{remS}

\section{Applications}\label{S-app:applications}

\subsection{Published quartile-quartile tables}\label{S-app:published}

\subsubsection*{Sources}

Table~\ref{S-tab:s8-sources} lists the source, dataset, and grouping of each table in Section~\ref{sec:published} along with the sample and extreme-quartile mover counts. All six papers tabulate raw wage changes across four annual observations, two at each job (labeled $-2$ to $+1$ in \citealp{S-lmw2020} and \citealp{S-casarico2024}).

\begin{table}[htbp]\centering
\caption{Sources and mover counts for published mover tables}\label{S-tab:s8-sources}
\small
\begin{threeparttable}
\begin{tabular}{llllccc}
\toprule
 & & & & & \multicolumn{2}{c}{Movers}\\\cmidrule(lr){6-7}
 & (1) & (2) & (3) & (4) & (5) & (6)\\
Paper & Original table & Setting & Grouping & Sample & $1\to 4$ & $4\to 1$\\
\midrule
CHK 2002--09 & A.3, interval 4 & Germany & Coworker pay & Men & 49,167 & 32,664\\
CHK 1985--91 & A.3, interval 1 & Germany & Coworker pay & Men & 82,193 & 30,110\\
Bruns 2001--08 & J.6 & Germany & Coworker pay & Men & 4,219 & 4,202\\
Bruns 1995--2001 & J.5 & Germany & Coworker pay & Men & 5,371 & 3,429\\
Card--Cardoso--Kline & B2 & Portugal & Coworker pay & Men & 2,682 & 1,634\\
Macis--Schivardi & A1 & Italy & AKM effects & Pooled & 2,479 & 1,419\\
Casarico--Lattanzio & D.4 & Italy & Coworker pay & Men & 29,548 & 14,435\\
Lachowska--Mas--Woodbury & B3C & Washington & AKM effects & Pooled & 22,593 & 8,619\\
\bottomrule
\end{tabular}
\tabnote{This table reports the original table, dataset, grouping, sample and extreme-quartile mover counts for each published mover table. Original tables are Online Appendix or Appendix tables in \citet{S-chk2013}, \citet{S-bruns2019}, \citet{S-cck2016}, \citet{S-macis2016}, \citet{S-casarico2024} and \citet{S-lmw2020}. All eight tables divide firms into quartiles. The data are the Integrated Employment Biographies of the German IAB for CHK and its LIAB Mover Model for Bruns, Quadros de Pessoal for Card--Cardoso--Kline, and Italian social security records (INPS) matched to the Bank of Italy's INVIND survey for Macis--Schivardi. The data for Casarico--Lattanzio are INPS records, and those for Lachowska--Mas--Woodbury are Washington State unemployment insurance records (non-displaced movers in 2002--14, published counts). For five papers we use the printed raw-change column; for \citet{S-bruns2019} we difference the printed endpoint means (two years before to two years after), matching its raw column within 0.1 log point in both men's panels.}
\end{threeparttable}
\end{table}

\subsubsection*{Gap and bias bounds}

Table~\ref{S-tab:published} reports bounds assuming shared-sign selection from the extreme-quartile pairs, organized around the two-firm bias equation \eqref{eq:bias2}. With composition set to zero, the raw loss of movers down and the raw gain of movers up bound the top--bottom quartile gap (columns 1 and 2). To see how much bias comes from unequal upward and downward mover flows rather than flipping selection, columns 3 to 5 report the two parts of the bias of the two-group mover estimate. The first is the ``common'' part of selection times the flow asymmetry, and it can be computed from the tables. The second is the ``flipping'' part, which is not identified, and under the shared sign its absolute value is at most half the absolute symmetry gap.

\begin{table}[htbp]\centering
\caption{Shared-sign bounds from published mover tables}\label{S-tab:published}
\small
\begin{threeparttable}
\begin{tabular}{l*{5}{c}}
\toprule
 & \multicolumn{2}{c}{\shortstack{Bounds\\on gap}} & & \multicolumn{2}{c}{\shortstack{Bias of the two-group\\mover estimate}}\\\cmidrule(lr){2-3}\cmidrule(lr){5-6}
 & (1) & (2) & (3) & (4) & (5)\\
 & \shortstack{Loss of\\movers\\down} & \shortstack{Gain of\\movers\\up} & \shortstack{Flow\\asymmetry} & \shortstack{Identified\\part} & \shortstack{Bound on\\flipping\\part}\\
\midrule
CHK 2002--09 & 35 & 47 & 0.20 & 1.2 & 6.0\\
CHK 1985--91 & 9 & 34 & 0.46 & 5.8 & 12.5\\
Bruns 2001--08 & 22.9 & 32.9 & 0.00 & 0.0 & 5.0\\
Bruns 1995--2001 & 9.8 & 30.8 & 0.22 & 2.3 & 10.5\\
Card--Cardoso--Kline & 36.2 & 47.3 & 0.24 & 1.3 & 5.6\\
Macis--Schivardi & 36 & 51 & 0.27 & 2.0 & 7.5\\
Casarico--Lattanzio & 31.7 & 44.3 & 0.34 & 2.2 & 6.3\\
Lachowska--Mas--Woodbury & 35 & 59 & 0.45 & 5.4 & 12.0\\
\bottomrule
\end{tabular}
\tabnote{This table reports shared-sign bounds from the raw mover tables of six published AKM papers. Columns 1--2 and 4--5 are in log points (100 times log changes). Columns 1 and 2 are the raw mean loss of movers down $-m_{21}$ and the raw mean gain of movers up $m_{12}$. Under the shared sign with no composition, columns 1 and 2 are the lower and upper bounds on the gap between the top and bottom groups. They are not confidence intervals. Flow asymmetry is $a=(f_{12}-f_{21})/(f_{12}+f_{21})$, with $f_{12}$ movers up and $f_{21}$ movers down. In the two-group mover estimate, the gain and the loss are weighted by their flows. Column 4 is the identified part of its bias, $a\bar s$, where $\bar s=g/2$ and $g=m_{12}+m_{21}$ is the symmetry gap. Column 5 is the bound on the absolute value of the flipping part, $|g|/2$. The estimate equals the midpoint of columns 1 and 2 plus column 4. The Card--Cardoso--Kline, Bruns and Casarico--Lattanzio rows are for men. Each entry is reported to the precision of its source.}
\end{threeparttable}
\end{table}

The wage gains of movers up (column 2) exceed the losses of movers down (column 1) in every table. Under the shared-sign assumption with no composition, the bounds on the gap between top and bottom firms are 10 to 15 log points wide in five tables and 21 to 25 log points wide in the other three. Published tables do not report the firm-level shares needed to compute the composition bound $\omega$ of Appendix~\ref{S-app:composition}; allowing composition up to $\omega$ in either direction widens each end of the interval in columns 1 and 2 by $\omega$, so any $\omega$ below the lower bound in column 1 still leaves the gap positive.

Flows are unequal in all but one table. We find moves to higher-paying firms are more common than moves down by 1.5 to 2.7 times, which implies a flow asymmetry of 0.20 to 0.46 (column 3). Because gains also exceed losses in every table, the identified part of the bias is positive but small, at most 6 log points (column 4). One exception is Bruns 2001--08, where the two flows are nearly equal, so the identified part of the bias is necessarily close to zero and nearly all of any bias lies in the flipping part.\footnote{In Bruns 2001--08 more moves start in the top quartile (80,954 against 65,361 in the bottom) while a smaller share go to the other extreme (5.2 against 6.5 percent).} Under the shared sign with no composition, the absolute flipping part is at most half the width of the bounds, 5.0 to 7.5 log points in the five narrower tables and 10.5 to 12.5 in the other three (column 5). Table~\ref{S-tab:published} reports the rows for men in Card--Cardoso--Kline, Casarico--Lattanzio, and Bruns. For women, the shared-sign bounds in log points are $[24.6, 37.0]$ in Card--Cardoso--Kline, $[21.0, 35.2]$ in Casarico--Lattanzio, and $[25.9, 28.3]$ and $[7.9, 29.8]$ in Bruns 2001--08 and 1995--2001.

\subsubsection*{Variance and covariance shares}

\begin{table}[htbp]\centering
\caption{Variance floors and covariance-share bounds from published mover tables}\label{S-tab:s9-floors}
\small
\begin{threeparttable}
\begin{tabular}{l*{4}{c}}
\toprule
 & \multicolumn{2}{c}{Variance share} & \multicolumn{2}{c}{Covariance share}\\\cmidrule(lr){2-3}\cmidrule(lr){4-5}
 & (1) & (2) & (3) & (4)\\
 & Floor & Reported & Lower bound & Benchmark\\
\midrule
CHK 2002--09$^\dagger$ & 6.1 & 21.2 & 17.2 & 29.5\\
CHK 1985--91 & 0.7 & 18.5 & 3.5 & 19.3\\
Bruns 2001--08$^\dagger$ & 3.8 & 22 & 13.4 & 25.4\\
Bruns 1995--2001 & 0.9 & 18 & 4.7 & 19.1\\
Card--Cardoso--Kline & 5.3 & 19.9 & 14.9 & 25.5\\
Macis--Schivardi$^\dagger$ & 14.0 & 14.6 & 21.6 & 13.4\\
Casarico--Lattanzio & 6.3 & 18.4 & 16.6 & 24.4\\
Lachowska--Mas--Woodbury & 3.7 & 12.8 & 9.8 & 20.8\\
\bottomrule
\end{tabular}
\tabnote{This table reports variance floors and covariance-share bounds from the eight published mover tables. All entries are in percent of the variance of log wages with composition set to zero and $p_g=1/4$. Columns 1 and 2 report the variance floor of Corollary~\ref{cor:floor} at the lower bound on the gap in Table~\ref{S-tab:published} and each paper's reported firm variance share. Column 3 reports the all-pairs lower bound on the between-group covariance share. Each quartile's mean wage is proxied by the average of count-weighted leaver wages (year $-1$) and joiner wages (first year at the destination). When these proxies equal population group means and the weighted sum of within-group covariances is nonnegative, column 3 bounds the full covariance share (with no upper bound). Column 4 reports the plug-in benchmark $(\mathrm{Var}(\psi)+\mathrm{Cov}(\alpha,\psi))/\mathrm{Var}(y)$ (using equation~(2) in \citealp{S-macis2016} to match its Table A1). In the three tables marked $\dagger$, the six pair intervals are not jointly feasible at zero slack, so column 3 uses the smallest slack $\omega^*$ at which one set of quartile effects satisfies all six pairs. Each entry is reported to the precision of its source.}
\end{threeparttable}
\end{table}

Firm shares of wage variance and covariance are often parameters of interest in AKM papers. Table~\ref{S-tab:s9-floors} reports how much we can bound from the presented $4\times 4$ table with composition set to zero and without the microdata leave-out within-quartile variance of Section~\ref{sec:bhs}. Columns 1 and 2 compare the single-pair variance floor of Corollary~\ref{cor:floor} at the lower bound in Table~\ref{S-tab:published} with each paper's reported firm variance share. Columns 3 and 4 compare an all-pairs lower bound on the covariance share (Table~\ref{tab:params}) with the plug-in benchmark $(\mathrm{Var}(\psi)+\mathrm{Cov}(\alpha,\psi))/\mathrm{Var}(y)$. Column 3 is built from printed cell wages to bound the between-quartile covariance share, and it also bounds the full share (with no upper bound) when group wage proxies equal population means and within-quartile covariance is nonnegative. We form the column 4 benchmark because these papers report $\mathrm{Var}(\psi)$ and $\mathrm{Cov}(\alpha,\psi)$ rather than $\mathrm{Cov}(y,\psi)$ directly, and it equals the covariance share when the remaining wage components do not covary with firm effects. Every row uses equal quartile shares $p_g=1/4$, which hold by construction in CHK and Lachowska--Mas--Woodbury (whose quartiles are defined on person-years) and are assumed in the other four papers.

With middle quartiles and within-quartile variance unrestricted, the variance floors in column 1 are relatively low. In the five recent tables other than Macis--Schivardi they are 4 to 6 percent of total wage variance, or 17 to 34 percent of the papers' reported 13 to 22 percent. In CHK 1985--91 and Bruns 1995--2001 the floors are below 1 percent because raw downward losses are 9 and 9.8 log points.

The covariance-share lower bounds in column 3 of Table~\ref{S-tab:s9-floors} recover a much larger fraction of the benchmark in column 4. This is because the covariance share is linear in $\psi$ and uses all six quartile pairs, whereas the variance floor squares the lower bound from one pair. Across the five recent tables other than Macis--Schivardi, the lower bound is 47 to 68 percent of the benchmark, compared with 17 to 34 percent for the variance floors in the same five tables. In the two earlier intervals, CHK 1985--91 and Bruns 1995--2001, the lower bounds are 3.5 and 4.7 percent of wage variance (18 and 25 percent of the benchmark). For CHK 2002--09, Bruns 2001--08, and Macis--Schivardi, we compute the lower bound at the smallest feasible slack, which is 1.7, 0.6, and 0.3 log points, respectively. With leaver or joiner wages alone as the proxy for each quartile's mean wage, the lower bounds change by less than one percentage point. Macis--Schivardi are the exception in both columns because they group firms rather than person-years into quartiles, so equal $p_g=1/4$ shares heavily overweight their small bottom quartile; weighting by their mover shares brings both bounds into line with the other recent tables.\footnote{In Macis--Schivardi fewer than 4 percent of moves start in quartile 1 (8,990) while over 40 percent start in quartile 4 (103,868). Equal shares raise the variance floor to 14.0 percent (against 14.6 reported) and the covariance lower bound to 21.6 percent (against a 13.4 benchmark). Weighting quartiles by origin-move shares lowers the variance floor to 3.9 percent and the covariance lower bound to 8.8 percent (66 percent of the benchmark, close to Casarico--Lattanzio's 68 percent in the other Italian INPS table).}

\subsection{Russian public procurement}\label{S-app:bhs}

Throughout this application, we follow BHS's sample, outcome, and event-study design closely. We depart from their analysis only to address a specific feature of the data or parameter. Appendices~\ref{S-app:bhs-data}--\ref{S-app:bhs-groups} document how procurement records map into the switches of Figure~\ref{fig:bhs} and compare alternative switch weights, week positions, off-switch price controls, and quartile groupings. Appendix~\ref{S-app:bhs-kss} details the KSS sample, the within-quartile moments, and the sensitivity to $\omega$ and $\delta$ behind the fixed-quartile rows of Table~\ref{tab:bhs}, and Appendix~\ref{S-app:bhs-other} compares the two-period mover estimator with full-panel AKM.

\subsubsection{Data and events}\label{S-app:bhs-data}

The BHS analysis sample contains 11.3 million purchases across 616 connected sets. Each observation is a single purchase by an organization through a bureaucrat. The outcome of interest is the log price residualized by additive good, month, and two-digit HS chapter-by-year-by-region-by-lot-size fixed effects and log quantity. Effects are normalized to mean zero within each connected set before the sets are pooled.

In Figure~\ref{fig:bhs}, organizations switch bureaucrats in Panel A and bureaucrats switch organizations in Panel B. Unlike employer--employee data with contiguous job spells, the procurement data have only individual purchase dates, and organizational units often buy through several partners at once.\footnote{In 81.6 percent of all 177,694 Panel B moves, the bureaucrat keeps buying for another organization through the switch.} Spells and switches are therefore constructed from the purchase dates. A spell is all of a mover's purchases with one partner from first to last. When a spell ends, we pair it with the first spell the mover starts on or after that date, and count the pair as a switch if that spell has a different partner.

Organizations do not buy every calendar week, so time is defined with respect to purchase-weeks. A purchase-week is a week with at least one purchase between the mover and that partner. We count purchase-weeks backward from the last purchase-week of the first spell ($0, -1, -2, \dots$) and forward from the first purchase-week of the second spell ($1, 2, \dots$). When the first spell ends and the second starts in the same calendar week, we keep each purchase in its own spell. BHS's Table D.1, which reports the cell means behind their event study, instead counts week positions without regard to spell, although their Figure 1 counts them within spells. When we rebuild Table D.1 that way, 4.3 percent of its rows get a position from the other spell, so pre-switch purchases appear in post-switch weeks or the reverse.

Table~\ref{S-tab:s12-flow} reports the switch counts for both event studies. With BHS's week positions and purchase weights, our reconstruction of the BHS Table D.1 matches the published $1\to4$ and $4\to1$ cell means in every week from $-1$ to 2 within 0.1 log points. Across all quartile pairs and weeks, the largest difference is 0.6 log points (on $1\to3$ in week 2). We compute our bounds from weeks $-1$ and 1, which we use because it is the comparison discussed by BHS.\footnote{Between weeks $-1$ and 1 on $4\to1$ switches, published BHS Table D.1 reports a fall of 20.0 log points (9.7 to $-10.3$) and our rebuild gives 19.8 log points (9.6 to $-10.2$, or $e^{-0.198}-1=-18.0$ percent as in BHS's text) on the unbalanced cells of BHS Table D.1; on the balanced switches plotted in BHS Figure 1, the contrast is $-19.1$ log points.}

\begin{table}[htbp]\centering
\caption{Switch counts in the two event studies}\label{S-tab:s12-flow}
\small
\begin{threeparttable}
\begin{tabular}{l*{2}{c}}
\toprule
 & (1) & (2)\\
 & \shortstack{Organizations switching\\bureaucrats} & \shortstack{Bureaucrats switching\\organizations}\\
\midrule
Switches & 68,128 & 177,694\\
Moving units & 16,968 & 4,006\\
Partners in switches & 6,323 & 18,196\\
\addlinespace
Balanced switches, half-year quartiles & & \\
\quad $1\to4$ & 1,693 & 7,657\\
\quad $4\to1$ & 1,395 & 7,630\\
Balanced switches, fixed quartiles & & \\
\quad $1\to4$ & 2,434 & 7,036\\
\quad $4\to1$ & 2,670 & 8,281\\
\bottomrule
\end{tabular}
\tabnote{This table reports the counts of switches, moving units and partners in the two event studies on BHS's analysis sample of 11,339,187 purchases across 616 connected sets. Balanced switches have purchases in weeks $-1$ and 1. Half-year and fixed quartiles are defined in Appendix~\ref{S-app:bhs-groups}.}
\end{threeparttable}
\end{table}

\subsubsection{Weights, week positions, and price controls}\label{S-app:bhs-weights}

In Figure~\ref{fig:bhs} we keep BHS's sample, outcome, and half-year quartiles, while we weight switches equally rather than by purchases. We make this change because under BHS's purchase weights a few high-volume bureaucrats dominate Panel B and make its estimates unstable.

Table~\ref{S-tab:s12-weights} reports the extreme-quartile rises, falls, symmetry gaps, and effective cluster counts under three weightings of switches. Equal weights per switch are our baseline in Figure~\ref{fig:bhs} and Table~\ref{tab:bhs}. Equal weights per unit give each moving organization in Panel A, or each moving bureaucrat in Panel B, the same total weight. Under purchase weights, as in BHS, each switch is weighted by its counts of purchases. In column 4, we use BHS's week positions in Panel A and drop the largest bureaucrat in Panel B.

\begin{table}[htbp]\centering
\caption{Event-study changes and symmetry gaps under alternative weights}\label{S-tab:s12-weights}
\small
\begin{threeparttable}
\begin{tabular}{l*{4}{c}}
\toprule
 & \multicolumn{2}{c}{Equal weights} & \multicolumn{2}{c}{Purchase weights}\\\cmidrule(lr){2-3}\cmidrule(lr){4-5}
 & (1) & (2) & (3) & (4)\\
\midrule
\addlinespace
\multicolumn{5}{c}{\emph{Panel A: Organizations switching bureaucrats}}\\
\addlinespace
 & Per switch & Per organization & As in BHS & \shortstack{BHS week\\positions}\\
\cmidrule(lr){2-5}
Rise, $1\to4$ & 45.9 & 45.1 & 41.6 & 39.2\\
 & (4.0) & (4.1) & (5.0) & (4.5)\\
Fall, $4\to1$ & 30.1 & 34.5 & 19.6 & 19.8\\
 & (4.6) & (4.4) & (5.6) & (5.2)\\
Symmetry gap & 15.8 & 10.6 & 22.0 & 19.3\\
 & (5.9) & (5.9) & (7.4) & (6.8)\\
\addlinespace
$p$-value, symmetry gap & 0.008 & 0.071 & 0.003 & 0.0045\\
Effective clusters, $1\to4$ & 1,064 & 1,343 & 323 & --\\
Effective clusters, $4\to1$ & 911 & 1,130 & 269 & --\\
\addlinespace
\multicolumn{5}{c}{\emph{Panel B: Bureaucrats switching organizations}}\\
\addlinespace
 & Per switch & Per bureaucrat & As in BHS & \shortstack{Largest\\bureaucrat\\dropped}\\
\cmidrule(lr){2-5}
Rise, $1\to4$ & 66.0 & 70.7 & 63.9 & 45.3\\
 & (6.8) & (4.1) & (14.9) & (6.9)\\
Fall, $4\to1$ & 68.6 & 72.3 & 62.2 & 62.2\\
 & (7.9) & (4.1) & (10.5) & (10.5)\\
Symmetry gap & $-2.6$ & $-1.6$ & 1.7 & $-16.9$\\
 & (9.1) & (5.6) & (19.6) & (15.2)\\
\addlinespace
$p$-value, symmetry gap & 0.77 & 0.78 & 0.93 & 0.267\\
Effective clusters, $1\to4$ & 80.0 & 1,200 & 28.8 & 82.5\\
Effective clusters, $4\to1$ & 54.9 & 1,196 & 56.8 & --\\
\bottomrule
\end{tabular}
\tabnote{This table reports the rise on $1\to4$ switches, the fall on $4\to1$ switches and the symmetry gap (rise minus fall), in log points, on BHS's half-year quartiles in all 616 connected sets between weeks $-1$ and 1, with standard errors clustered by moving unit in parentheses. Columns 1 and 2 weight each switch, or each moving unit, equally; columns 3 and 4 weight switches by their purchases as in BHS. Column 4 uses the week positions and unbalanced cells of BHS Table D.1 in Panel A, and drops the bureaucrat with 16.2 percent of the purchase weight on $1\to4$ moves in Panel B; all other columns use balanced switches. The effective number of clusters in a cell is $(\sum_c w_c)^2/\sum_c w_c^2$ over the moving-unit clusters $c$ with cell weights $w_c$, which is small when a few clusters hold most of the weight. Dashes mark values not computed.}
\end{threeparttable}
\end{table}

Under purchase weights in Panel B, one bureaucrat holds 16.2 percent of the $1\to4$ weight, and that cell has only 28.8 effective clusters. Without that bureaucrat, the $1\to4$ rise falls from 63.9 to 45.3 log points and the symmetry gap moves from 1.7 to $-16.9$. Effective clusters in that cell rise to 82.5 without that bureaucrat, and to 80 under equal weights per switch and 1,200 under equal weights per bureaucrat.

Across all four columns the Panel A symmetry gap is positive, and in Panel B we cannot reject symmetry in any column (the smallest $p$-value is 0.267). When we cluster standard errors by both bureaucrat and organization, the purchase-weighted Panel A $p$-value rises from 0.003 to 0.006 on balanced cells (0.007 unbalanced), while in Panel B the $p$-values stay at 0.93 under purchase weights and 0.78 under equal weights per bureaucrat.

Because purchases near switches help estimate the good, month, and control-cell effects of Appendix~\ref{S-app:bhs-data}, those controls could absorb part of movers' price changes around switches. We do not find strong evidence of this. When we re-estimate the same controls on purchases outside weeks $-7$ to 8 of any switch, the bureaucrat top--bottom interval moves from $[30.2, 45.9]$ to $[30.1, 51.1]$ log points and the symmetry gap rises from 15.8 to 20.9.\footnote{Dropping fewer than 0.15 percent of purchases in cells with no purchase outside weeks $-7$ to 8 shifts the all-purchase baseline by at most 0.14 log points from Table~\ref{S-tab:s12-weights}.} For organizations, the interval moves from $[66.0, 68.7]$ to $[69.5, 72.7]$ and the symmetry gap moves from $-2.7$ to $-3.2$, so Panel A remains asymmetric and Panel B remains near symmetric.

\subsubsection{Groupings}\label{S-app:bhs-groups}

In Figure~\ref{fig:bhs} and the upper half of Panel A of Table~\ref{tab:bhs} we keep BHS's half-year quartiles to stay close to their event study, and in the rest of Table~\ref{tab:bhs} we switch to one fixed quartile per unit so that variance splits cleanly between and within quartiles. BHS group units into quartiles each half-year by a leave-out mean, although the caption of BHS Figure 1 refers to quarters. For a partner in a switch this is its mean outcome with units other than the mover, in the half-year of week 0 for the old partner and of week 1 for the new one. The fixed quartiles here and in Appendix~\ref{S-app:bhs-kss} rank each unit once by its fixed leave-out mean, which is its mean outcome over the panel, demeaned within its connected set, leaving out the unit's purchases in the switches of its own event study. Units with no purchase outside switch events (216 bureaucrats and 159 organizations) receive no fixed quartile.

\begin{figure}[htbp]{\centering
\caption{Event studies on half-year and fixed quartiles}\label{S-fig:s12-fixed}
\begin{subfigure}{0.49\textwidth}\centering\caption{Bureaucrats, half-year quartiles}
\includegraphics[width=\textwidth]{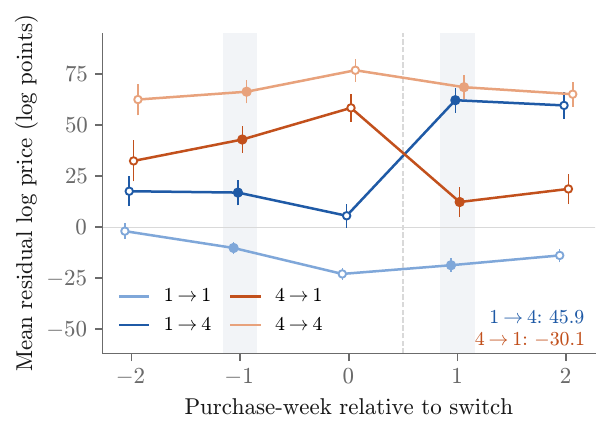}
\end{subfigure}\hfill
\begin{subfigure}{0.49\textwidth}\centering\caption{Bureaucrats, fixed quartiles}
\includegraphics[width=\textwidth]{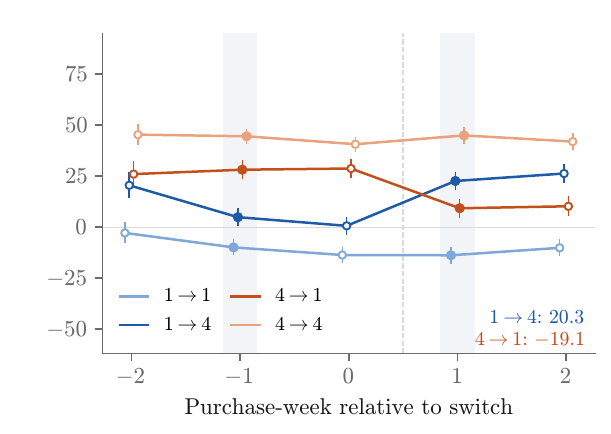}
\end{subfigure}

\medskip
\begin{subfigure}{0.49\textwidth}\centering\caption{Organizations, half-year quartiles}
\includegraphics[width=\textwidth]{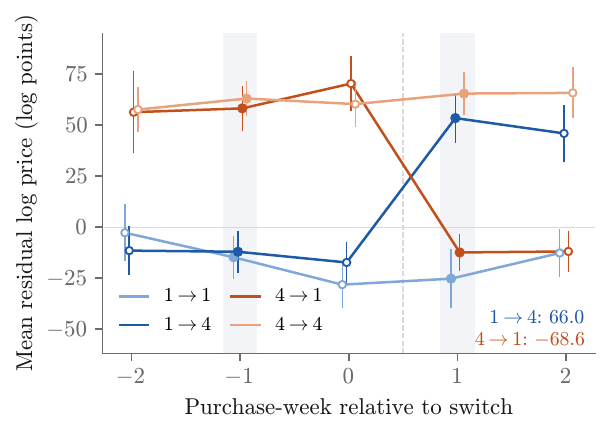}
\end{subfigure}\hfill
\begin{subfigure}{0.49\textwidth}\centering\caption{Organizations, fixed quartiles}
\includegraphics[width=\textwidth]{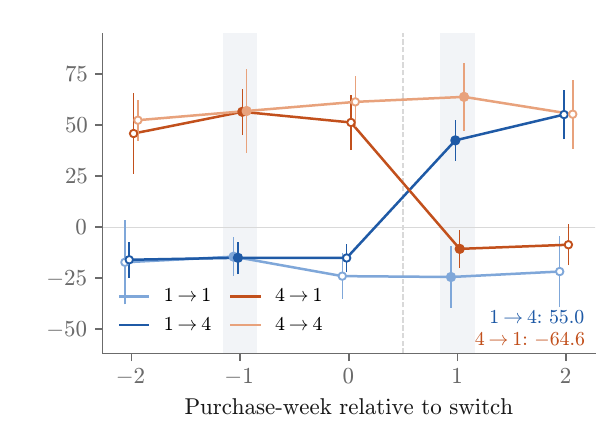}
\end{subfigure}\par}
\tabnote{This figure plots mean log prices, net of good, month, and control-cell effects and log quantity, in log points, around switches within and between the bottom and top quartiles, with equal weight per switch in all 616 connected sets. Panels A and B are on bureaucrat quartiles for organizations switching bureaucrats, and Panels C and D on organization quartiles for bureaucrats moving between organizations. Panels A and C are on BHS's half-year quartiles by leave-out mean, and in Panels B and D each unit has one fixed quartile by its mean outside switch events. Week 0 is the last purchase-week with the old partner and week 1 the first with the new one. Bars show 95 percent confidence intervals. Each plotted point uses the switches observed in that week, whereas the balanced counts below use switches observed in both weeks $-1$ and 1. Balanced $1\leftrightarrow4$ switches (with purchases in weeks $-1$ and 1) number 1,693 on $1\to4$ and 1,395 on $4\to1$ in Panel A, and 2,434 and 2,670 in Panel B. In Panels C and D, balanced $1\leftrightarrow4$ moves number 7,657 and 7,630, and 7,036 and 8,281.}
\end{figure}

Figure~\ref{S-fig:s12-fixed} and columns 1 and 2 of Table~\ref{S-tab:s12-groups} compare the two groupings on all 616 connected sets under equal weight per switch, and column 3 of Table~\ref{S-tab:s12-groups} restricts fixed quartiles to the KSS sample of Appendix~\ref{S-app:bhs-kss}.

\begin{table}[htbp]\centering
\caption{Event-study gaps on half-year and fixed quartiles}\label{S-tab:s12-groups}
\small
\begin{threeparttable}
\begin{tabular}{l*{3}{c}}
\toprule
 & \multicolumn{2}{c}{Full sample} & KSS sample\\\cmidrule(lr){2-3}\cmidrule(lr){4-4}
 & (1) & (2) & (3)\\
 & Half-year quartiles & Fixed quartiles & Fixed quartiles\\
\midrule
\addlinespace
\multicolumn{4}{c}{\emph{Panel A: Organizations switching bureaucrats}}\\
\addlinespace
Rise, $1\to4$ & 45.9 & 20.3 & 23.0\\
 & (4.0) & (2.9) & (3.4)\\
Fall, $4\to1$ & 30.1 & 19.1 & 22.9\\
 & (4.6) & (3.1) & (4.0)\\
Symmetry gap & 15.8 & 1.2 & 0.1\\
 & (5.9) & (4.2) & (5.2)\\
$p$-value, symmetry gap & 0.008 & 0.78 & 0.99\\
\addlinespace
Top--bottom gap & $[30.1, 45.9]$ &  & \\
\quad 95\% confidence set & $[21.0, 53.7]$ &  & \\
\addlinespace
\multicolumn{4}{c}{\emph{Panel B: Bureaucrats switching organizations}}\\
\addlinespace
Rise, $1\to4$ & 66.0 & 55.0 & 50.0\\
 & (6.8) & (5.5) & (6.5)\\
Fall, $4\to1$ & 68.6 & 64.6 & 60.9\\
 & (7.9) & (6.5) & (7.4)\\
Symmetry gap & $-2.6$ & $-9.6$ & $-10.9$\\
 & (9.1) & (8.5) & (9.8)\\
$p$-value, symmetry gap & 0.77 & 0.26 & 0.26\\
\addlinespace
Top--bottom gap & $[66.0, 68.6]$ &  & \\
\quad 95\% confidence set & $[52.6, 84.1]$ &  & \\
\bottomrule
\end{tabular}
\tabnote{This table reports the rise on $1\to4$ switches, the fall on $4\to1$ switches and the symmetry gap (rise minus fall) between weeks $-1$ and 1 with equal weight per switch, in log points, with standard errors clustered by moving unit in parentheses. Columns 1 and 2 use all 616 connected sets, and column 3 restricts to the KSS leave-out connected sample of Appendix~\ref{S-app:bhs-kss}. On half-year quartiles the table also reports the shared-sign bound on the gap between the top and bottom quartiles at zero slack from the $1\leftrightarrow4$ pair, with the 95 percent confidence set of Proposition~\ref{S-prop:Scs}, which for these cells is the span of the two cells' 95 percent confidence intervals. On fixed quartiles the six quartile pairs restrict one another, and Table~\ref{tab:bhs} reports set estimates and confidence sets for them on the KSS sample.}
\end{threeparttable}
\end{table}

Moving from half-year to fixed quartiles is why the bureaucrat variance floor in Panel C of Table~\ref{tab:bhs} is small. Even on all 616 sets (column 2 of Table~\ref{S-tab:s12-groups}), fixing quartiles cuts the extreme-quartile bureaucrat rise and fall from 45.9 and 30.1 log points to 20.3 and 19.1. The symmetry gap falls from 15.8 ($p=0.008$) to 1.2 ($p=0.78$). On the KSS sample in column 3, the rise and fall are 23.0 and 22.9 log points. With all six quartile pairs, the set estimate of the top--bottom gap is 16.8 log points, with 95 percent confidence set $[11.1, 23.8]$ (Table~\ref{tab:bhs}). In Panel B of Table~\ref{S-tab:s12-groups}, organization rises and falls remain large (55.0 and 64.6 log points in column 2 and 50.0 and 60.9 in column 3, versus 66.0 and 68.6 in column 1) and near symmetric ($p=0.26$).

Bureaucrat changes shrink on fixed quartiles because half-year rankings sort units on contemporaneous prices and bureaucrats change half-year quartiles often. Of all bureaucrats, 22.7 percent sit in the bottom quartile in one half-year and the top in another. As a result, 84.8 percent of upward extreme switches on half-year quartiles in Panel A (1,436 of 1,693) and 72.8 percent of downward switches (1,015 of 1,395) are not between extreme fixed quartiles.

\clearpage
\subsubsection{The KSS sample and within-quartile terms}\label{S-app:bhs-kss}

Once each unit has a fixed quartile, the mover bounds restrict differences between quartile means. The slopes on mean prices, standard-deviation shares, and combined share in Panels B and C of Table~\ref{tab:bhs} also require the variance and covariance of effects within quartiles. Because estimation noise biases those variance and covariance estimates in raw AKM, we estimate them with KSS. This estimator requires leaving out each bureaucrat--organization pair without disconnecting the network. Dropping single-bridge pairs leaves 668 leave-out connected sets across 419 of the 616 connected sets, and the KSS sample keeps the largest one in each of those 419 sets. We compute the mover bounds in the fixed-quartile rows of Table~\ref{tab:bhs} on that same KSS sample, and Tables~\ref{S-tab:s12-kss} and~\ref{S-tab:s12-kss-shares} report the sample counts, moments, and bounds. Across all 668 leave-out connected sets, which hold 60.5 percent of purchases against 43.5 percent in the KSS sample, every comparable SD-share endpoint in Table~\ref{S-tab:s12-kss} changes by less than 0.8 percentage points. We hold the 27,407 good, month, and control-cell effects at their full-sample estimates when computing the KSS terms within quartiles, as KSS do for year effects.

\begin{table}[htbp]\centering
\caption{The KSS sample}\label{S-tab:s12-kss}
\small
\begin{threeparttable}
\begin{tabular}{l*{2}{c}}
\toprule
 & (1) & (2)\\
 & KSS sample & All leave-out sets\\
\midrule
\addlinespace
\multicolumn{3}{c}{\emph{Panel A: Sample}}\\
\addlinespace
Leave-out connected sets & 419 & 668\\
Smaller leave-out sets dropped & 249 & 0\\
Bureaucrat--organization pairs & 147,036 & 209,801\\
Purchases & 4,930,861 & 6,859,541\\
\quad Share of the analysis sample & 43.5 & 60.5\\
Bureaucrats & 6,748 & 9,651\\
Organizations & 23,723 & 33,586\\
Single-bridge pairs removed & 39,097 & 39,097\\
\addlinespace
\multicolumn{3}{c}{\emph{Panel B: SD share, plug-in bounds after the smallest reconciling widening}}\\
\addlinespace
Bureaucrats, equal per switch & $[18.50, 18.56]$ & --\\
Organizations, equal per switch & $[29.17, 30.36]$ & --\\
Combined, equal per switch & $[31.37, 32.65]$ & --\\
Bureaucrats, purchase weights & 18.55 & $[18.84, 18.99]$\\
Organizations, equal per bureaucrat & $[29.44, 29.94]$ & $[29.60, 29.66]$\\
Organizations, purchase weights & $[29.55, 30.61]$ & $[29.59, 30.00]$\\
Combined, purchase $\times$ equal per bureaucrat & $[31.63, 32.13]$ & $[31.10, 31.35]$\\
\bottomrule
\end{tabular}
\tabnote{This table reports the KSS sample, the largest leave-out connected set in each of 419 connected sets, against the sample of all 668 leave-out connected sets. The share of the analysis sample is in percent of purchases. SD shares are in percent of BHS's 1.280 standard deviation of log prices net of good and month effects, with the KSS within-quartile variance and $\delta=0$. They are plug-in bounds after every quartile-pair interval is widened by the smallest common amount at which one vector of quartile means fits all six, and they show how the weighting and the sample move the bounds. Table~\ref{tab:bhs} reports set estimates and confidence sets for equal weight per switch. The 216 bureaucrats (0.96 percent of KSS-sample purchases) and 159 organizations (0.31 percent) with no outside-switch purchase sit in an unranked residual category with projected between-group effect zero. Dashes mark values not computed on all 668 sets.}
\end{threeparttable}
\end{table}

\begin{table}[htbp]\centering
\caption{Raw and leave-out moments on the KSS sample}\label{S-tab:s12-kss-shares}
\small
\begin{threeparttable}
\begin{tabular}{l*{2}{c}}
\toprule
 & (1) & (2)\\
 & Bureaucrats & Organizations\\
\midrule
\addlinespace
\multicolumn{3}{c}{\emph{Panel A: Variance of unit mean prices $\bar y$}}\\
\addlinespace
Total & 0.146 & 0.240\\
\quad Within quartiles & 0.101 & 0.128\\
\quad Within-quartile share & 69.2 & 53.3\\
\addlinespace
\multicolumn{3}{c}{\emph{Panel B: Slope on mean prices}}\\
\addlinespace
Raw AKM & 0.416 & 0.904\\
Leave-out & 0.346 & 0.759\\
\quad Within quartiles, leave-out & 0.194 & 0.337\\
\quad Within-quartile share, leave-out & 56.2 & 44.4\\
\addlinespace
\multicolumn{3}{c}{\emph{Panel C: Variance of effects}}\\
\addlinespace
Raw AKM & 0.159 & 0.314\\
Leave-out & 0.062 & 0.194\\
\quad Within quartiles, leave-out & 0.051 & 0.103\\
\quad Within-quartile share, leave-out & 82.6 & 52.9\\
\bottomrule
\end{tabular}
\tabnote{This table reports raw AKM and KSS leave-out moments and their within-quartile shares on the KSS sample with fixed quartiles. Variances in Panels A and C are purchase-weighted across units in squared log units, slopes in Panel B are dimensionless with the observed variance of unit mean prices $\bar y$ in the denominator, and within-quartile shares are in percent of the corresponding total or leave-out estimate. Table~\ref{S-tab:s12-sens} reports confidence sets for the place shares.}
\end{threeparttable}
\end{table}

Table~\ref{S-tab:s12-kss-shares} reports the raw AKM and KSS leave-out moments and their within-quartile shares on the KSS sample. Because fixed quartiles are assigned from prices outside switches across all 616 sets while $\bar y$ averages all purchases in a unit's leave-out connected set, 69.2 percent of the variance of $\bar y$ lies within quartiles for bureaucrats and 53.3 percent for organizations (Panel A). Within-quartile variation also makes up 56.2 and 44.4 percent of the leave-out slopes on mean prices (Panel B) and 82.6 and 52.9 percent of the leave-out effect variances (Panel C).

With four fixed quartiles, the six pair intervals restrict one vector of quartile means. On the KSS sample with equal weight per switch, the plug-in intervals at zero slack have no common solution for either network. Sampling error alone can leave the plug-in intervals with no common solution when the grouped shared sign holds. The specification test of Proposition~\ref{S-prop:Scs}(ii) does not reject the grouped restrictions, with $p$-values of 0.24 for bureaucrats and 0.97 for organizations. The fixed-quartile rows of Table~\ref{tab:bhs} report the set estimates of Appendix~\ref{S-app:inference} and the confidence sets of Proposition~\ref{prop:cs} of the paper at $\omega=0$, computed from the twelve grouped means and their covariance matrix. The covariance matrix is clustered by organization for bureaucrat effects and by bureaucrat for organization effects. The bureaucrat gap set is the union of $[11.1, 11.3]$ and $[11.5, 23.8]$ log points. We treat the quartiles as fixed in these sets, although ranking units by their mean prices outside their own switches is not an independent split of the data.

Of the switches across quartiles, about 27 percent for bureaucrats and 24 percent for organizations are between two units with a switch in the opposite direction. Assumption~\ref{as:sign} of the paper restricts only the cells of these switches, so the grouped shared sign rests on Lemma~\ref{S-lem:Sagg}(i) or (ii) together with part (iii), or is maintained directly.

The bounds in Panel B and the bounds with within-quartile variance in Panel C of Table~\ref{tab:bhs} combine the sets for the quartile means with the KSS estimates of the within-quartile parts at $\delta=0$ in \eqref{eq:tau} of the paper. We hold the KSS estimates fixed, so the confidence sets cover sampling error in the grouped means only. At $\delta=0$, the KSS slopes on mean prices of 0.346 and 0.759, which we also call place shares, lie above the 95 percent confidence sets.

Table~\ref{S-tab:s12-sens} reports the sets as the slack $\omega$ and the bound $\delta$ grow, one at a time. The full-panel AKM estimate of the organization gap, 82.5 log points, enters its set at a slack between 2 and 3 log points. The AKM estimate of the bureaucrat gap, 31.2, enters its set at a slack between 3 and 5. The KSS estimates of all four shares enter their sets once $\delta$ reaches 1.5 log points. By the argument of Lemma~\ref{S-lem:Stau}, the restrictions at $\delta=1.5$ hold when the root mean square of the AKM bias net of its projected between-group effect is at most 1.5 log points. The unranked units have projected between-group effect zero, so this root mean square includes their whole bias. Comparisons between the two networks are less sensitive. At $\omega=0$, the 95 percent lower bound on the organization gap minus the bureaucrat gap is 10.3 log points with no restriction within quartiles, using 97.5 percent sets for each network. With the same construction, the lower bounds on the organization place share and SD share minus the bureaucrat ones stay positive up to $\delta=5$ log points.

As a benchmark for the slack, we take the full-panel AKM estimates as the true effects and set selection to zero, as in Appendix~\ref{S-app:composition}. On the KSS sample with equal weight per switch, the grouped shared sign then holds only at a slack of at least 3.5 log points for bureaucrats and 3.6 for organizations. The binding pairs are quartiles 1 and 4 for bureaucrats and quartiles 1 and 3 for organizations. In a single cell, the absolute composition reaches 9.3 log points for bureaucrats and 6.6 for organizations. The full-panel AKM estimate of the organization gap therefore lies in its set at a slack of 3 log points, below the benchmark of 3.6. For bureaucrats, the estimate is outside the set at 3 log points and inside at 5, with the benchmark of 3.5 between them.

\begin{table}[t]\centering
\caption{Sensitivity of the confidence sets on the KSS sample}\label{S-tab:s12-sens}
\small
\setlength{\tabcolsep}{5pt}
\begin{threeparttable}
\begin{tabular}{l*{6}{c}}
\toprule
 & \multicolumn{3}{c}{Bureaucrats} & \multicolumn{3}{c}{Organizations}\\
\cmidrule(lr){2-4}\cmidrule(lr){5-7}
 & Gap & Place share & SD share & Gap & Place share & SD share\\
\midrule
\addlinespace
\multicolumn{7}{c}{\emph{Panel A: Slack $\omega$, with $\delta=0$}}\\
\addlinespace
$\omega=0$ & $[11.1, 23.8]$ & $[0.253, 0.314]$ & $[18.0, 19.2]$ & $[36.0, 77.6]$ & $[0.528, 0.748]$ & $[27.0, 34.5]$\\
$\omega=1$ & $[10.2, 25.2]$ & $[0.243, 0.321]$ & -- & $[34.2, 80.7]$ & $[0.519, 0.757]$ & --\\
$\omega=2$ & $[9.0, 27.3]$ & $[0.240, 0.332]$ & -- & $[32.5, 82.5]$ & $[0.515, 0.766]$ & --\\
$\omega=3$ & $[8.8, 27.6]$ & $[0.237, 0.338]$ & -- & $[30.8, 83.7]$ & $[0.506, 0.774]$ & --\\
$\omega=5$ & $[8.3, 31.3]$ & $[0.221, 0.348]$ & -- & $[28.8, 86.0]$ & $[0.491, 0.778]$ & --\\
\addlinespace
\multicolumn{7}{c}{\emph{Panel B: Bound $\delta$ within quartiles, with $\omega=0$}}\\
\addlinespace
$\delta=1$ & -- & $[0.231, 0.336]$ & $[17.2, 19.9]$ & -- & $[0.513, 0.763]$ & $[26.3, 35.1]$\\
$\delta=2$ & -- & $[0.210, 0.357]$ & $[16.4, 20.6]$ & -- & $[0.498, 0.778]$ & $[25.6, 35.6]$\\
$\delta=3$ & -- & $[0.188, 0.379]$ & $[15.7, 21.4]$ & -- & $[0.483, 0.793]$ & $[24.8, 36.2]$\\
$\delta=5$ & -- & $[0.144, 0.423]$ & $[14.1, 22.8]$ & -- & $[0.453, 0.823]$ & $[23.4, 37.4]$\\
\addlinespace
Full-panel AKM or KSS & 31.2 & 0.346 & 19.5 & 82.5 & 0.759 & 34.4\\
\bottomrule
\end{tabular}
\tabnote{This table reports 95 percent confidence sets from the test of Proposition~\ref{prop:cs} of the paper on the KSS sample with fixed quartiles and equal weight per switch. Gaps between the top and bottom quartiles are in log points, and SD shares are in percent of BHS's 1.280 standard deviation of log prices net of good and month effects. We raise the slack $\omega$ of Assumption~\ref{S-as:groups} with $\delta=0$ in Panel A and the bound $\delta$ of \eqref{eq:tau} of the paper with $\omega=0$ in Panel B, both in log points. Gaps do not depend on $\delta$, and we do not report SD shares at positive $\omega$. Some sets have more than one piece, and we report the smallest interval that contains each. At $\omega=2$, the set for the organization gap ends at 82.48, below the full-panel AKM estimate of 82.51. We hold the KSS estimates of the within-quartile parts fixed in the place-share and SD-share sets. The last row reports the full-panel AKM estimates of the gaps and the KSS estimates of the shares.}
\end{threeparttable}
\end{table}

The combined SD share in column 3 of Panel C of Table~\ref{tab:bhs} is built from the variance of the sum of bureaucrat and organization effects, which includes twice their covariance. To bound it, we project the 97.5 percent confidence sets of Proposition~\ref{prop:cs}(ii) of the paper for the quartile means of the two networks. By the union bound, the result covers the combined share with probability at least 95 percent, without independence across the networks. We hold fixed the KSS within-quartile variances and the KSS estimate of the covariance outside the term between quartile means. For the set estimate in column 3, we pair the quartile means in the two networks' set estimates and hold the same covariance fixed. The combined leave-out estimate of 37.66 percent lies inside the confidence set, whose upper end is 37.72.

\subsubsection{Comparison with full-panel AKM}\label{S-app:bhs-other}

\begin{table}[htbp]\centering
\caption{Comparison of the two-period mover estimator with full-panel AKM}\label{S-tab:s12-other}
\small
\begin{threeparttable}
\begin{tabular}{l*{2}{c}}
\toprule
 & (1) & (2)\\
 & Bureaucrats & Organizations\\
\midrule
Shared-sign interval & $[30.1, 45.9]$ & $[66.0, 68.6]$\\
\quad 95\% confidence set & $[21.0, 53.7]$ & $[52.6, 84.1]$\\
Two-period mover estimator & 32.1 & 64.1\\
 & (2.6) & (4.7)\\
Full-panel AKM & 41.1 & 70.4\\
Difference & 8.9 & 6.3\\
\bottomrule
\end{tabular}
\tabnote{This table reports the shared-sign interval on the top--bottom gap, the two-period mover estimate, the full-panel AKM estimate and their difference (full-panel minus two-period), in log points, on all 616 connected sets with BHS's half-year quartiles and equal weight per switch. Bootstrap standard errors clustered by moving unit are in parentheses. Bureaucrat gaps are from organizations switching bureaucrats and organization gaps from bureaucrats moving between organizations. The full-panel AKM estimate is AKM's predicted change averaged over the balanced top--bottom switches.}
\end{threeparttable}
\end{table}

In Table~\ref{S-tab:s12-other}, we return to all 616 connected sets and BHS's half-year quartiles from Figure~\ref{fig:bhs} and compare the two-period mover estimator with full-panel AKM under equal weight per switch. For each balanced switch $s$ from partner $j(s)$ in week $-1$ to partner $k(s)$ in week $1$, let $\Delta y_s$ be the change in mean price. On all balanced switches across every quartile pair, we estimate partner effects by the two-period mover regression of Section~\ref{sec:model}, $\min_\psi\sum_s(\Delta y_s-(\psi_{k(s)}-\psi_{j(s)}))^2$. Letting $S_{1\leftrightarrow4}$ denote the balanced $1\to4$ and $4\to1$ switches, with $h(s)$ the quartile-4 partner and $\ell(s)$ the quartile-1 partner of switch $s$, both the two-period and full-panel rows report
\[
\hat\theta=\frac{1}{|S_{1\leftrightarrow4}|}\sum_{s\in S_{1\leftrightarrow4}}\big(\hat\psi_{h(s)}-\hat\psi_{\ell(s)}\big),
\]
with bootstrap standard errors for the two-period estimate clustered by moving unit. The two-period estimate differs from Figure~\ref{fig:bhs} because $\hat\psi$ is estimated from switches across all quartile pairs. For bureaucrats both estimates lie inside the shared-sign interval. For organizations the two-period estimate lies 1.9 log points below the interval and full-panel AKM lies 1.8 above it, and both lie inside the 95 percent confidence set. By Proposition~\ref{S-prop:Spanel}, their differences are 8.9 and 6.3 log points.

\end{document}